\documentclass[10pt,a4paper,twoside]{article}
\usepackage{latexml}
\iflatexml
\usepackage{amsmath,amsthm,amssymb}
\newcommand{\mathds}[1]{\mathbb{#1}}

\newcommand{\Prodi}{\mathop{\includegraphics[height=2ex,alt={product integral}]{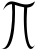}}}

\providecommand{\coloneqq}{\mathrel{:=}}

\else
\usepackage{amsmath,amsthm,fontspec,unicode-math,prodint}
\DeclareMathSizes{10}{9}{6.3}{4.5}
\newcommand{\mathds}{\symbb}
\providecommand{\coloneqq}{\coloneq}

\fi
\usepackage[a4paper,left=98bp,right=99bp,top=117bp,bottom=96bp,
  asymmetric,headheight=22bp,headsep=14bp,footskip=18bp]{geometry}
\usepackage{graphicx,booktabs,tabularx,longtable,multirow,pdflscape,caption,float}
\usepackage{xcolor,colortbl}
\usepackage[authoryear,sort]{natbib}
\setcitestyle{round,semicolon,aysep={},yysep={,}}
\usepackage[hidelinks,unicode,hypertexnames=false]{hyperref}
\usepackage{microtype}
\usepackage{titlesec,indentfirst}
\allowdisplaybreaks
\numberwithin{equation}{section}

\newcommand{\exportscaled}[3]{\mathpalette{\exportscaledaux{#1}{#2}}{#3}}
\newcommand{\exportscaledaux}[4]{\scalebox{#1}[#2]{\ensuremath{#3 #4}}}

\newsavebox{\tablebox}
\newcommand{\tablewithinwidth}[1]{\sbox{\tablebox}{#1}\ifdim\wd\tablebox>\linewidth\resizebox{\linewidth}{!}{\usebox{\tablebox}}\else\usebox{\tablebox}\fi}

\titleformat{\section}[block]{\normalfont\centering\scshape}
  {\thesection\arxivsectiondot}{7bp}{}
\newcommand{\arxivsubheading}[1]{\textbf{#1.}}
\newcommand{\arxivsubsubheading}[1]{\textit{#1.}}
\titleformat{\subsection}[block]{\normalfont}
  {\thesubsection\arxivsectiondot}{7bp}{\arxivsubheading}
\titleformat{\subsubsection}[block]{\normalfont}
  {\thesubsubsection\arxivsectiondot}{7bp}{\arxivsubsubheading}
\titlespacing{\section}{0pt}{11bp}{4bp}
\titlespacing{\subsection}{0pt}{7bp}{0pt}
\titlespacing{\subsubsection}{0pt}{7bp}{0pt}
\newcommand{\arxivsectiondot}{.}
\AddToHook{cmd/appendix/after}{\renewcommand{\arxivsectiondot}{}}

\iflatexml
\newcommand{\arxivsummary}[2]{\par\textbf{#1.} #2\par}
\else
\makeatletter
\newcommand{\arxivheader}[3]{\fontsize{7.972bp}{10.4bp}\selectfont
  \rlap{#1}\hfil\parbox[b]{\dimexpr\textwidth-12em\relax}{\centering\MakeUppercase{#2}}\hfil\llap{#3}}
\def\ps@arxiv{\def\@oddhead{\arxivheader{}{\@title}{\thepage}}%
  \def\@evenhead{\arxivheader{\thepage}{\@author}{}}%
  \let\@oddfoot\@empty\let\@evenfoot\@empty}
\def\ps@arxivfirst{\let\@oddhead\@empty\let\@evenhead\@empty
  \def\@oddfoot{\hfil{\fontsize{7.972bp}{10bp}\selectfont\thepage}\hfil}%
  \let\@evenfoot\@oddfoot}
\renewcommand{\maketitle}{\thispagestyle{arxivfirst}%
  {\centering\fontsize{11.75bp}{14.85bp}\selectfont\bfseries\MakeUppercase{\@title}\par}
  \vskip 17bp
  {\centering\fontsize{8.5bp}{10.8bp}\selectfont\MakeUppercase{\@author}\par}}
\makeatother
\newcommand{\arxivsummary}[2]{\par\addvspace{16bp}
  {\leftskip=35bp\rightskip=35bp\parindent=0pt
   \fontsize{7.972bp}{9.5bp}\selectfont\textsc{#1.} #2\par}}
\fi

\newcommand{\arxivheadingcounter}[1]{\newcounter{#1}%
  \counterwithin*{#1}{section}\counterwithin*{#1}{subsection}\counterwithin*{#1}{subsubsection}%
  \expandafter\renewcommand\csname the#1\endcsname{\thesection.%
    \ifnum\value{subsection}>0 \arabic{subsection}.\fi
    \ifnum\value{subsubsection}>0 \arabic{subsubsection}.\fi\arabic{#1}}}
\iflatexml
\newenvironment{arxivtheorem}[3]{%
  \def\arxivwebtheorem{web#1}\begin{web#1}[#3]%
}{\end{\arxivwebtheorem}}
\else
\newenvironment{arxivtheorem}[3]{%
  \begin{list}{}{\setlength{\leftmargin}{12bp}\setlength{\rightmargin}{12bp}%
    \setlength{\topsep}{19bp}\setlength{\partopsep}{0pt}}%
  \item\relax\refstepcounter{#1}\textbf{#2~\csname the#1\endcsname}%
  \if\relax\detokenize{#3}\relax\else\ (#3)\fi\,:\enspace\ignorespaces
}{\end{list}}
\fi

\renewenvironment{proof}[1][Proof]{\pushQED{\qed}%
  \begin{list}{}{\setlength{\leftmargin}{12bp}\setlength{\rightmargin}{12bp}%
    \setlength{\topsep}{6bp}\setlength{\partopsep}{0pt}}%
  \item\relax\textit{#1}:\enspace\ignorespaces
}{\popQED\end{list}}

\iflatexml\fi

\iflatexml\fi

\iflatexml\fi

\iflatexml\fi

\iflatexml\fi
\arxivheadingcounter{lemma-app}
\iflatexml\newtheorem{weblemma-app}[lemma-app]{Lemma}\fi
\arxivheadingcounter{theorem-app}
\iflatexml\newtheorem{webtheorem-app}[theorem-app]{Theorem}\fi

\title{Identification of Causal Effects under Treatment-\allowbreak{}Assigned-\allowbreak{}At-\allowbreak{}Visit Interventions in Continuous Time}
\author{Johan S. Ohlendorff, Kjetil Røysland, Anders Munch, and Thomas A. Gerds}
\hypersetup{pdftitle={Identification of Causal Effects under Treatment-Assigned-At-Visit Interventions in Continuous Time},pdfauthor={Johan S. Ohlendorff, Kjetil Røysland, Anders Munch, Thomas A. Gerds}}
\begin{document}
\maketitle
\arxivsummary{Abstract}{Observational longitudinal data are often recorded in continuous time, with treatment decisions made at irregular, subject-specific clinical visits or other opportunities to review treatment. We review and present causal identification results in continuous time for dynamic regimes that modify treatment choices while leaving the mechanism generating decision opportunities unchanged. Starting from discrete-time principles, we explain how consistency, exchangeability, and positivity are formulated within a potential outcomes framework based on marked point processes. We discuss identification of the mean potential outcomes via an inverse-probability-weighting representation of the identification formula and examine alternative formulations of exchangeability, including sequential conditional independence criteria and fine-grid sequential randomization. We illustrate that consistency and exchangeability impose no restrictions on the observed data distribution.}
\arxivsummary{Keywords}{causal inference, continuous time, marked point process, potential outcomes, exchangeability, treatment-assigned-at-visit intervention}
\par\addvspace{24bp}

\section{\texorpdfstring{Introduction}{Introduction}}

Robins' theory of causal inference for longitudinal data remains a foundational framework for identifying causal effects when treatments and covariates are measured at discrete time points \citep{robins1986}. However, many applications of causal inference for observational longitudinal data may involve treatment decisions and covariate measurements that occur at subject-specific clinical visits or other opportunities to review treatment. This is the case in many epidemiological studies \citep{sorensen2026accounting,schomakerLTMLE,TranYiannoutsos2016,Oganisian1}.

Formulations of longitudinal causal inference questions require a clear definition of the intervention, outcome, and treatment comparisons. In \citet{emulateempareg}, the authors estimate the causal effect of staying on SGLT2 inhibitors for 3 years compared to staying on DPP4 inhibitors for 3 years on the risk of cardiovascular events in patients with type 2 diabetes using the Danish national electronic health registers. Their target parameter is the difference in the 3-year risk of a major adverse cardiovascular event (MACE) under the two treatment strategies. Each counterfactual risk in the target parameter can be formulated as a mean potential outcome, where the potential outcomes are indicators for whether the patient would have experienced a MACE within 3 years if they had been assigned to one of the two treatment strategies. Staying on SGLT2 inhibitors for 3 years is an example of a static treatment regime, but, more generally, a regime is a treatment-decision function that maps patient history to a treatment decision over time.

We are concerned with a setting described in \citet{rytgaardContinuoustimeTargetedMinimum2022} where interventions modify treatment actions at decision times but leave the mechanism for the occurrence of decision opportunities unchanged. Examples include protocols of randomized controlled trials with scheduled visits and emulated target trials where people visit doctors as they usually would, but doctors only assign the treatment that the intervention specifies. Note that leaving the mechanism for decision opportunities unchanged does not require that future decision opportunities stay the same when treatment is changed: stopping treatment for a patient may lead to an adverse event that could trigger the next doctor visit earlier than if the patient had continued treatment.

\citet{rytgaardContinuoustimeTargetedMinimum2022} develop an estimator for a target parameter reflecting the effects of an intervention on the \(\tau\)-year outcome risk within that setting. However, they do not provide a mathematical argument for the identifiability of the causal estimand. \citet{ryalenPotentialOutcomes} develop a potential outcomes framework for causal inference in continuous time based on marked point processes. While \citet{ryalenPotentialOutcomes} consider many other settings and interventions, they also identify a closely related causal parameter. It differs from that of \citet{rytgaardContinuoustimeTargetedMinimum2022} in that treatment is allocated after each visit, allowing time for clinical assessment. \citet{Oganisian1}, \citet{Oganisian2026}, and \citet{fernandezmorales2026bayesian} also describe identification criteria in terms of potential outcomes in continuous time. Their formulations describe a sequence of visits at which covariates are measured before treatment is chosen within those visits. In contrast, \citet{rytgaardContinuoustimeTargetedMinimum2022} distinguish treatment-decision times from covariate-measurement times, allowing covariates to be measured without a treatment decision being made and vice versa.

Here we examine identification criteria for the intervention-specific target parameter of \citet{rytgaardContinuoustimeTargetedMinimum2022} in the uncensored setting. We start by reviewing the discrete-time setting \citep{robins1986}. Robins' identification arguments rely on the consistency, exchangeability, and positivity assumptions. A sufficient condition for discrete-time exchangeability is a conditional independence statement about treatment decisions at any time point being independent of the potential outcome given the prior history. Another way of stating this is that the conditional distribution of treatment at any time point given the prior history and the potential outcome only depends on the prior history. We show that the transition from discrete time to continuous time naturally leads to exchangeability being characterized by a condition on Radon-Nikodym derivatives or kernels of the treatment assignment random measure. We refer to this as the kernel exchangeability condition.

 The potential outcome is a continuous-time stochastic process over a compact time interval. In addition to the usual conditions, \citet{ryalenPotentialOutcomes} introduced likelihood ratio regularity to identify mean potential outcomes in continuous time. We revisit the identification arguments of \citet{ryalenPotentialOutcomes} and show that the target parameter in \citet{rytgaardContinuoustimeTargetedMinimum2022} admits a causal interpretation in terms of a mean potential outcome in continuous time, under the assumptions of consistency, kernel exchangeability, positivity, and likelihood ratio regularity. Both the continuous-time positivity and consistency conditions are analogous to their discrete-time counterparts.

To assess kernel exchangeability we show that fine-grid sequential randomization (FGSR), which is an adaptation of the finite-time sequential randomization (FTSR) condition of \citet{zhang2011causal}, is a sufficient condition for kernel exchangeability. FGSR states that the discrete-time version of the exchangeability condition holds on every sufficiently fine time grid, where the discrete-time data are given as the observed data processes evaluated at each time point in the grid. \citet{zhang2011causal} consider FTSR for structural nested models \citep{robins1989analysis,lok2004estimating}.

We present sequential conditional independence criteria indexed by the chronological sequence of all events and show that they are equivalent to kernel exchangeability. Related event-indexed criteria have been considered by \citet{Oganisian1}, \citet{Oganisian2026}, and \citet{fernandezmorales2026bayesian}. We compare our criteria with the conditional independence condition of \citet{ryalenPotentialOutcomes}, stated at each treatment allocation time, and discuss the related sequential exchangeability condition in \citet{rytgaardContinuoustimeTargetedMinimum2022}. The presented sequential exchangeability conditions, which are stated as conditional independence conditions across events, treatment events, or calendar time (FGSR), are similar in interpretation to the discrete-time exchangeability condition and thus may be easier to check for subject-matter experts than the kernel exchangeability condition considered in this article.

Finally, we use our sequential exchangeability condition stated in terms of conditional independence to illustrate that consistency and kernel exchangeability place no implicit restrictions on the observed data distribution using the approach in discrete time by \citet{RobinsLongitudinal2001}.

\section{\texorpdfstring{Notation and setup}{Notation and setup}}\label{section:notation}

Let \(\mathopen{}\left( \Omega ,\allowbreak  \mathcal{F},\allowbreak  P\right)\mathclose{}\) be a probability space. All measurements are assumed to take place over a finite time interval \(\mathcal{T} = \mathopen{}\left[ 0,\allowbreak  \tau \right]\mathclose{}\). We define a treatment process \(A: \Omega  \times  \mathcal{T} \to  \mathcal{A} = \mathopen{}\left\{ {a}_{1},\allowbreak  \ldots ,\allowbreak  {a}_{J}\right\}\mathclose{}  \subset  \mathbb{R}\) with values in a finite set and a covariate process \(L: \Omega  \times  \mathcal{T} \to  \mathcal{L} \subset  {\mathbb{R} }^{{d}_{l}}\) with values in a compact set \(\mathcal{L}\) equipped with the Borel sigma-algebra, omitting \(\omega  \in  \Omega\) from the notation when it is clear from context. The processes \(A\) and \(L\) are assumed to be right-continuous and piecewise constant. For \(x \in  \mathopen{}\left\{ a,\allowbreak \ell ,\allowbreak d\right\}\mathclose{}\), we define the counting processes \({N}^{x}: \Omega  \times  \mathcal{T} \to  {\mathbb{N} }_{0}\). \({N}^{a} \mathopen{}\left( t\right)\mathclose{}\), \({N}^{\ell}\)\(\mathopen{}\left( t\right)\mathclose{}\), and \({N}^{d} \mathopen{}\left( t\right)\mathclose{}\) denote the number of treatment decisions, the number of covariate measurements, and the number of terminal events (0/1), respectively, up to time \(t\). Letting \(\Delta  f \mathopen{}\left( t\right)\mathclose{}  = f\mathopen{}\left( t\right)\mathclose{} - f\mathopen{}\left( t- \right)\mathclose{}\), we assume that \(\mathopen{}\left( {N}^{a},\allowbreak  {N}^{\ell},\allowbreak  {N}^{d}\right)\mathclose{}\) is a multivariate simple counting process, meaning that \(\Delta  {N}^{x} \Delta  {N}^{z} = 0\) for \(x \neq  z\) and \(x,\allowbreak  z \in  \mathopen{}\left\{ a,\allowbreak  \ell ,\allowbreak  d\right\}\mathclose{}\) and that \(\Delta  {N}^{x} \leq  1\) for \(x=a,\allowbreak  \ell ,\allowbreak  d\). From a clinical perspective, it is natural to assume that treatment decisions and covariate measurements do not occur exactly at the same time: A doctor would usually first take new measurements and then make a treatment decision.

We assume throughout that the total number of jumps in the time interval is almost surely finite: 
\begin{equation}
P \mathopen{}\left( \sum _{x=a,\ell ,d} {N}^{x} \mathopen{}\left( \tau \right)\mathclose{}  < \infty \right)\mathclose{}  = 1.\label{assumption:no_explosions}
\end{equation}
  We impose that \(\Delta  A \mathopen{}\left( t\right)\mathclose{}  \neq  0\) only if \(\Delta  {N}^{a} \mathopen{}\left( t\right)\mathclose{}  \neq  0\) and \(\Delta  L \mathopen{}\left( t\right)\mathclose{}  \neq  0\) only if \(\Delta  {N}^{\ell} \mathopen{}\left( t\right)\mathclose{}  \neq  0\). The first condition states that treatment can only change at treatment-decision times. The second condition states that measured covariates can only change when they are measured.

We define \(X \mathopen{}\left( t\right)\mathclose{} = \mathopen{}\left( L \mathopen{}\left( t\right)\mathclose{} ,\allowbreak  {N}^{a} \mathopen{}\left( t\right)\mathclose{} ,\allowbreak  {N}^{\ell} \mathopen{}\left( t\right)\mathclose{} ,\allowbreak  {N}^{d} \mathopen{}\left( t\right)\mathclose{} \right)\mathclose{}\) such that observed data are given by the process \({\mathopen{}\left( X \mathopen{}\left( t\right)\mathclose{} ,\allowbreak  A \mathopen{}\left( t\right)\mathclose{} \right)\mathclose{} }_{t \in  \mathcal{T}}\). We denote by \({T}^{d}\) the jump time of \({N}^{d}\) and refer to it as the \emph{terminal event time}. We assume that the outcome process \(Y\) is defined as \(Y \mathopen{}\left( t\right)\mathclose{}  = y \mathopen{}\left( {\mathopen{}\left( X \mathopen{}\left( s \wedge  t\right)\mathclose{} \right)\mathclose{} }_{s \in  \mathcal{T}},\allowbreak  t\right)\mathclose{}\) for some measurable function \(y\). To simplify the presentation of the proofs and to avoid baseline exchangeability and positivity conditions, we assume that at time zero every subject initiates the same treatment \(A \mathopen{}\left( 0\right)\mathclose{} ={a}_{0}\) for some constant \({a}_{0} \in  \mathcal{A}\). In Section~\ref{section:allowing-baseline-treatment}, we discuss interventions on baseline treatment and highlight where the proofs for the main result need to be adapted.

We denote by \({\mathcal{C}}_{1} \vee  {\mathcal{C}}_{2}\) the smallest sigma-algebra containing both \({\mathcal{C}}_{1}\) and \({\mathcal{C}}_{2}\), where \({\mathcal{C}}_{1} \subset  \mathcal{F}\) and \({\mathcal{C}}_{2} \subset  \mathcal{F}\) are two sub-sigma-algebras. Following \citet{ryalenPotentialOutcomes}, for events \(F \in  \mathcal{F}\) and \(E \in  \mathcal{F}\) and two sub-\(\sigma\)-algebras \({\mathcal{F}}_{1},\allowbreak  {\mathcal{F}}_{2} \subset  \mathcal{F}\), we write \({\mathcal{F}}_{1} \perp  E \mathrel{\mkern1mu|\mkern1mu} F,\allowbreak  {\mathcal{F}}_{2}\) if the conditional independence statement \({\mathcal{F}}_{1} \perp  E \mathrel{\mkern1mu|\mkern1mu} {\mathcal{F}}_{2}\) holds in the conditional law \(P \mathopen{}\left( \cdot  \mathrel{\mkern1mu|\mkern1mu} F\right)\mathclose{}  = \frac{P \mathopen{}\left( \cdot  \cap  F\right)\mathclose{} }{P \mathopen{}\left( F\right)\mathclose{} }\) whenever \(P \mathopen{}\left( F\right)\mathclose{}  > 0\) (if \(P \mathopen{}\left( F\right)\mathclose{}  = 0\), the statement is taken to hold vacuously). We write \(X=Y\) on \(A \in  \mathcal{F}\) \(P\)-a.s. if \(\mathds{1} \mathopen{}\left\{ A\right\}\mathclose{}  X = \mathds{1} \mathopen{}\left\{ A\right\}\mathclose{}  Y\) \(P\)-a.s.

Let \({T}^{a}_{\mathopen{}\left( 1\right)\mathclose{} } \leq  {T}^{a}_{\mathopen{}\left( 2\right)\mathclose{} } \leq  \ldots\) denote the jump times of \({N}^{a}\) on \(\mathcal{T}\). We define the treatment-assignment random measure \({N}^{A}\) on \(\mathcal{T} \times  \mathcal{A}\) as 
\begin{equation}
{N}^{A} \mathopen{}\left( \,\mathrm{d} \mathopen{}\left( t, a\right)\mathclose{} \right)\mathclose{}  = \sum _{k: {T}^{a}_{\mathopen{}\left( k\right)\mathclose{} } \leq  \tau } {\delta }_{\mathopen{}\left( {T}^{a}_{\mathopen{}\left( k\right)\mathclose{} } , A \mathopen{}\left( {T}^{a}_{\mathopen{}\left( k\right)\mathclose{} }\right)\mathclose{} \right)\mathclose{} } \mathopen{}\left( \,\mathrm{d} \mathopen{}\left( t, a\right)\mathclose{} \right)\mathclose{} ,\label{eq:randommeasure}
\end{equation}
  where \({\delta }_{z}\) is the Dirac measure at \(z\). The interpretation is that \({N}^{A} \mathopen{}\left( \mathopen{}\left( 0,\allowbreak  t\right]\mathclose{}  \times  B\right)\mathclose{}  = \int _{\mathopen{}\left( 0,\allowbreak  t\right]\mathclose{}  \times  B} \sum _{k: {T}^{a}_{\mathopen{}\left( k\right)\mathclose{} } \leq  \tau } {\delta }_{\mathopen{}\left( {T}^{a}_{\mathopen{}\left( k\right)\mathclose{} } ,\allowbreak  A \mathopen{}\left( {T}^{a}_{\mathopen{}\left( k\right)\mathclose{} }\right)\mathclose{} \right)\mathclose{} } \mathopen{}\left( \,\allowbreak \mathrm{d} \mathopen{}\left( s,\allowbreak  a\right)\mathclose{} \right)\mathclose{}\) counts the number of times that a treatment assignment takes values in the set \(B\) up to and including time \(t\). For a given filtration \(\mathcal{G} = {\mathopen{}\left( {\mathcal{G}}_{t}\right)\mathclose{} }_{t \in  \mathcal{T}}\), we denote by \({\Lambda}^{a} \mathopen{}\left( \,\allowbreak \mathrm{d} t;\allowbreak  \mathcal{G}\right)\mathclose{}\) the \(P\)-\({\mathcal{G}}_{t}\)-compensator \citep{last1995marked} of \({N}^{a} \mathopen{}\left( \,\allowbreak \mathrm{d} t\right)\mathclose{}\) and we assume throughout that there exists a \({\mathcal{G}}_{t}\)-predictable stochastic kernel \({\pi }_{t} \mathopen{}\left( \,\allowbreak \mathrm{d} a;\allowbreak  \mathcal{G}\right)\mathclose{}\) such that 
\begin{equation}
\begin{aligned}{\Lambda}^{A} \mathopen{}\left( \,\mathrm{d} \mathopen{}\left( t, a\right)\mathclose{} ; \mathcal{G}\right)\mathclose{}  = {\pi }_{t} \mathopen{}\left( \,\mathrm{d} a; \mathcal{G}\right)\mathclose{}  {\Lambda}^{a} \mathopen{}\left( \,\mathrm{d} t; \mathcal{G}\right)\mathclose{}  \\\end{aligned}\label{eq:kernels-A}
\end{equation}
  is the \(P\)-\({\mathcal{G}}_{t}\)-compensator of \({N}^{A} \mathopen{}\left( \,\allowbreak \mathrm{d} \mathopen{}\left( t,\allowbreak  a\right)\mathclose{} \right)\mathclose{}\) and such that \(P\)-a.s. for all \(t \in  \mathcal{T}\) 
\begin{equation}
{\pi }_{t} \mathopen{}\left( \mathcal{A} ; \mathcal{G}\right)\mathclose{}  = 1,\label{eq:stochastic-kernel}
\end{equation}
  where the notation in \eqref{eq:kernels-A} means that \(\int _{\mathopen{}\left( 0,\allowbreak  t\right]\mathclose{}  \times  B} {\Lambda}^{A} \mathopen{}\left( \,\allowbreak \mathrm{d} \mathopen{}\left( s,\allowbreak  a\right)\mathclose{} ;\allowbreak  \mathcal{G}\right)\mathclose{}  = \int _{\mathopen{}\left( 0,\allowbreak  t\right]\mathclose{} } \int _{B} {\pi }_{s} \mathopen{}\left( \,\allowbreak \mathrm{d} a;\allowbreak  \mathcal{G}\right)\mathclose{}  {\Lambda}^{a} \mathopen{}\left( \,\allowbreak \mathrm{d} s;\allowbreak  \mathcal{G}\right)\mathclose{}\). The kernel \({\pi }_{t} \mathopen{}\left( \,\allowbreak \mathrm{d} a;\allowbreak  \mathcal{G}\right)\mathclose{}\) exists under mild conditions (Theorem 4.2.1 of \citet{last1995marked}) and describes the treatment choice at a visit. We assume that the compensator of the visit process is of finite variation, i.e., \({\Lambda}^{a} \mathopen{}\left( \mathopen{}\left( 0,\allowbreak  t\right]\mathclose{} ;\allowbreak  \mathcal{G}\right)\mathclose{}  < \infty\) for all \(t \in  \mathcal{T}\). We have the relations 
\begin{equation}
{\pi }_{t} \mathopen{}\left( \,\mathrm{d} a; \mathcal{G}\right)\mathclose{}  = {\mathbb{E}}_{P} \mathopen{}\left[ \mathds{1} \mathopen{}\left\{ A\mathopen{}\left( t\right)\mathclose{}  \in  \,\mathrm{d} a\right\}\mathclose{}  \mathrel{\mkern1mu|\mkern1mu} {\mathcal{G}}_{t- }, \Delta  {N}^{a} \mathopen{}\left( t\right)\mathclose{}  = 1\right]\mathclose{} ,\label{eq:intuitive-kernel}
\end{equation}
  and \({\Lambda}^{a} \mathopen{}\left( \,\allowbreak \mathrm{d} t;\allowbreak  \mathcal{G}\right)\mathclose{}  = {\mathbb{E}}_{P} \mathopen{}\left[ {N}^{a} \mathopen{}\left( \,\allowbreak \mathrm{d} t\right)\mathclose{}  \mathrel{\mkern1mu|\mkern1mu} {\mathcal{G}}_{t- }\right]\mathclose{}\) heuristically with respect to \(\mathcal{G}\).

\section{\texorpdfstring{Identification of the mean potential outcome}{Identification of the mean potential outcome}}\label{section:identification}

In this section, we define the regime \(g\) and the corresponding potential outcome \({Y}^{g}\). We present a formal result on the identification of the mean potential outcome under a continuous-time treatment intervention through the observed data distribution of \(X\) and \(A\). To motivate the concepts and assumptions needed in continuous time, we start by reviewing exchangeability in the discrete-time setting.

\subsection{\texorpdfstring{Discrete-time exchangeability}{Discrete-time exchangeability}}\label{section:discrete-time}

Suppose that we have data observed at discrete time points \(t=0,\allowbreak  1,\allowbreak \ldots ,\allowbreak  K\), represented by a temporally ordered dataset \(\mathopen{}\left( {L}_{0},\allowbreak  {A}_{0},\allowbreak  {L}_{1},\allowbreak  {A}_{1},\allowbreak  \ldots ,\allowbreak  {A}_{K- 1},\allowbreak  Y\right)\mathclose{}\), where \({L}_{k}\) denotes the covariates at time \(k\), \({A}_{k}\) denotes treatment at time \(k\), and \(Y\) denotes the outcome of interest. Robins \citep{robins1986,robins2000marginal,RobinsLongitudinal2001} provides a mathematical framework for defining potential outcomes and treatment regimes in discrete time.     To simplify, let us assume that we are interested in the regime that specifies staying on treatment option \(1\) for all time points \(k=1,\allowbreak  \ldots ,\allowbreak  K- 1\). We let \({Y}^{g}\) denote the potential outcome under this treatment regime, that is, the outcome that would have been observed if, at each time point \(k=1,\allowbreak  \ldots ,\allowbreak  K- 1\), \({A}_{k}\) had been set to treatment option \(1\). When the processes only change at discrete time points \(0 = {t}_{0} < {t}_{1} < \ldots  < {t}_{K- 1} < \tau\), we can use the framework of \citet{robins1986} with \({A}_{k} = A \mathopen{}\left( {t}_{k}\right)\mathclose{}\) and \({L}_{k} = X\mathopen{}\left( {t}_{k}\right)\mathclose{}\) to provide identification via the consistency, exchangeability, and positivity assumptions. Here, we focus only on the exchangeability assumption. Proposition~\ref{thm:discrete-identification} illustrates the relation between the discrete-time exchangeability condition \eqref{eq:discrete-identification} and the kernel condition (Assumption~\ref{assumption:exchangeability}) that we introduce in the next subsection when the discrete-time processes satisfy the restrictions given in Section~\ref{section:notation}. The situation is considered only for illustrative purposes as it is unlikely that the processes only change at fixed discrete time points. Note that we would normally use \(X \mathopen{}\left( {t}_{j}\right)\mathclose{}\) in the conditioning set in \eqref{eq:discrete-identification}, but because of the restrictions on the processes in Section~\ref{section:notation}, \(X \mathopen{}\left( {t}_{j}\right)\mathclose{}\) only enters through \(\Delta  {N}^{a} \mathopen{}\left( {t}_{j}\right)\mathclose{}  = 1\).

\begin{arxivtheorem}{proposition}{Proposition}{Exchangeability in discrete time}\label{thm:discrete-identification}
For purposes of illustration, assume that \(\mathcal{A} = \mathopen{}\left\{ 0,\allowbreak 1\right\}\mathclose{}\) and \({a}_{0} = 1\). Assume that the processes can only change at the discrete time points, that is, \(\mathopen{}\left( X,\allowbreak  A\right)\mathclose{}  \mathopen{}\left( t\right)\mathclose{}  = \mathopen{}\left( X,\allowbreak  A\right)\mathclose{}  \mathopen{}\left( {t}_{j}\right)\mathclose{}\) for \(t \in  \mathopen{}\left[ {t}_{j},\allowbreak  {t}_{j+1}\right)\mathclose{}\) and \(j=0,\allowbreak  \ldots ,\allowbreak  K- 1\) for a time grid \(0 = {t}_{0} < {t}_{1} < \ldots  < {t}_{K} = \tau\) and \(P \mathopen{}\left( \Delta  {N}^{a} \mathopen{}\left( \tau \right)\mathclose{}  = 1\right)\mathclose{}  = 0\). Let \({\mathcal{F}}_{t} = \sigma \mathopen{}\left( X \mathopen{}\left( s\right)\mathclose{} ,\allowbreak  A \mathopen{}\left( s\right)\mathclose{} ,\allowbreak  s \leq  t\right)\mathclose{}\) and \({\mathcal{H}}_{t} = {\mathcal{F}}_{t} \vee  \sigma \mathopen{}\left( {Y}^{g}\right)\mathclose{}\). Then 
\begin{equation}
\mathopen{}\left( A \mathopen{}\left( {t}_{j}\right)\mathclose{}  = 1\right)\mathclose{}  \perp  {Y}^{g} \mathrel{\mkern1mu|\mkern1mu} \Delta  {N}^{a} \mathopen{}\left( {t}_{j}\right)\mathclose{}  = 1, A \mathopen{}\left( {t}_{j- 1}\right)\mathclose{}  = 1, X \mathopen{}\left( {t}_{j- 1}\right)\mathclose{} , \ldots , A \mathopen{}\left( {t}_{0}\right)\mathclose{}  = 1, L \mathopen{}\left( {t}_{0}\right)\mathclose{} ,\label{eq:discrete-identification}
\end{equation}
  for all \(j = 1,\allowbreak  \ldots ,\allowbreak  K- 1\) if and only if 
\begin{equation}
\mathds{1} \mathopen{}\left\{ \Delta  {N}^{a} \mathopen{}\left( t\right)\mathclose{}  = 1\right\}\mathclose{}  {\pi }_{t \wedge  {T}^{G}} \mathopen{}\left( \mathopen{}\left\{ 1\right\}\mathclose{} ; \mathcal{F}\right)\mathclose{}  = \mathds{1} \mathopen{}\left\{ \Delta  {N}^{a} \mathopen{}\left( t\right)\mathclose{}  = 1\right\}\mathclose{}  {\pi }_{t \wedge  {T}^{G}} \mathopen{}\left( \mathopen{}\left\{ 1\right\}\mathclose{} ; \mathcal{H}\right)\mathclose{}\label{eq:kernel-agreement-discrete-time}
\end{equation}
  \(P\)-a.s. for a choice of predictable kernels \({\pi }_{t} \mathopen{}\left( \,\allowbreak \mathrm{d} a;\allowbreak  \mathcal{F}\right)\mathclose{}\) and \({\pi }_{t} \mathopen{}\left( \,\allowbreak \mathrm{d} a;\allowbreak  \mathcal{H}\right)\mathclose{}\) satisfying \eqref{eq:kernels-A} and \eqref{eq:stochastic-kernel}, where \({T}^{G} = \inf  \mathopen{}\left\{ t \in  \mathopen{}\left\{ {t}_{1},\allowbreak  \ldots ,\allowbreak  {t}_{K- 1}\right\}\mathclose{}  \mathrel{\mkern1mu|\mkern1mu} \Delta  {N}^{a} \mathopen{}\left( t\right)\mathclose{}  > 0,\allowbreak  A \mathopen{}\left( t\right)\mathclose{}  \neq  1\right\}\mathclose{}\) is the time of deviation (\({T}^{G} = \infty\) if there exists no such \(t\)).
\end{arxivtheorem}

\begin{proof}[Proof]
The proof is deferred to Section~\ref{section:proof-discrete}.
\end{proof}

\subsection{\texorpdfstring{Continuous-time identification}{Continuous-time identification}}\label{section:identification-result}

We now define treatment regimes in continuous time and the corresponding potential outcomes, and provide the main identification result. In our continuous-time setting, a treatment regime \(g\) is a measurable function that specifies the treatment at every jump time \(t\) of \({N}^{a}\) based on the prior history of \(\mathopen{}\left( A,\allowbreak X\right)\mathclose{}\) up to time \(t\). For an individual with prior history \({\mathopen{}\left( A\mathopen{}\left( s\right)\mathclose{} ,\allowbreak  X \mathopen{}\left( s\right)\mathclose{} \right)\mathclose{} }_{s < t}\), the value of the treatment decision is given by \(G \mathopen{}\left( t\right)\mathclose{}  \coloneqq  g \mathopen{}\left( t,\allowbreak  {\mathopen{}\left( A\mathopen{}\left( s \wedge  \mathopen{}\left( t- \right)\mathclose{} \right)\mathclose{} ,\allowbreak  X \mathopen{}\left( s \wedge  \mathopen{}\left( t- \right)\mathclose{} \right)\mathclose{} \right)\mathclose{} }_{s \in  \mathcal{T}}\right)\mathclose{}\), where \(\mathopen{}\left( A,\allowbreak  X\right)\mathclose{}  \mathopen{}\left( s \wedge  \mathopen{}\left( t- \right)\mathclose{} \right)\mathclose{}  = \mathopen{}\left( A,\allowbreak  X\right)\mathclose{}  \mathopen{}\left( s\right)\mathclose{}\) for \(s < t\) and \(\mathopen{}\left( A,\allowbreak  X\right)\mathclose{}  \mathopen{}\left( s \wedge  \mathopen{}\left( t- \right)\mathclose{} \right)\mathclose{}  = \mathopen{}\left( A,\allowbreak  X\right)\mathclose{}  \mathopen{}\left( t- \right)\mathclose{}\) for \(s \geq  t\).

For instance, \(g \mathopen{}\left( \cdot \right)\mathclose{}  \equiv  {a}_{i}\) would represent a static treatment regime which assigns treatment \({a}_{i}\) at all treatment-decision times. More generally, a static regime defines \(G\) to be a deterministic function of time. Dynamic treatment regimes are more general and do not require \(G\) to be non-random. For example, a dynamic regime may specify \(G \mathopen{}\left( t\right)\mathclose{}  = \mathds{1} \mathopen{}\left\{ {L}^{1} \mathopen{}\left( t- \right)\mathclose{}  > c\right\}\mathclose{}\) for some specified constant \(c>0\) with \(\mathcal{A}=\mathopen{}\left\{ 0,\allowbreak 1\right\}\mathclose{}\), that is, to treat with treatment option 1 if a time-varying covariate \({L}^{1}\) is above a certain threshold \(c\).

The potential outcome process under treatment regime \(g\) is denoted by \({X}^{g} = \mathopen{}\left( {X}^{g} \mathopen{}\left( t\right)\mathclose{} ,\allowbreak  t \in  \mathcal{T}\right)\mathclose{}\). Its outcome component is defined as \({Y}^{g} \mathopen{}\left( t\right)\mathclose{}  = y \mathopen{}\left( {\mathopen{}\left( {X}^{g} \mathopen{}\left( s \wedge  t\right)\mathclose{} \right)\mathclose{} }_{s \in  \mathcal{T}},\allowbreak  t\right)\mathclose{}\). We focus here on the identification of the distribution of this potential outcome process \({Y}^{g}\) under a treatment regime \(g\), which includes the mean potential outcome at a given time point as a special case.

Let \({\mathcal{F}}_{t} = \sigma \mathopen{}\left( X\mathopen{}\left( s\right)\mathclose{} ,\allowbreak  A \mathopen{}\left( s\right)\mathclose{} ,\allowbreak  s \leq  t\right)\mathclose{}\) denote the natural filtration of the observed data and \({\mathcal{H}}_{t} = {\mathcal{F}}_{t} \vee  \sigma \mathopen{}\left( {Y}^{g}\right)\mathclose{}\), which is the filtration that adds information about the complete potential outcome process \({Y}^{g}\) at \(t=0\). Following \citet{ryalenPotentialOutcomes}, we define the \({\mathcal{F}}_{t}\)-stopping time \({T}^{G} = \inf  \mathopen{}\left\{ t > 0 \mathrel{\mkern1mu|\mkern1mu} \Delta  {N}^{a} \mathopen{}\left( t\right)\mathclose{}  > 0,\allowbreak  A \mathopen{}\left( t\right)\mathclose{}  \neq  G \mathopen{}\left( t\right)\mathclose{} \right\}\mathclose{}\) as the first time at which a subject no longer follows the treatment regime \(g\). We provide four assumptions for identification: consistency (Assumption~\ref{assumption:consistency}), kernel exchangeability (Assumption~\ref{assumption:exchangeability}), positivity (Assumption~\ref{assumption:positivity}), and likelihood ratio regularity. Consistency states that the potential outcome process \({Y}^{g}\) is equal almost surely to the observed outcome process \(Y\) up to the time of deviation \({T}^{G}\). \citet{ryalenPotentialOutcomes} consider a technically weaker consistency condition, where the weak inequality is replaced by a strict inequality in Assumption~\ref{assumption:consistency}.

\begin{arxivtheorem}{assumption}{Assumption}{Consistency}\label{assumption:consistency}
For every \(t \in  \mathcal{T}\) and treatment regime \(g\), \(P\)-a.s., 
\[
{Y}^{g} \mathopen{}\left( t\right)\mathclose{}  \mathds{1} \mathopen{}\left\{ t \leq  {T}^{G}\right\}\mathclose{}  = Y \mathopen{}\left( t\right)\mathclose{}  \mathds{1} \mathopen{}\left\{ t \leq  {T}^{G}\right\}\mathclose{} .
\]
\end{arxivtheorem}

We define the kernel exchangeability condition as follows: 
\begin{arxivtheorem}{assumption}{Assumption}{Kernel exchangeability}\label{assumption:exchangeability}
For all treatment-decision times with \({T}^{a}_{\mathopen{}\left( m\right)\mathclose{} } \leq  \tau\), we have 
\[
{\pi }_{{T}^{a}_{\mathopen{}\left( m\right)\mathclose{} } \wedge  {T}^{G}} \mathopen{}\left( \mathopen{}\left\{ G \mathopen{}\left( {T}^{a}_{\mathopen{}\left( m\right)\mathclose{} } \wedge  {T}^{G}\right)\mathclose{} \right\}\mathclose{} ; \mathcal{F}\right)\mathclose{}  ={\pi }_{{T}^{a}_{\mathopen{}\left( m\right)\mathclose{} } \wedge  {T}^{G}} \mathopen{}\left( \mathopen{}\left\{ G \mathopen{}\left( {T}^{a}_{\mathopen{}\left( m\right)\mathclose{} } \wedge  {T}^{G}\right)\mathclose{} \right\}\mathclose{} ; \mathcal{H}\right)\mathclose{}  \mkern18.0mu  P - \text{ a.s. }
\]
\end{arxivtheorem}

We show in Section~\ref{section:ryalenExchangeability} that the exchangeability condition in \citet{ryalenPotentialOutcomes}, applied to \(\mathds{1} \mathopen{}\left\{ {T}^{G} \leq  t\right\}\mathclose{}\), is equivalent to Assumption~\ref{assumption:exchangeability} when treatment-decision times are predictable with respect to the observed data filtration. We discuss the interpretation of kernel exchangeability in Section~\ref{section:checkingexchangeability}.

For identification of the distribution of the potential outcome process \({Y}^{g}\), it suffices that kernel exchangeability holds for \({Y}^{g}\) instead of the full potential outcome process \({X}^{g}\) (which might additionally include competing events and side effects). A corresponding condition for the full potential outcome process implies Assumption~\ref{assumption:exchangeability} as \({Y}^{g}\) is a measurable function of \({X}^{g}\) (see Theorem~\ref{thm:sequentialcriterion} below), but based on the observation in \citet[p. 1793]{RobinsLongitudinal2001} in discrete time we conjecture that the converse does not hold in general. However, based on observed data alone, it is always possible to construct potential outcomes such that kernel exchangeability for \({X}^{g}\) and the consistency condition hold (see Theorem~\ref{thm:existencecounterfactuals}). It is possible to use \({Y}^{g} \mathopen{}\left( \tau \right)\mathclose{}\) instead of \({Y}^{g}\) in the kernel exchangeability condition if one is only interested in the distribution of the potential outcome at time \(\tau\). By the same reasoning as before, we hypothesize that using \({Y}^{g} \mathopen{}\left( \tau \right)\mathclose{}\) for kernel exchangeability is a weaker condition than using \({Y}^{g}\) for kernel exchangeability. To refer to each of these distinctions, we shall use the terms kernel exchangeability for \({X}^{g}\) (with \({\mathcal{H}}_{t} = {\mathcal{F}}_{t} \vee  \sigma \mathopen{}\left( {X}^{g}\right)\mathclose{}\) in Assumption~\ref{assumption:exchangeability}) and kernel exchangeability for \({Y}^{g} \mathopen{}\left( \tau \right)\mathclose{}\) (with \({\mathcal{H}}_{t} = {\mathcal{F}}_{t} \vee  \sigma \mathopen{}\left( {Y}^{g} \mathopen{}\left( \tau \right)\mathclose{} \right)\mathclose{}\) in Assumption~\ref{assumption:exchangeability}).    

One might think that exchangeability could be stated at any fixed (non-random) time \(t\) given that there is a treatment-decision time at time \(t\). Such a statement seems intuitively appealing, but may involve measure-theoretical difficulties: In continuous time, e.g., when \({N}^{a}\) has an \({\mathcal{F}}_{t}\)-intensity, the probability of time \(t\) being a treatment-decision time is 0, so we would be conditioning on a zero-probability event. This problem appears to be related to an issue raised in \citet{RobinsLongitudinal2001} in discrete time with continuous treatment values: To formulate well-defined identifiability conditions, the authors use a specific version of conditional distributions which are continuous in the history. In our case, we would intuitively replace the right-hand side of \eqref{eq:intuitive-kernel} with its left-hand side for the definition of kernel exchangeability.      

Let \(W \mathopen{}\left( t;\allowbreak  \mathcal{F}\right)\mathclose{}\) be the likelihood ratio process given by 
\begin{equation}
W \mathopen{}\left( t; \mathcal{F}\right)\mathclose{}  = \prod _{k: {T}^{a}_{\mathopen{}\left( k\right)\mathclose{} } \leq  t} \frac{\mathds{1} \mathopen{}\left\{ A \mathopen{}\left( {T}^{a}_{\mathopen{}\left( k\right)\mathclose{} }\right)\mathclose{} =G \mathopen{}\left( {T}^{a}_{\mathopen{}\left( k\right)\mathclose{} }\right)\mathclose{} \right\}\mathclose{} }{{\pi }_{{T}^{a}_{\mathopen{}\left( k\right)\mathclose{} }} \mathopen{}\left( \mathopen{}\left\{ G \mathopen{}\left( {T}^{a}_{\mathopen{}\left( k\right)\mathclose{} }\right)\mathclose{} \right\}\mathclose{} ; \mathcal{F}\right)\mathclose{} },\label{eq:likelihood-ratio-F}
\end{equation}
  with \(\frac{0}{0} = 0\). For \(W\mathopen{}\left( t;\allowbreak  \mathcal{F}\right)\mathclose{}\) to be well-defined, we need the positivity condition given in Assumption~\ref{assumption:positivity}. Intuitively, Assumption~\ref{assumption:positivity} states that the probability of receiving the treatment specified by the regime at a treatment-decision time is positive. The reason that we only need positivity to hold at the treatment-decision times before time \({T}^{G}\) is that the likelihood ratio process is exactly zero after the time of deviation \({T}^{G}\).

\begin{arxivtheorem}{assumption}{Assumption}{Positivity}\label{assumption:positivity}
We have that \({\pi }_{{T}^{a}_{\mathopen{}\left( k\right)\mathclose{} } \wedge  {T}^{G}} \mathopen{}\left( \mathopen{}\left\{ G \mathopen{}\left( {T}^{a}_{\mathopen{}\left( k\right)\mathclose{} } \wedge  {T}^{G}\right)\mathclose{} \right\}\mathclose{} ;\allowbreak  \mathcal{F}\right)\mathclose{}  > 0\) \(P\)-a.s. for all treatment-decision times with \({T}^{a}_{\mathopen{}\left( k\right)\mathclose{} } \leq  \tau\).
\end{arxivtheorem}

Likelihood ratio regularity \citep{ryalenPotentialOutcomes} is the last condition needed for identification. Likelihood ratio regularity states that \({\mathbb{E}}_{P} \mathopen{}\left[ W \mathopen{}\left( \tau ;\allowbreak  \mathcal{F}\right)\mathclose{} \right]\mathclose{}  = 1\). The condition does not appear in discrete time as it would follow directly from positivity (Assumption~\ref{assumption:positivity}) via explicit recursive conditioning. We impose it as a condition in continuous time as it does not necessarily follow from the other assumptions and is needed in the proof of Theorem~\ref{thm:identifiabilitymartingale}. Likelihood ratio regularity is, however, automatically satisfied in continuous time if there is a uniform bound on the number of treatment-decision times and if the treatment kernels at the treatment-decision times are bounded away from zero, i.e., \({\pi }_{{T}^{a}_{\mathopen{}\left( k\right)\mathclose{} }} \mathopen{}\left( \mathopen{}\left\{ G \mathopen{}\left( {T}^{a}_{\mathopen{}\left( k\right)\mathclose{} }\right)\mathclose{} \right\}\mathclose{} ;\allowbreak  \mathcal{F}\right)\mathclose{}  > \varepsilon\) for some \(\varepsilon  > 0\) \(P\)-a.s. for all \(k \in  \mathbb{N}\) with \({T}^{a}_{\mathopen{}\left( k\right)\mathclose{} } \leq  \tau  \wedge  {T}^{G}\). A proof of this statement is given in the appendix (Section~\ref{section:proof-positivity}).

\begin{arxivtheorem}{theorem}{Theorem}{}\label{thm:identifiabilitymartingale}
Suppose that \({\mathbb{E}}_{P} \mathopen{}\left[ W \mathopen{}\left( \tau ;\allowbreak  \mathcal{F}\right)\mathclose{} \right]\mathclose{}  = 1\) (\emph{likelihood ratio regularity} holds) and that Assumptions \ref{assumption:consistency}, \ref{assumption:exchangeability}, and \ref{assumption:positivity} hold. Then \(W \mathopen{}\left( t;\allowbreak  \mathcal{F}\right)\mathclose{}\) is a \(P\)-\({\mathcal{H}}_{t}\)-martingale and 
\begin{equation}
P \mathopen{}\left( {Y}^{g} \mathopen{}\left( {t}_{1}\right)\mathclose{}  \in  {B}_{1}, \ldots , {Y}^{g} \mathopen{}\left( {t}_{k}\right)\mathclose{}  \in  {B}_{k}\right)\mathclose{}  = {\mathbb{E}}_{P} \mathopen{}\left[ \mathds{1} \mathopen{}\left\{ Y \mathopen{}\left( {t}_{1}\right)\mathclose{}  \in  {B}_{1}, \ldots , Y \mathopen{}\left( {t}_{k}\right)\mathclose{}  \in  {B}_{k}\right\}\mathclose{}  W \mathopen{}\left( \tau ; \mathcal{F}\right)\mathclose{} \right]\mathclose{}\label{eq:identificationformula}
\end{equation}
  for all measurable sets \({B}_{1},\allowbreak  \ldots ,\allowbreak  {B}_{k}\) of \({\mathbb{R} }^{{d}_{y}}\) and all finite subsets \(\mathopen{}\left\{ {t}_{1},\allowbreak  \ldots ,\allowbreak  {t}_{k}\right\}\mathclose{}  \subset  \mathcal{T}\). The result holds regardless of whether the filtrations \(\mathcal{F}\) and \(\mathcal{H}\) are augmented to satisfy the "usual conditions" (being right-continuous filtrations containing all \(P\)-null sets \citep{protter2005stochastic}) or not.
\end{arxivtheorem}

\begin{proof}[Proof]
The proof is deferred to Section~\ref{section:proof-identifiable}.
\end{proof}

Theorem~\ref{thm:identifiabilitymartingale} generally provides identification for the mean potential outcome at time \(\tau\). Specifically, under the conditions of Theorem~\ref{thm:identifiabilitymartingale}, when \(Y\) is bounded, 
\begin{equation}
{\mathbb{E}}_{P} \mathopen{}\left[ {Y}^{g} \mathopen{}\left( \tau \right)\mathclose{} \right]\mathclose{}  = {\mathbb{E}}_{P} \mathopen{}\left[ W \mathopen{}\left( \tau ; \mathcal{F}\right)\mathclose{}  Y\mathopen{}\left( \tau \right)\mathclose{} \right]\mathclose{} .\label{eq:identification-mean}
\end{equation}
  Note that the right-hand side of \eqref{eq:identification-mean} corresponds to the inverse probability of treatment weighting (IPTW) representation of the target parameter of \citet{rytgaardContinuoustimeTargetedMinimum2022}.

\begin{arxivtheorem}{remark}{Remark}{}
The identification result in Theorem~\ref{thm:identifiabilitymartingale} also holds for kernel exchangeability for \({Y}^{g} \mathopen{}\left( \tau \right)\mathclose{}\) and kernel exchangeability for \({X}^{g}\). In the former case, \eqref{eq:identificationformula} would be restricted to hold for \(k=1\) and \({t}_{1} = \tau\).
\end{arxivtheorem}

\begin{arxivtheorem}{remark}{Remark}{}
The existence of a potential outcome process \({Y}^{g}\) is assumed in Theorem~\ref{thm:identifiabilitymartingale}. In Theorem~\ref{thm:existencecounterfactuals}, we demonstrate this is not a limitation. The theorem does not, however, establish that kernel exchangeability and consistency are scientifically plausible in any particular application. It merely means that kernel exchangeability and consistency cannot be ruled out based on the observed data alone.
\end{arxivtheorem}

\begin{arxivtheorem}{remark}{Remark}{}
A concern may be that the statistical functional defined on the right-hand side of \eqref{eq:identification-mean} is not well-defined since a kernel satisfying \eqref{eq:kernels-A} and \eqref{eq:stochastic-kernel} need not be \(P\)-a.s. unique and thus may lead to different values of the right-hand side of \eqref{eq:identification-mean} if different kernels are used. However, if \({\pi }_{t} \mathopen{}\left( \cdot ;\allowbreak  \mathcal{F}\right)\mathclose{}\) and \({\pi }^{\prime }_{t} \mathopen{}\left( \cdot ;\allowbreak  \mathcal{F}\right)\mathclose{}\) are two different choices of kernels, both satisfying \eqref{eq:kernels-A} and \eqref{eq:stochastic-kernel}, then Lemma~\ref{lemma:choice-independence} of the supplementary material shows that 
\[
\begin{aligned}&{\mathbb{E}}_{P} \mathopen{}\left[ Y \mathopen{}\left( \tau \right)\mathclose{}  \prod _{k: {T}^{a}_{\mathopen{}\left( k\right)\mathclose{} } \leq  \tau } \frac{\mathds{1} \mathopen{}\left\{ A \mathopen{}\left( {T}^{a}_{\mathopen{}\left( k\right)\mathclose{} }\right)\mathclose{} =G \mathopen{}\left( {T}^{a}_{\mathopen{}\left( k\right)\mathclose{} }\right)\mathclose{} \right\}\mathclose{} }{{\pi }_{{T}^{a}_{\mathopen{}\left( k\right)\mathclose{} }} \mathopen{}\left( \mathopen{}\left\{ G \mathopen{}\left( {T}^{a}_{\mathopen{}\left( k\right)\mathclose{} }\right)\mathclose{} \right\}\mathclose{} ; \mathcal{F}\right)\mathclose{} }\right]\mathclose{}  = {\mathbb{E}}_{P} \mathopen{}\left[ Y \mathopen{}\left( \tau \right)\mathclose{}  \prod _{k: {T}^{a}_{\mathopen{}\left( k\right)\mathclose{} } \leq  \tau } \frac{\mathds{1} \mathopen{}\left\{ A \mathopen{}\left( {T}^{a}_{\mathopen{}\left( k\right)\mathclose{} }\right)\mathclose{} =G \mathopen{}\left( {T}^{a}_{\mathopen{}\left( k\right)\mathclose{} }\right)\mathclose{} \right\}\mathclose{} }{{\pi }^{\prime }_{{T}^{a}_{\mathopen{}\left( k\right)\mathclose{} }} \mathopen{}\left( \mathopen{}\left\{ G \mathopen{}\left( {T}^{a}_{\mathopen{}\left( k\right)\mathclose{} }\right)\mathclose{} \right\}\mathclose{} ; \mathcal{F}\right)\mathclose{} }\right]\mathclose{} .\end{aligned}
\]
  This possibility is discussed by \citet{RobinsLongitudinal2001} in discrete time for continuously valued treatments.  This shows that kernels are indeed the right objects to ensure a well-defined identification functional.
\end{arxivtheorem}

\section{\texorpdfstring{Justifying the kernel exchangeability condition}{Justifying the kernel exchangeability condition}}\label{section:checkingexchangeability}

We examine how the kernel exchangeability condition (Assumption~\ref{assumption:exchangeability}) can be justified through fine-grid sequential randomization and characterized through sequential criteria. An overview of the relationships between the different exchangeability formulations is given in Table~\ref{tab:exchangeability-overview}.

\begin{table}[H]
\centering
\begin{minipage}{\dimexpr\linewidth-46bp\relax}\centering
\iflatexml
\begin{tabular}{lcc}
\textbf{\textbf{Formulation}} & \textbf{\textbf{Equivalence/sufficiency}} & \textbf{\textbf{Additional conditions}} \\
Kernel exchangeability & Reference & No \\
Fine-grid sequential randomization & Sufficient for \({Y}^{g} \mathopen{}\left( \tau \right)\mathclose{}\) & Yes (intensity regularity conditions) \\
Event-indexed conditions \eqref{eq:sequentialcriterion-treatevent} and \eqref{eq:car} & Equivalent & No \\
Treatment-decision-indexed condition \eqref{eq:sequentialcriterion-rytgaard} & Sufficient for \({Y}^{g} \mathopen{}\left( \tau \right)\mathclose{}\) & Yes (\({N}^{a} \mathopen{}\left( t\right)\mathclose{}\) \({\mathcal{F}}_{t}\)-predictable) \\
Treatment-decision-indexed condition \eqref{eq:predictableexchangeability} & Equivalent & Yes (\({N}^{a} \mathopen{}\left( t\right)\mathclose{}\) \({\mathcal{F}}_{t}\)-predictable) \\
\end{tabular}
\else
\tablewithinwidth{{\edef\savedarrayrulewidth{\the\arrayrulewidth}\arrayrulecolor[gray]{0}\setlength{\arrayrulewidth}{0.4pt}\setlength{\tabcolsep}{4bp}\renewcommand{\arraystretch}{1.4}\begin{tabular}{@{}lcc@{}}
\toprule
\textbf{\textbf{Formulation}} & \textbf{\textbf{Equivalence/sufficiency}} & \textbf{\textbf{Additional conditions}} \\
\midrule
Kernel exchangeability & Reference & No \\
Fine-grid sequential randomization & Sufficient for \({Y}^{g} \mathopen{}\left( \tau \right)\mathclose{}\) & Yes (intensity regularity conditions) \\
Event-indexed conditions \eqref{eq:sequentialcriterion-treatevent} and \eqref{eq:car} & Equivalent & No \\
Treatment-decision-indexed condition \eqref{eq:sequentialcriterion-rytgaard} & Sufficient for \({Y}^{g} \mathopen{}\left( \tau \right)\mathclose{}\) & Yes (\({N}^{a} \mathopen{}\left( t\right)\mathclose{}\) \({\mathcal{F}}_{t}\)-predictable) \\
Treatment-decision-indexed condition \eqref{eq:predictableexchangeability} & Equivalent & Yes (\({N}^{a} \mathopen{}\left( t\right)\mathclose{}\) \({\mathcal{F}}_{t}\)-predictable) \\
\bottomrule
\end{tabular}\global\arrayrulewidth=\savedarrayrulewidth\relax}}
\fi
\end{minipage}
\caption{Relationships between exchangeability formulations, relative to Assumption~\ref{assumption:exchangeability} for \({Y}^{g}\).}\label{tab:exchangeability-overview}
\end{table}

\subsection{\texorpdfstring{Fine-grid sequential randomization}{Fine-grid sequential randomization}}

In this subsection, we provide a criterion for kernel exchangeability for \({Y}^{g} \mathopen{}\left( \tau \right)\mathclose{}\) (Assumption~\ref{assumption:exchangeability}) that closely parallels the sequential randomization condition in discrete time \eqref{eq:discrete-identification}, but does not require that the processes can only change at a fixed (non-random) set of time points. In contrast to the discrete-time condition, we condition on exactly one treatment-assignment event occurring within a time interval rather than conditioning on a treatment decision at a fixed time point. Another difference between fine-grid sequential randomization (Definition~\ref{def:FGSR}) and discrete-time sequential randomization is that the former holds for all time grids with mesh less than some \(\delta  > 0\), whereas for traditional discrete-time sequential randomization, the condition is only stated at a fixed set of time points. As in \citet{zhang2011causal}, the motivation is as follows: a researcher might be willing to assume that exchangeability holds if the data are collected at a daily level, but they might also be willing to assume that exchangeability holds if they collected data every hour, every minute, or every second. It would not suffice to only state that exchangeability holds for one discrete set of time points rather than all, but it is difficult to conceive of a practical situation in which requiring exchangeability on every sufficiently fine grid poses a problem.

\begin{arxivtheorem}{definition}{Definition}{FGSR}\label{def:FGSR}
\emph{Fine-grid sequential randomization} at mesh \(\delta  > 0\) holds if for every time grid \(0 = {t}_{0} < {t}_{1} < \ldots  < {t}_{j} < \tau\) with \(\sup _{k} |{t}_{k} -  {t}_{k- 1}| \leq  \delta\), we have that 
\[
A \mathopen{}\left( {t}_{j}\right)\mathclose{}  \perp  {Y}^{g} \mathopen{}\left( \tau \right)\mathclose{}  \mathrel{\mkern1mu|\mkern1mu} {N}^{a} \mathopen{}\left( {t}_{j}\right)\mathclose{}  -  {N}^{a} \mathopen{}\left( {t}_{j- 1}\right)\mathclose{}  = 1, X \mathopen{}\left( {t}_{j- 1}\right)\mathclose{} , \ldots , X\mathopen{}\left( {t}_{1}\right)\mathclose{} , A \mathopen{}\left( {t}_{j- 1}\right)\mathclose{} , \ldots , A \mathopen{}\left( {t}_{1}\right)\mathclose{} , L \mathopen{}\left( {t}_{0}\right)\mathclose{} .
\]
\end{arxivtheorem}

The definition of fine-grid sequential randomization is inspired by \citet{zhang2011causal}, who consider a similar condition in the context of g-estimation for structural nested models for a different estimand. In contrast with the FTSR condition of \citet{zhang2011causal}, our condition is only required to hold for sufficiently fine grids (mesh less than \(\delta >0\)) rather than for all time grids, requires that exactly one treatment-assignment event occurs within a time interval, and uses \({Y}^{g} \mathopen{}\left( \tau \right)\mathclose{}\) rather than all the future potential outcomes (after \({t}_{j}\)). The conditioning set on the right-hand side of the independence statement is different from that of \citet{zhang2011causal}; they use left limits of a covariate process which in our case would correspond to \(X\).

We have the following result (Theorem~\ref{thm:FGSR}), which shows that fine-grid sequential randomization implies kernel exchangeability for \({Y}^{g} \mathopen{}\left( \tau \right)\mathclose{}\) (Assumption~\ref{assumption:exchangeability}). The additional conditions required are regularity conditions. They hold, for instance, if the intensities on both filtrations are continuous up to the terminal event time and the intensities are uniformly bounded.

\begin{arxivtheorem}{theorem}{Theorem}{}\label{thm:FGSR}
If FGSR holds at mesh \(\delta\) for some \(\delta  > 0\), then kernel exchangeability for \({Y}^{g} \mathopen{}\left( \tau \right)\mathclose{}\) (Assumption~\ref{assumption:exchangeability}) is fulfilled if for \(\mathcal{G} \in  \mathopen{}\left\{ \mathcal{F},\allowbreak  \mathcal{H}\right\}\mathclose{}\), where \({\mathcal{H}}_{t} = {\mathcal{F}}_{t} \vee  \sigma \mathopen{}\left( {Y}^{g} \mathopen{}\left( \tau \right)\mathclose{} \right)\mathclose{}\), we have the additional regularity conditions:

\begin{enumerate}
\item There exists a càglàd (left-continuous with right limits) predictable \(P\)-\({\mathcal{G}}_{t}\)-intensity \({\lambda }^{A}_{t} \mathopen{}\left( \cdot ;\allowbreak  \mathcal{G}\right)\mathclose{}\) of \({N}^{A} \mathopen{}\left( \mathopen{}\left( 0,\allowbreak  t\right]\mathclose{}  \times  \cdot \right)\mathclose{}\), i.e., \({\Lambda}^{A} \mathopen{}\left( \,\allowbreak \mathrm{d} t \times  \cdot ;\allowbreak  \mathcal{G}\right)\mathclose{}  = {\lambda }^{A}_{t} \mathopen{}\left( \cdot ;\allowbreak  \mathcal{G}\right)\mathclose{}  \,\allowbreak \mathrm{d} t\).
\item \({\lambda }^{a}_{t} \mathopen{}\left( \mathcal{G}\right)\mathclose{}  \coloneqq  {\lambda }^{A}_{t} \mathopen{}\left( \mathcal{A} ;\allowbreak  \mathcal{G}\right)\mathclose{}  \leq  {M}_{\mathcal{G}}\) for an integrable random variable \({M}_{\mathcal{G}}\) for all \(t \in  \mathopen{}\left[ 0,\allowbreak  \tau \right]\mathclose{}\).
\end{enumerate}
\end{arxivtheorem}
  
\begin{proof}[Proof]
The proof is deferred to Section~\ref{section:proof-FGSR}.
\end{proof}

\subsection{\texorpdfstring{Sequential criteria}{Sequential criteria}}\label{section:sequentialcriteria}

In this section, we provide different criteria that are equivalent to kernel exchangeability (Assumption~\ref{assumption:exchangeability}) and discuss the sequential exchangeability conditions given in \citet{ryalenPotentialOutcomes} and \citet{rytgaardContinuoustimeTargetedMinimum2022}. Our formulation expresses exchangeability at each event time as a conditional independence statement similar to discrete-time exchangeability, but differs in that the time points here are random. The statement is given in Theorem~\ref{thm:sequentialcriterion}. To formulate the theorem, we define the ordered event times and corresponding event statuses 
\begin{equation}
\begin{aligned}{T}_{\mathopen{}\left( n\right)\mathclose{} } = \inf  \mathopen{}\left\{ t > 0 \mathrel{\mkern1mu|\mkern1mu} {N}^{a} \mathopen{}\left( t\right)\mathclose{}  + {N}^{\ell} \mathopen{}\left( t\right)\mathclose{}  + {N}^{d} \mathopen{}\left( t\right)\mathclose{}  \geq  n\right\}\mathclose{} , \mkern18.0mu  {D}_{\mathopen{}\left( n\right)\mathclose{} } = \begin{cases}2 \text{ if } \Delta  {N}^{d} \mathopen{}\left( {T}_{\mathopen{}\left( n\right)\mathclose{} }\right)\mathclose{}  = 1\\3 \text{ if } \Delta  {N}^{a} \mathopen{}\left( {T}_{\mathopen{}\left( n\right)\mathclose{} }\right)\mathclose{}  = 1\\4 \text{ if } \Delta  {N}^{\ell} \mathopen{}\left( {T}_{\mathopen{}\left( n\right)\mathclose{} }\right)\mathclose{}  = 1\end{cases},\end{aligned}\label{eq:event-time-status}
\end{equation}
  respectively, with \({D}_{\mathopen{}\left( n\right)\mathclose{} }=\text{\O}\) if \({T}_{\mathopen{}\left( n\right)\mathclose{} } = \infty\). Note that \eqref{eq:event-time-status} is well-defined because no two counting processes jump at the same time by assumption.

\begin{arxivtheorem}{theorem}{Theorem}{}\label{thm:sequentialcriterion}
If we have 
\begin{equation}
{Y}^{g} \perp  \mathopen{}\left( {T}^{G} = {T}_{\mathopen{}\left( k\right)\mathclose{} }\right)\mathclose{}  \mathrel{\mkern1mu|\mkern1mu} {\mathcal{F}}_{{T}_{\mathopen{}\left( k- 1\right)\mathclose{} }}, {T}_{\mathopen{}\left( k\right)\mathclose{} }, {D}_{\mathopen{}\left( k\right)\mathclose{} } = 3\label{eq:sequentialcriterion-treatevent}
\end{equation}
   for all \(k \in  \mathbb{N}\), then there exist an \({\mathcal{F}}_{t}\)-predictable kernel \({\pi }_{t} \mathopen{}\left( \,\allowbreak \mathrm{d} a;\allowbreak  \mathcal{F}\right)\mathclose{}\) and an \({\mathcal{H}}_{t}\)-predictable kernel \({\pi }_{t} \mathopen{}\left( \,\allowbreak \mathrm{d} a;\allowbreak  \mathcal{H}\right)\mathclose{}\) satisfying properties \eqref{eq:kernels-A} and \eqref{eq:stochastic-kernel} such that Assumption~\ref{assumption:exchangeability} holds. Conversely, if \({\pi }_{t} \mathopen{}\left( \,\allowbreak \mathrm{d} a;\allowbreak  \mathcal{H}\right)\mathclose{}\) and \({\pi }_{t} \mathopen{}\left( \,\allowbreak \mathrm{d} a;\allowbreak  \mathcal{F}\right)\mathclose{}\) are predictable kernels such that Assumption~\ref{assumption:exchangeability}, equation \eqref{eq:kernels-A}, and equation \eqref{eq:stochastic-kernel} hold, then equation \eqref{eq:sequentialcriterion-treatevent} holds.

Let \({\mathcal{F}}^{X}_{t} = \sigma \mathopen{}\left( X \mathopen{}\left( s\right)\mathclose{} ,\allowbreak  s \leq  t\right)\mathclose{}\) denote the information available in the process \(X\) up to time \(t\). \eqref{eq:sequentialcriterion-treatevent} is equivalent to 
\begin{equation}
{Y}^{g} \perp  \mathopen{}\left( {T}^{G} = {T}_{\mathopen{}\left( k\right)\mathclose{} }\right)\mathclose{}  \mathrel{\mkern1mu|\mkern1mu} {\mathcal{F}}^{X}_{{T}_{\mathopen{}\left( k\right)\mathclose{} }}, {T}^{G} \geq  {T}_{\mathopen{}\left( k\right)\mathclose{} }.\label{eq:car}
\end{equation}
\end{arxivtheorem}

\begin{proof}[Proof]
The proof is deferred to Section~\ref{section:proof-sequentialcriterion}.
\end{proof}

\begin{arxivtheorem}{remark}{Remark}{}
Theorem~\ref{thm:sequentialcriterion} is likewise true for kernel exchangeability for \({X}^{g}\) and kernel exchangeability for \({Y}^{g} \mathopen{}\left( \tau \right)\mathclose{}\). In each of those cases, we would replace \({Y}^{g}\) with \({X}^{g}\) or \({Y}^{g} \mathopen{}\left( \tau \right)\mathclose{}\) in \eqref{eq:sequentialcriterion-treatevent} and \eqref{eq:car}.
\end{arxivtheorem}

First, we note that the event \(\mathopen{}\left( {D}_{\mathopen{}\left( k\right)\mathclose{} } = 3\right)\mathclose{}\) given in \eqref{eq:sequentialcriterion-treatevent} could equivalently be replaced by the random variable \({D}_{\mathopen{}\left( k\right)\mathclose{} }\). This is because deviation can only occur at treatment-decision times. Second, condition \eqref{eq:car} is intuitively a condition on the future of the potential outcome process \({Y}^{g}\): Given \({T}^{G} \geq  {T}_{\mathopen{}\left( k\right)\mathclose{} }\), the past of \({Y}^{g}\) coincides with the past of \(Y\) included in \({\mathcal{F}}^{X}_{{T}_{\mathopen{}\left( k\right)\mathclose{} }}\) under the consistency condition if both \({Y}^{g}\) and \(Y\) are càdlàg processes. The sequential criterion in \eqref{eq:car} states that among individuals who have not deviated from the regime, the decision to deviate at each event provides no additional information about \({Y}^{g}\), given the present history of \(X\).

As an applied example, \citet{sorensen2026accounting} estimate the causal effect of staying on liraglutide (compared to placebo) on cardiovascular outcomes in a randomized trial for type 2 diabetes patients \citep{LEADER}. In the trial, patients were randomized at time zero to liraglutide or placebo. Despite the randomization and due to treatment discontinuation, to identify the causal effect one has to adjust for confounders, such as sex, age, co-medications, comorbidities, and HbA1c. Exchangeability in \eqref{eq:car} requires that at each visit, among patients still following either of the two regimes, a subsequent decision to interrupt treatment conveys no information about the potential outcomes beyond the recorded information up to that point. The question concerns unmeasured confounding, that is, factors that would impact the decision to interrupt treatment at each visit and also have an effect on the outcome.

\citet{rytgaardContinuoustimeTargetedMinimum2022} propose a sequential exchangeability condition based on conditional independence statements, which in our notation is 
\begin{equation}
A \mathopen{}\left( {T}^{a}_{\mathopen{}\left( k\right)\mathclose{} }\right)\mathclose{}  \perp  {Y}^{g} \mathopen{}\left( \tau \right)\mathclose{}  \mathrel{\mkern1mu|\mkern1mu} \sigma \mathopen{}\left( {\mathopen{}\left( \mathopen{}\left( X, A\right)\mathclose{}  \mathopen{}\left( t \wedge  \mathopen{}\left( {T}^{a}_{\mathopen{}\left( k\right)\mathclose{} }- \right)\mathclose{} \right)\mathclose{} \right)\mathclose{} }_{t \in  \mathcal{T}}\right)\mathclose{}\label{eq:sequentialcriterion-rytgaard}
\end{equation}
  for all \(k \in  \mathbb{N}\) with \({T}^{a}_{\mathopen{}\left( k\right)\mathclose{} } \leq \tau\). Note that \eqref{eq:sequentialcriterion-rytgaard} requires a conditional independence statement at the treatment-decision times. \eqref{eq:sequentialcriterion-treatevent} requires a conditional independence statement at all event times given that the event is a treatment-decision time and the event time itself.

\citet{ryalenPotentialOutcomes} (Appendix D.3) show that in the absence of censoring their exchangeability condition in Example 5 is equivalent to 
\begin{equation}
\mathds{1} \mathopen{}\left\{ {T}^{G} > {T}^{a}_{\mathopen{}\left( k\right)\mathclose{} }\right\}\mathclose{}  \perp  {Y}^{g} \mathrel{\mkern1mu|\mkern1mu} {\mathcal{F}}^{\dagger }_{{T}^{a}_{\mathopen{}\left( k\right)\mathclose{} }- }, {T}^{G} \geq  {T}^{a}_{\mathopen{}\left( k\right)\mathclose{} },\label{eq:predictableexchangeability}
\end{equation}
  for every \(k \in  \mathbb{N}\), where \({T}^{a}_{\mathopen{}\left( k\right)\mathclose{} }\) denotes the \(k\)th treatment allocation time and the corresponding visit is part of their history \({\mathcal{F}}^{\dagger }_{{T}^{a}_{\mathopen{}\left( k\right)\mathclose{} }- }\). In our setting, the same argument together with Section~\ref{section:ryalenExchangeability} shows that \eqref{eq:predictableexchangeability} is equivalent to kernel exchangeability when the treatment-decision times are predictable with respect to \({\mathcal{F}}^{\dagger } = \mathcal{F}\). Note that \eqref{eq:sequentialcriterion-rytgaard} is a sufficient exchangeability criterion for identification of \({Y}^{g} \mathopen{}\left( \tau \right)\mathclose{}\) whenever the treatment-decision times are (strongly) predictable with respect to \(\mathcal{F}\) since 
\begin{equation}
\mathds{1} \mathopen{}\left\{ {T}^{G} > {T}^{a}_{\mathopen{}\left( k\right)\mathclose{} }\right\}\mathclose{}  \perp  {Y}^{g} \mathopen{}\left( \tau \right)\mathclose{}  \mathrel{\mkern1mu|\mkern1mu} {\mathcal{F}}_{{T}^{a}_{\mathopen{}\left( k\right)\mathclose{} }- }, {T}^{G} \geq  {T}^{a}_{\mathopen{}\left( k\right)\mathclose{} }\label{eq:predictableexchangeability-tau}
\end{equation}
  is sufficient for exchangeability for \({Y}^{g} \mathopen{}\left( \tau \right)\mathclose{}\). This follows by applying Corollary 2.2.20 of \citet{last1995marked} to obtain \({\mathcal{F}}_{{T}^{a}_{\mathopen{}\left( k\right)\mathclose{} }- } = \sigma \mathopen{}\left( {\mathopen{}\left( \mathopen{}\left( X,\allowbreak  A\right)\mathclose{}  \mathopen{}\left( t \wedge  \mathopen{}\left( {T}^{a}_{\mathopen{}\left( k\right)\mathclose{} }- \right)\mathclose{} \right)\mathclose{} \right)\mathclose{} }_{t \in  \mathcal{T}}\right)\mathclose{}\), using the correspondence between marked point process filtrations and jump process filtrations (Section~\ref{section:correspondence}).

\eqref{eq:predictableexchangeability-tau} is generally weaker than condition \eqref{eq:sequentialcriterion-rytgaard}. For example, if one studies a treatment regime which states that a patient should stay on treatment option \({a}_{0}\) and there are other treatment options \({a}_{1}\) and \({a}_{2}\), then \eqref{eq:predictableexchangeability-tau} is only required to hold for individuals who have stayed on treatment option \({a}_{0}\) up to the treatment-decision time, rather than for all individuals as in \eqref{eq:sequentialcriterion-rytgaard}. \(A \mathopen{}\left( {T}^{a}_{\mathopen{}\left( k\right)\mathclose{} }\right)\mathclose{}\) in \eqref{eq:sequentialcriterion-rytgaard} is replaced by \(\mathds{1} \mathopen{}\left\{ A \mathopen{}\left( {T}^{a}_{\mathopen{}\left( k\right)\mathclose{} }\right)\mathclose{}  = {a}_{0}\right\}\mathclose{}\) in \eqref{eq:predictableexchangeability-tau}, which is a weaker condition when there are more than two treatment options.

\section{\texorpdfstring{On hidden assumptions underlying exchangeability and consistency}{On hidden assumptions underlying exchangeability and consistency}}\label{section:hiddenassumption}

One important question is whether potential outcome processes fulfilling consistency (Assumption~\ref{assumption:consistency}) and exchangeability (Assumption~\ref{assumption:exchangeability}), linking the factual and counterfactual worlds, exist for the observed data distribution. That is, can we construct a sample space in which \({Y}^{g}\) exists and in which the observed data distribution remains the same, such that consistency and exchangeability hold? \citet{RobinsLongitudinal2001} pose this question in the discrete-time setting and \citet{ryalenPotentialOutcomes} also address it. Theorem~\ref{thm:existencecounterfactuals} below shows that such potential outcome processes exist. The proof constructs processes fulfilling kernel exchangeability (Assumption~\ref{assumption:exchangeability}) and consistency (Assumption~\ref{assumption:consistency}). We do not show that the construction leads to a non-exploding potential outcome process \({X}^{g}\) (or rather the corresponding counting processes), where explosion means that an infinite number of events can occur in finite time. However, under Assumption~\ref{assumption:positivity} and likelihood ratio regularity (\({\mathbb{E}}_{P} \mathopen{}\left[ W \mathopen{}\left( \tau ;\allowbreak  \mathcal{F}\right)\mathclose{} \right]\mathclose{}  = 1\)), the constructed process may be shown to be non-explosive using the argument for \eqref{eq:identificationformula} in Section~\ref{section:proof-identifiable}. The concern that the potential outcome process can explode therefore does not matter when one can identify the mean potential outcome.

\begin{arxivtheorem}{theorem}{Theorem}{}\label{thm:existencecounterfactuals}
For any law of \({\mathopen{}\left( X\mathopen{}\left( t\right)\mathclose{} ,\allowbreak  A \mathopen{}\left( t\right)\mathclose{} \right)\mathclose{} }_{t \in  \mathcal{T}}\), which is defined on the probability space \(\mathopen{}\left( \Omega ,\allowbreak  \mathcal{F},\allowbreak  P\right)\mathclose{}\), we can construct a probability space \(\mathopen{}\left( {\Omega }^{\prime },\allowbreak  {\mathcal{F}}^{\prime },\allowbreak  {P}^{\prime }\right)\mathclose{}\) with processes \({\mathopen{}\left( X \mathopen{}\left( t\right)\mathclose{} ,\allowbreak  A \mathopen{}\left( t\right)\mathclose{} \right)\mathclose{} }_{t \in  \mathcal{T}}\) and a potential outcome process \({\mathopen{}\left( {X}^{g} \mathopen{}\left( t\right)\mathclose{} \right)\mathclose{} }_{t \in  \mathcal{T}}\) of \(X\) such that 
\begin{enumerate}
\item Consistency (Assumption~\ref{assumption:consistency}) holds for \({X}^{g}\), i.e., \({X}^{g} \mathopen{}\left( t\right)\mathclose{}  \mathds{1} \mathopen{}\left\{ t\leq {T}^{G}\right\}\mathclose{}  = X \mathopen{}\left( t\right)\mathclose{}  \mathds{1} \mathopen{}\left\{ t\leq {T}^{G}\right\}\mathclose{}\) for every \(t \in  \mathcal{T}\), \({P}^{\prime }\)-a.s.
\item Exchangeability (Assumption~\ref{assumption:exchangeability}) holds for \({X}^{g}\) and the probability space \(\mathopen{}\left( {\Omega }^{\prime },\allowbreak  {\mathcal{F}}^{\prime },\allowbreak  {P}^{\prime }\right)\mathclose{}\) with \({\mathcal{F}}_{t} = \sigma \mathopen{}\left( X \mathopen{}\left( s\right)\mathclose{} ,\allowbreak  A \mathopen{}\left( s\right)\mathclose{} ,\allowbreak  s \leq  t\right)\mathclose{}\) and \({\mathcal{H}}_{t} = {\mathcal{F}}_{t} \vee  \sigma \mathopen{}\left( {X}^{g}\right)\mathclose{}\).
\item The \({P}^{\prime }\) distribution of \({\mathopen{}\left( X \mathopen{}\left( t\right)\mathclose{} ,\allowbreak  A \mathopen{}\left( t\right)\mathclose{} \right)\mathclose{} }_{t \in  \mathcal{T}}\) is the same as the \(P\) distribution of \({\mathopen{}\left( X \mathopen{}\left( t\right)\mathclose{} ,\allowbreak  A \mathopen{}\left( t\right)\mathclose{} \right)\mathclose{} }_{t \in  \mathcal{T}}\).
\item \({X}^{g}\) is a jump process, satisfying every restriction in Section~\ref{section:notation} up to the point of explosion, except \eqref{assumption:no_explosions}.
\end{enumerate}
\end{arxivtheorem}

\begin{proof}[Proof]
The proof is deferred to Section~\ref{proof:construct}.
\end{proof}

\section{\texorpdfstring{Discussion}{Discussion}}\label{section:discussion-identification}

We have examined identification criteria for treatment-assigned-at-visit interventions in continuous time and clarified the relationships between the exchangeability conditions. In particular, we have summarized various exchangeability conditions in the literature. The sequential criteria did not suggest that the interpretation of exchangeability needs to be changed in continuous time compared to discrete time.

One limitation is that we only consider a finite number of treatment options, but we hypothesize that an approach similar to that of \citet{RobinsLongitudinal2001} may be possible for continuously valued treatments. Stochastic interventions may also be of interest in our setting. It is possible that these interventions can be adapted to our setup by using "randomized plans" as described in \citet{RobinsLongitudinal2001}.

We do not consider identification with right-censored data, which is considered in \citet{rytgaardContinuoustimeTargetedMinimum2022}. This might be accommodated. One idea is to consider two missing data mechanisms: one for the right-censoring and one for the treatment assignment. Exchangeability would then be formulated for uncensored data, while we would need a separate condition such as coarsening-at-random for the right-censoring mechanism (e.g., using the formulation in \citet{onrobinsformula} or in \citet{tsiatis2006semiparametric}) and a positivity condition for the right-censoring mechanism. We conjecture that we could extend our formulation of the weights in \eqref{eq:likelihood-ratio-F} by multiplying by inverse-probability-of-censoring weights (IPCW) \citep{laan2003unified,robins1992recovery} and use the same argument as in Theorem~\ref{thm:identifiabilitymartingale} to show that the identification formula holds. Example 5 of \citet{ryalenPotentialOutcomes} already covers right-censoring for an intervention that allocates treatment a fixed time after each visit. The delay makes the allocation times predictable with respect to the observed data filtration. When treatment is allocated at the visit itself (\(\delta  = 0\) in their notation), our identification result for uncensored data does not require the visit times to be predictable. We hope to address in the future whether the assumption of predictable treatment-decision times imposes any meaningful restrictions on the observed data.

One might think that classical graphical criteria based on directed acyclic graphs (DAGs) would be useful in checking \eqref{eq:sequentialcriterion-treatevent}, for example, using single-world intervention graphs (SWIGs) \citep{richardson2013single,richardson2013swigprimer}. This is because \eqref{eq:sequentialcriterion-treatevent} is a conditional independence statement and thus appears to be similar to discrete-time sequential randomization.          Based on \eqref{eq:sequentialcriterion-treatevent}, one may consider a DAG in which the nodes are split into non-intervention and intervention nodes. However, when incorporating unmeasured time-varying variables, it is not clear how to construct such a DAG in general. One problem is that the observed event times may be a strict subset of the event times of a process for which exchangeability holds. One consequence is that the third event time of the complete data process may be missing for one individual while present for another individual, and there is no immediately clear way to represent this in a DAG. Another option would be to develop an analog of SWIGs \citep{richardson2013single,richardson2013swigprimer} based on local independence graphs \citep{didelez2008graphical,didelez2012asymmetric} adapting them to our kernel condition.

\section*{\texorpdfstring{Acknowledgments}{Acknowledgments}}

The authors would like to thank Pål Ryalen for helpful discussions and comments.

\bibliographystyle{chicago}
\bibliography{references}

\clearpage

\appendix

\section{\texorpdfstring{Technical results}{Technical results}}\label{section:techdef}

Here, we present minor technical results that are used in the proofs of the main results.

\subsection{\texorpdfstring{Conditional independence statements}{Conditional independence statements}}

\begin{arxivtheorem}{lemma-app}{Lemma}{}
Let \({\mathcal{F}}_{1}\) and \({\mathcal{F}}_{2}\) be sub-\(\sigma\)-algebras of \(\mathcal{F}\) and let \(E \in  \mathcal{F}\) and \(F \in  \mathcal{F}\) be events. For a sub-\(\sigma\)-algebra \({\mathcal{F}}^{\prime } \subset  \mathcal{F}\), write 
\begin{equation}
P \mathopen{}\left( E \mathrel{\mkern1mu|\mkern1mu} F, {\mathcal{F}}^{\prime }\right)\mathclose{}  = \frac{{\mathbb{E}}_{P} \mathopen{}\left[ \mathds{1} \mathopen{}\left\{ F\right\}\mathclose{}  \mathds{1} \mathopen{}\left\{ E\right\}\mathclose{}  \mathrel{\mkern1mu|\mkern1mu} {\mathcal{F}}^{\prime }\right]\mathclose{} }{{\mathbb{E}}_{P} \mathopen{}\left[ \mathds{1} \mathopen{}\left\{ F\right\}\mathclose{}  \mathrel{\mkern1mu|\mkern1mu} {\mathcal{F}}^{\prime }\right]\mathclose{} },\label{eq:cond-prob-given-sigma-event}
\end{equation}
  where \(\frac{0}{0}\) is arbitrary. Then \({\mathcal{F}}_{1} \perp  E \mathrel{\mkern1mu|\mkern1mu} F,\allowbreak  {\mathcal{F}}_{2}\) if and only if 
\begin{equation}
\mathds{1} \mathopen{}\left\{ F\right\}\mathclose{}  P \mathopen{}\left( E \mathrel{\mkern1mu|\mkern1mu} F, {\mathcal{F}}_{1} \vee  {\mathcal{F}}_{2}\right)\mathclose{}  = \mathds{1} \mathopen{}\left\{ F\right\}\mathclose{}  P \mathopen{}\left( E \mathrel{\mkern1mu|\mkern1mu} F, {\mathcal{F}}_{2}\right)\mathclose{} , \mkern18.0mu  P - \text{ a.s. }\label{eq:cond-ind-new-measure}
\end{equation}
  \({\mathcal{F}}_{1} \perp  E \mathrel{\mkern1mu|\mkern1mu} F,\allowbreak  {\mathcal{F}}_{2}\) implies 
\begin{equation}
\begin{aligned}&\mathds{1} \mathopen{}\left\{ P \mathopen{}\left( F \mathrel{\mkern1mu|\mkern1mu} {\mathcal{F}}_{1} \vee  {\mathcal{F}}_{2}\right)\mathclose{}  >0\right\}\mathclose{}  P \mathopen{}\left( E \mathrel{\mkern1mu|\mkern1mu} F, {\mathcal{F}}_{1} \vee  {\mathcal{F}}_{2}\right)\mathclose{}  \\
 &= \mathds{1} \mathopen{}\left\{ P \mathopen{}\left( F \mathrel{\mkern1mu|\mkern1mu} {\mathcal{F}}_{1} \vee  {\mathcal{F}}_{2}\right)\mathclose{}  >0\right\}\mathclose{}  P \mathopen{}\left( E \mathrel{\mkern1mu|\mkern1mu} F, {\mathcal{F}}_{2}\right)\mathclose{} , \mkern18.0mu  P - \text{ a.s. }\end{aligned}\label{eq:cond-ind-new-measure-2}
\end{equation}
\end{arxivtheorem}

\begin{proof}[Proof]
We may assume throughout that \(P \mathopen{}\left( F\right)\mathclose{}  > 0\) as otherwise there is nothing to prove. Since \({P}^{F} \mathopen{}\left( \mathord{\exportscaled{1.8}{1.8}{\cdot }}\right)\mathclose{}  = \frac{P \mathopen{}\left( \mathord{\exportscaled{1.8}{1.8}{\cdot }} \cap  F\right)\mathclose{} }{P \mathopen{}\left( F\right)\mathclose{} } = \int _{\mathord{\exportscaled{1.8}{1.8}{\cdot }}} \frac{\mathds{1} \mathopen{}\left\{ F\right\}\mathclose{} }{P \mathopen{}\left( F\right)\mathclose{} } \,\allowbreak \mathrm{d} P\), we get by Chapter 8, Exercise 29 of \citet{modernprobability} that \({P}^{F} \mathopen{}\left( E \mathrel{\mkern1mu|\mkern1mu} {\mathcal{F}}^{\prime }\right)\mathclose{}  = \frac{{\mathbb{E}}_{P} \mathopen{}\left[ \mathds{1} \mathopen{}\left\{ E\right\}\mathclose{}  \frac{\mathds{1} \mathopen{}\left\{ F\right\}\mathclose{} }{P \mathopen{}\left( F\right)\mathclose{} } \mathrel{\mkern1mu|\mkern1mu} {\mathcal{F}}^{\prime }\right]\mathclose{} }{{\mathbb{E}}_{P} \mathopen{}\left[ \frac{\mathds{1} \mathopen{}\left\{ F\right\}\mathclose{} }{P \mathopen{}\left( F\right)\mathclose{} } \mathrel{\mkern1mu|\mkern1mu} {\mathcal{F}}^{\prime }\right]\mathclose{} } = \frac{{\mathbb{E}}_{P} \mathopen{}\left[ \mathds{1} \mathopen{}\left\{ E\right\}\mathclose{}  \mathds{1} \mathopen{}\left\{ F\right\}\mathclose{}  \mathrel{\mkern1mu|\mkern1mu} {\mathcal{F}}^{\prime }\right]\mathclose{} }{{\mathbb{E}}_{P} \mathopen{}\left[ \mathds{1} \mathopen{}\left\{ F\right\}\mathclose{}  \mathrel{\mkern1mu|\mkern1mu} {\mathcal{F}}^{\prime }\right]\mathclose{} }\) \({P}^{F}\)-a.s., noting that the denominator is non-zero by Lemma A3.17 of \citet{last1995marked} (\({\mathbb{E}}_{P} \mathopen{}\left[ \mathds{1} \mathopen{}\left\{ F\right\}\mathclose{}  \mathrel{\mkern1mu|\mkern1mu} {\mathcal{F}}^{\prime }\right]\mathclose{}  > 0\) almost surely on \(F\) since \(F\) is an almost sure event under \({P}^{F}\)). From this, we obtain that the conditional independence statement \({\mathcal{F}}_{1} \perp  E \mathrel{\mkern1mu|\mkern1mu} F,\allowbreak  {\mathcal{F}}_{2}\) is equivalent to 
\[
P \mathopen{}\left( E \mathrel{\mkern1mu|\mkern1mu} F, {\mathcal{F}}_{1} \vee  {\mathcal{F}}_{2}\right)\mathclose{}  = P \mathopen{}\left( E \mathrel{\mkern1mu|\mkern1mu} F, {\mathcal{F}}_{2}\right)\mathclose{}
\]
 \({P}^{F}\)-a.s. However, this is equivalent to \eqref{eq:cond-ind-new-measure} (for any event \({F}^{\prime } \in  \mathcal{F}\), \({P}^{F} \mathopen{}\left( {F}^{\prime }\right)\mathclose{}  = 0 \Leftrightarrow  P \mathopen{}\left( F \cap  {F}^{\prime }\right)\mathclose{}  = 0\)). \eqref{eq:cond-ind-new-measure-2} follows directly from conditioning on \({\mathcal{F}}_{1} \vee  {\mathcal{F}}_{2}\) and \eqref{eq:cond-ind-new-measure}.
\end{proof}

\subsection{\texorpdfstring{Correspondence between marked point processes and jump processes}{Correspondence between marked point processes and jump processes}}\label{section:correspondence}
  To apply results from the theory of marked point processes in \citet{last1995marked}, we provide a correspondence between the jump process \(\mathopen{}\left( X,\allowbreak A\right)\mathclose{}\) which is used in the main text and the marked point process formulation as a sequence. Let \(\mathopen{}\left( X,\allowbreak A\right)\mathclose{}\) be the process given in Section~\ref{section:notation}. We associate a marked point process to \(\mathopen{}\left( X,\allowbreak A\right)\mathclose{}\) with mark space \(\mathcal{I} = \mathcal{A} \times  \mathcal{L} \times  \mathopen{}\left\{ 2,\allowbreak 3,\allowbreak 4\right\}\mathclose{}\) given by 
\begin{equation}
{\Phi }_{\tau } = {\mathopen{}\left( {T}_{\mathopen{}\left( n\right)\mathclose{} }, {I}_{\mathopen{}\left( n\right)\mathclose{} }\right)\mathclose{} }_{n \geq  1},\label{eq:mpp}
\end{equation}
  
\begin{equation}
\begin{aligned}{I}_{\mathopen{}\left( n\right)\mathclose{} } = \mathopen{}\left( {A}_{\mathopen{}\left( n\right)\mathclose{} }, {L}_{\mathopen{}\left( n\right)\mathclose{} }, {D}_{\mathopen{}\left( n\right)\mathclose{} }\right)\mathclose{}  = \mathopen{}\left( A \mathopen{}\left( {T}_{\mathopen{}\left( n\right)\mathclose{} }\right)\mathclose{} , L \mathopen{}\left( {T}_{\mathopen{}\left( n\right)\mathclose{} }\right)\mathclose{} , {D}_{\mathopen{}\left( n\right)\mathclose{} }\right)\mathclose{} , \\\end{aligned}\label{eq:marked-points}
\end{equation}
  where \({T}_{\mathopen{}\left( n\right)\mathclose{} }\) and \({D}_{\mathopen{}\left( n\right)\mathclose{} }\) are given in \eqref{eq:event-time-status}. In the following, we use the convention that \({I}_{\mathopen{}\left( n\right)\mathclose{} } = \mathopen{}\left( \text{\O} ,\allowbreak \text{\O} ,\allowbreak \text{\O} \right)\mathclose{}\) if \({T}_{\mathopen{}\left( n\right)\mathclose{} } = \infty\) (rather than writing \({I}_{\mathopen{}\left( n\right)\mathclose{} } = \text{\O}\)). Let \(N\) be the random measure associated with the marked point process \({\Phi }_{\tau }\), that is, 
\begin{equation}
N \mathopen{}\left( \,\mathrm{d} \mathopen{}\left( t, a, l, d\right)\mathclose{} \right)\mathclose{}  = \sum _{k: {T}_{\mathopen{}\left( k\right)\mathclose{} } \leq  \tau } {\delta }_{\mathopen{}\left( {T}_{\mathopen{}\left( k\right)\mathclose{} }, A \mathopen{}\left( {T}_{\mathopen{}\left( k\right)\mathclose{} }\right)\mathclose{} , L \mathopen{}\left( {T}_{\mathopen{}\left( k\right)\mathclose{} }\right)\mathclose{} , {D}_{\mathopen{}\left( k\right)\mathclose{} }\right)\mathclose{} } \mathopen{}\left( \,\mathrm{d} \mathopen{}\left( t, a, l, d\right)\mathclose{} \right)\mathclose{} .\label{eq:randommeasure-markedpointprocess}
\end{equation}

First, we note that there is a one-to-one measurable correspondence between \(\mathopen{}\left( {\Phi }_{\tau },\allowbreak  L \mathopen{}\left( 0\right)\mathclose{} \right)\mathclose{}\) and \(\mathopen{}\left( X,\allowbreak  A\right)\mathclose{}\). Indeed, \(X=\mathopen{}\left( L,\allowbreak  {N}^{a},\allowbreak  {N}^{\ell},\allowbreak  {N}^{d}\right)\mathclose{}\) and \(A\) can be recovered by 
\begin{equation}
\begin{aligned}&\mathopen{}\left( L \mathopen{}\left( t\right)\mathclose{} , A \mathopen{}\left( t\right)\mathclose{} , {N}^{a} \mathopen{}\left( t\right)\mathclose{} , {N}^{\ell} \mathopen{}\left( t\right)\mathclose{} , {N}^{d} \mathopen{}\left( t\right)\mathclose{} \right)\mathclose{}  \\
 &= \sum _{n} \mathds{1} \mathopen{}\left\{ {T}_{\mathopen{}\left( n- 1\right)\mathclose{} } \leq  t < {T}_{\mathopen{}\left( n\right)\mathclose{} }\right\}\mathclose{}  \\
 &\mkern18.0mu  \mkern18.0mu  \mkern18.0mu  \times  \mathopen{}\left( {L}_{\mathopen{}\left( n- 1\right)\mathclose{} }, {A}_{\mathopen{}\left( n- 1\right)\mathclose{} }, \sum ^{n- 1}_{j=1} \mathds{1} \mathopen{}\left\{ {D}_{\mathopen{}\left( j\right)\mathclose{} } = 3\right\}\mathclose{} , \sum ^{n- 1}_{j=1} \mathds{1} \mathopen{}\left\{ {D}_{\mathopen{}\left( j\right)\mathclose{} } = 4\right\}\mathclose{} , \sum ^{n- 1}_{j=1} \mathds{1} \mathopen{}\left\{ {D}_{\mathopen{}\left( j\right)\mathclose{} } = 2\right\}\mathclose{} \right)\mathclose{} ,\end{aligned}\label{eq:recovering-processes}
\end{equation}
  where \({T}_{\mathopen{}\left( 0\right)\mathclose{} } = 0\), \({L}_{\mathopen{}\left( 0\right)\mathclose{} } = L \mathopen{}\left( 0\right)\mathclose{}\), and \({A}_{\mathopen{}\left( 0\right)\mathclose{} }={a}_{0}\). \eqref{eq:event-time-status} and \eqref{eq:marked-points} conversely define the marked point process in terms of \(X\) and \(A\). Because we assume no explosions by \eqref{assumption:no_explosions}, \(\mathopen{}\left( X,\allowbreak A\right)\mathclose{}\) is a minimal process almost everywhere (minimality states that the values of \(X\) and \(A\) after or at the time of explosion are fixed to some non-random value). We can therefore assume that \(\mathopen{}\left( X,\allowbreak A\right)\mathclose{}\) is a minimal jump process by modifying it on a \(P\)-null set if necessary. We denote by \({\Phi }_{t}\) the marked point process restricted to \(\mathopen{}\left[ 0,\allowbreak  t\right]\mathclose{}\) \citep{last1995marked}. One of the most useful tools is that the filtrations that we consider are natural filtrations of the marked point processes.

\begin{arxivtheorem}{lemma-app}{Lemma}{Measure-theoretical identities}\label{lemma:measure-theoretical-identities}
Suppose that \(\mathopen{}\left( X,\allowbreak A\right)\mathclose{}\) is a minimal jump process. Let \({\Phi }^{X} = {\mathopen{}\left( {T}_{\mathopen{}\left( n\right)\mathclose{} },\allowbreak  {Z}^{X}_{\mathopen{}\left( n\right)\mathclose{} }\right)\mathclose{} }_{n\geq 1}\) and \({Z}^{X}_{\mathopen{}\left( n\right)\mathclose{} } = \mathopen{}\left( {D}_{\mathopen{}\left( n\right)\mathclose{} },\allowbreak  {L}_{\mathopen{}\left( n\right)\mathclose{} }\right)\mathclose{}\). Then, 
\begin{equation}
\begin{aligned}{\mathcal{F}}_{t} &= \sigma \mathopen{}\left( L \mathopen{}\left( 0\right)\mathclose{} , {\Phi }_{t}\right)\mathclose{} , \\
 {\mathcal{H}}_{t} &= \sigma \mathopen{}\left( \mathopen{}\left( L \mathopen{}\left( 0\right)\mathclose{} ,{Y}^{g}\right)\mathclose{} , {\Phi }_{t}\right)\mathclose{} , \\
 {\mathcal{F}}^{X}_{t} &= \sigma \mathopen{}\left( L \mathopen{}\left( 0\right)\mathclose{} , {\Phi }^{X}_{t}\right)\mathclose{} ,\end{aligned}\label{eq:point-process-filtration}
\end{equation}
  where \({\mathcal{F}}^{X}_{t}\) is given in Theorem~\ref{thm:sequentialcriterion}. Here, we consider \({Y}^{g}\) as a function-valued random element at baseline, meaning that \(\omega  \mapsto  {\mathopen{}\left( {Y}^{g} \mathopen{}\left( t,\allowbreak  \omega \right)\mathclose{} \right)\mathclose{} }_{t \in  \mathcal{T}}\) is measurable (we equip the appropriate space with the projection \(\sigma\)-algebra).
\end{arxivtheorem}
  
\begin{proof}[Proof]
We show \eqref{eq:point-process-filtration} first. Note that the identities in \eqref{eq:point-process-filtration} need to be shown as the filtrations are defined with respect to the jump processes \(X\) and \(A\). We now prove the identity for \(\mathcal{F}\). \(\mathcal{H}\) and \({\mathcal{F}}^{X}\) follow similarly. By assumption, \(\mathopen{}\left( X,\allowbreak A\right)\mathclose{}\) is a minimal jump process and so by Theorem 2.5.8 of \citet{last1995marked}, we have that 
\[
{\mathcal{F}}_{t} \overset{\text{Thm. 2.5.8}}{=} \sigma \mathopen{}\left( \mathopen{}\left( X\mathopen{}\left( 0\right)\mathclose{} ,A \mathopen{}\left( 0\right)\mathclose{} \right)\mathclose{} , {\Phi }^{\prime }_{t}\right)\mathclose{}  = \sigma \mathopen{}\left( \mathopen{}\left( L \mathopen{}\left( 0\right)\mathclose{} , 0,0,0,{a}_{0}\right)\mathclose{} , {\Phi }^{\prime }_{t}\right)\mathclose{}  = \sigma \mathopen{}\left( L \mathopen{}\left( 0\right)\mathclose{} , {\Phi }^{\prime }_{t}\right)\mathclose{} ,
\]
 where \({\Phi }^{\prime } = {\mathopen{}\left( \mathopen{}\left( {T}_{\mathopen{}\left( n\right)\mathclose{} },\allowbreak  {I}^{\prime }_{\mathopen{}\left( n\right)\mathclose{} }\right)\mathclose{} \right)\mathclose{} }_{n \geq 1}\), \(\mathopen{}\left( X\mathopen{}\left( 0\right)\mathclose{} ,\allowbreak A \mathopen{}\left( 0\right)\mathclose{} \right)\mathclose{}  = \mathopen{}\left( L \mathopen{}\left( 0\right)\mathclose{} ,\allowbreak  0,\allowbreak 0,\allowbreak 0,\allowbreak {a}_{0}\right)\mathclose{}\), and \({I}^{\prime }_{\mathopen{}\left( n\right)\mathclose{} } = \mathopen{}\left( X\mathopen{}\left( {T}_{\mathopen{}\left( n\right)\mathclose{} }\right)\mathclose{} ,\allowbreak  A \mathopen{}\left( {T}_{\mathopen{}\left( n\right)\mathclose{} }\right)\mathclose{} \right)\mathclose{}\) whenever \({T}_{\mathopen{}\left( n\right)\mathclose{} } \leq  \tau\). We note that \(X\mathopen{}\left( {T}_{\mathopen{}\left( n\right)\mathclose{} }\right)\mathclose{}  = \mathopen{}\left( L \mathopen{}\left( {T}_{\mathopen{}\left( n\right)\mathclose{} }\right)\mathclose{} ,\allowbreak  {D}^{\ast }_{\mathopen{}\left( n\right)\mathclose{} }\right)\mathclose{}\) and \({D}^{\ast }_{\mathopen{}\left( n\right)\mathclose{} } = \mathopen{}\left( \sum ^{n}_{j=1} \mathds{1} \mathopen{}\left\{ {D}_{\mathopen{}\left( j\right)\mathclose{} } = 3\right\}\mathclose{} ,\allowbreak  \sum ^{n}_{j=1} \mathds{1} \mathopen{}\left\{ {D}_{\mathopen{}\left( j\right)\mathclose{} } = 4\right\}\mathclose{} ,\allowbreak  \sum ^{n}_{j=1} \mathds{1} \mathopen{}\left\{ {D}_{\mathopen{}\left( j\right)\mathclose{} } = 2\right\}\mathclose{} \right)\mathclose{}\), and conversely 
\[
\begin{aligned}{D}_{\mathopen{}\left( n\right)\mathclose{} } &= 2 \mathds{1} \mathopen{}\left\{ {D}^{\ast }_{\mathopen{}\left( n\right)\mathclose{} }- {D}^{\ast }_{\mathopen{}\left( n- 1\right)\mathclose{} } = \mathopen{}\left( 0,0,1\right)\mathclose{} \right\}\mathclose{}  \\
 &\mkern18.0mu  + 3 \mathds{1} \mathopen{}\left\{ {D}^{\ast }_{\mathopen{}\left( n\right)\mathclose{} }- {D}^{\ast }_{\mathopen{}\left( n- 1\right)\mathclose{} } = \mathopen{}\left( 1,0,0\right)\mathclose{} \right\}\mathclose{}  \\
 &\mkern18.0mu  + 4 \mathds{1} \mathopen{}\left\{ {D}^{\ast }_{\mathopen{}\left( n\right)\mathclose{} }- {D}^{\ast }_{\mathopen{}\left( n- 1\right)\mathclose{} } = \mathopen{}\left( 0,1,0\right)\mathclose{} \right\}\mathclose{} ,\end{aligned}
\]
 with \({D}^{\ast }_{\mathopen{}\left( 0\right)\mathclose{} } = \mathopen{}\left( 0,\allowbreak 0,\allowbreak 0\right)\mathclose{}\) whenever \({T}_{\mathopen{}\left( n\right)\mathclose{} } \leq  \tau\). This establishes a one-to-one measurable correspondence between \(\Phi\) and \({\Phi }^{\prime }\) by \eqref{eq:mpp} and \eqref{eq:event-time-status}. Thus, we obtain \(\sigma \mathopen{}\left( L \mathopen{}\left( 0\right)\mathclose{} ,\allowbreak  {\Phi }^{\prime }_{t}\right)\mathclose{}  = \sigma \mathopen{}\left( L \mathopen{}\left( 0\right)\mathclose{} ,\allowbreak  {\Phi }_{t}\right)\mathclose{}\), which shows the claim.
\end{proof}

\section{\texorpdfstring{Proof of Proposition~\ref{thm:discrete-identification}}{Proof of thm:discrete-identification}}\label{section:proof-discrete}

We first show that \eqref{eq:discrete-identification} implies \eqref{eq:kernel-agreement-discrete-time}. The discrete-time compensator of \({N}^{A} \mathopen{}\left( \,\allowbreak \mathrm{d} \mathopen{}\left( t,\allowbreak a\right)\mathclose{} \right)\mathclose{}\) for \(\mathcal{G} \in  \mathopen{}\left\{ \mathcal{F},\allowbreak  \mathcal{H}\right\}\mathclose{}\) is 
\begin{equation}
\begin{aligned}{\Lambda}^{A} \mathopen{}\left( \,\mathrm{d} \mathopen{}\left( t, a\right)\mathclose{} ; \mathcal{G}\right)\mathclose{}  &\overset{\mathopen{}\left( a\right)\mathclose{} }{=} \sum ^{K}_{j=1} \mathds{1} \mathopen{}\left\{ {t}_{j} \in  \,\mathrm{d} t\right\}\mathclose{}  P \mathopen{}\left( A \mathopen{}\left( {t}_{j}\right)\mathclose{}  \in  \,\mathrm{d} a, \Delta  {N}^{a} \mathopen{}\left( {t}_{j}\right)\mathclose{}  = 1 \mathrel{\mkern1mu|\mkern1mu} {\mathcal{G}}_{{t}_{j- 1}}\right)\mathclose{}  \\
 &= \sum ^{K}_{j=1} \mathds{1} \mathopen{}\left\{ {t}_{j} \in  \,\mathrm{d} t\right\}\mathclose{}  P \mathopen{}\left( \Delta  {N}^{a} \mathopen{}\left( {t}_{j}\right)\mathclose{}  = 1 \mathrel{\mkern1mu|\mkern1mu} {\mathcal{G}}_{{t}_{j- 1}}\right)\mathclose{}  {\pi }_{{t}_{j}} \mathopen{}\left( \,\mathrm{d} a; \mathcal{G}\right)\mathclose{} ,\end{aligned}\label{eq:compensator-G}
\end{equation}
  where \({\pi }_{t} \mathopen{}\left( \,\allowbreak \mathrm{d} a;\allowbreak  \mathcal{G}\right)\mathclose{}  = {\delta }_{{a}_{0}} \mathopen{}\left( \,\allowbreak \mathrm{d} a\right)\mathclose{}  \mathds{1} \mathopen{}\left\{ t=0\right\}\mathclose{}  + \sum ^{K}_{j=1} \mathds{1} \mathopen{}\left\{ {t}_{j- 1} < t \leq  {t}_{j}\right\}\mathclose{}  P \mathopen{}\left( A \mathopen{}\left( {t}_{j}\right)\mathclose{}  \in  \,\allowbreak \mathrm{d} a \mathrel{\mkern1mu|\mkern1mu} \Delta  {N}^{a} \mathopen{}\left( {t}_{j}\right)\mathclose{}  = 1,\allowbreak  {\mathcal{G}}_{{t}_{j- 1}}\right)\mathclose{}\) for the filtration \({\mathcal{G}}_{t}\), defining \(P \mathopen{}\left( A \mathopen{}\left( {t}_{j}\right)\mathclose{}  \in  \,\allowbreak \mathrm{d} a \mathrel{\mkern1mu|\mkern1mu} \Delta  {N}^{a} \mathopen{}\left( {t}_{j}\right)\mathclose{}  = 1,\allowbreak  {\mathcal{G}}_{{t}_{j- 1}}\right)\mathclose{}\) via \eqref{eq:cond-prob-given-sigma-event} with \(\frac{0}{0} = {\delta }_{{a}_{0}}\).  In \(\mathopen{}\left( a\right)\mathclose{}\), we can use the discrete-time version of the compensator (see, e.g., Section 10.1 of \citet{klenke2008probability}) for each measurable set \(\,\allowbreak \mathrm{d} a\). By using the regular conditional distribution of \(\mathopen{}\left( A \mathopen{}\left( {t}_{j}\right)\mathclose{} ,\allowbreak  \Delta  {N}^{a} \mathopen{}\left( {t}_{j}\right)\mathclose{} \right)\mathclose{}\) given \({\mathcal{G}}_{{t}_{j- 1}}\), we can ensure that the right-hand side of \(\mathopen{}\left( a\right)\mathclose{}\) defines a measure almost surely.

\eqref{eq:kernel-agreement-discrete-time} holds if we can show that \({\pi }^{\prime }_{t} \mathopen{}\left( \,\allowbreak \mathrm{d} a;\allowbreak  \mathcal{H}\right)\mathclose{}  = {\pi }_{t} \mathopen{}\left( \,\allowbreak \mathrm{d} a;\allowbreak  \mathcal{H}\right)\mathclose{}  \mathds{1} \mathopen{}\left\{ t > {T}^{G}\right\}\mathclose{}  + {\pi }_{t} \mathopen{}\left( \,\allowbreak \mathrm{d} a;\allowbreak  \mathcal{F}\right)\mathclose{}  \mathds{1} \mathopen{}\left\{ t\leq {T}^{G}\right\}\mathclose{}\) is a kernel satisfying \eqref{eq:kernels-A}. The above choice is \({\mathcal{H}}_{t}\)-predictable. It suffices to show that on \(\mathopen{}\left( {t}_{j}\leq {T}^{G}\right)\mathclose{}\), \(P\)-a.s. 
\begin{equation}
{\pi }_{{t}_{j}} \mathopen{}\left( \mathopen{}\left\{ 1\right\}\mathclose{} ; \mathcal{F}\right)\mathclose{}  P \mathopen{}\left( \Delta  {N}^{a} \mathopen{}\left( {t}_{j}\right)\mathclose{}  = 1 \mathrel{\mkern1mu|\mkern1mu} {\mathcal{H}}_{{t}_{j- 1}}\right)\mathclose{}  = {\pi }_{{t}_{j}} \mathopen{}\left( \mathopen{}\left\{ 1\right\}\mathclose{} ; \mathcal{H}\right)\mathclose{}  P \mathopen{}\left( \Delta  {N}^{a} \mathopen{}\left( {t}_{j}\right)\mathclose{}  = 1 \mathrel{\mkern1mu|\mkern1mu} {\mathcal{H}}_{{t}_{j- 1}}\right)\mathclose{} ,\label{eq:compensator-H-2}
\end{equation}
  for every \(j\) by \eqref{eq:compensator-G}. Let \({\overline{X}}_{j} = \mathopen{}\left( L \mathopen{}\left( 0\right)\mathclose{} ,\allowbreak  X \mathopen{}\left( {t}_{1}\right)\mathclose{} ,\allowbreak  \ldots ,\allowbreak  X \mathopen{}\left( {t}_{j}\right)\mathclose{} \right)\mathclose{}\) and \({\overline{A}}_{j} = \mathopen{}\left( A \mathopen{}\left( 0\right)\mathclose{} ,\allowbreak  A \mathopen{}\left( {t}_{1}\right)\mathclose{} ,\allowbreak  \ldots ,\allowbreak  A \mathopen{}\left( {t}_{j}\right)\mathclose{} \right)\mathclose{}\) be shorthand notation for histories up to time \({t}_{j}\). Note that \({\mathcal{F}}_{{t}_{j}} = \sigma \mathopen{}\left( {\overline{X}}_{j},\allowbreak  {\overline{A}}_{j}\right)\mathclose{}\) and \({\mathcal{H}}_{{t}_{j}} = \sigma \mathopen{}\left( {\overline{X}}_{j},\allowbreak  {\overline{A}}_{j}\right)\mathclose{}  \vee  \sigma \mathopen{}\left( {Y}^{g}\right)\mathclose{}\) and on \(\mathopen{}\left( {t}_{j}\leq {T}^{G},\allowbreak  \Delta  {N}^{a} \mathopen{}\left( {t}_{j}\right)\mathclose{}  = 1\right)\mathclose{}\), \(P\)-a.s. 
\begin{equation}
\begin{aligned}P \mathopen{}\left( A \mathopen{}\left( {t}_{j}\right)\mathclose{}  = 1 \mathrel{\mkern1mu|\mkern1mu} \Delta  {N}^{a} \mathopen{}\left( {t}_{j}\right)\mathclose{}  = 1, {\overline{A}}_{j- 1}=\overline{1}, {\mathcal{G}}^{\ast }_{{t}_{j- 1}}\right)\mathclose{}  &= P \mathopen{}\left( A \mathopen{}\left( {t}_{j}\right)\mathclose{}  = 1 \mathrel{\mkern1mu|\mkern1mu} \Delta  {N}^{a} \mathopen{}\left( {t}_{j}\right)\mathclose{}  = 1,{\mathcal{G}}_{{t}_{j- 1}}\right)\mathclose{}  \\
 &= \frac{P \mathopen{}\left( A \mathopen{}\left( {t}_{j}\right)\mathclose{}  = 1, \Delta  {N}^{a} \mathopen{}\left( {t}_{j}\right)\mathclose{}  = 1 \mathrel{\mkern1mu|\mkern1mu} {\mathcal{G}}_{{t}_{j- 1}}\right)\mathclose{} }{P \mathopen{}\left( \Delta  {N}^{a} \mathopen{}\left( {t}_{j}\right)\mathclose{}  = 1 \mathrel{\mkern1mu|\mkern1mu} {\mathcal{G}}_{{t}_{j- 1}}\right)\mathclose{} } \\
 &= {\pi }_{{t}_{j}} \mathopen{}\left( \mathopen{}\left\{ 1\right\}\mathclose{} ; \mathcal{G}\right)\mathclose{} ,\end{aligned}\label{eq:compensator-G-1}
\end{equation}
  with \({\mathcal{F}}^{\ast }_{{t}_{j- 1}} = \sigma \mathopen{}\left( {\overline{X}}_{j- 1}\right)\mathclose{}\) and \({\mathcal{H}}^{\ast }_{{t}_{j- 1}} = {\mathcal{F}}^{\ast }_{{t}_{j- 1}} \vee  \sigma \mathopen{}\left( {Y}^{g}\right)\mathclose{}\). From \eqref{eq:cond-ind-new-measure} (by \eqref{eq:discrete-identification}) and \eqref{eq:compensator-G-1}, we have that 
\[
\mathds{1} \mathopen{}\left\{ {t}_{j}\leq {T}^{G}, \Delta  {N}^{a} \mathopen{}\left( {t}_{j}\right)\mathclose{}  = 1\right\}\mathclose{}  {\pi }_{{t}_{j}} \mathopen{}\left( \mathopen{}\left\{ 1\right\}\mathclose{} ; \mathcal{F}\right)\mathclose{}  = \mathds{1} \mathopen{}\left\{ {t}_{j}\leq {T}^{G}, \Delta  {N}^{a} \mathopen{}\left( {t}_{j}\right)\mathclose{}  = 1\right\}\mathclose{}  {\pi }_{{t}_{j}} \mathopen{}\left( \mathopen{}\left\{ 1\right\}\mathclose{} ; \mathcal{H}\right)\mathclose{} , P - \text{ a.s. }
\]
 By taking the conditional expectation of the above given \({\mathcal{H}}_{{t}_{j- 1}}\), the first statement holds by \eqref{eq:compensator-H-2}.

Conversely, suppose that the given kernels satisfy \eqref{eq:kernel-agreement-discrete-time}. By uniqueness of the discrete-time compensator (Theorem 10.1 of \citet{klenke2008probability}), we have \({\pi }_{{t}_{j}} \mathopen{}\left( \,\allowbreak \mathrm{d} a;\allowbreak  \mathcal{G}\right)\mathclose{}  {\Lambda}^{a} \mathopen{}\left( \mathopen{}\left\{ {t}_{j}\right\}\mathclose{} ;\allowbreak  \mathcal{G}\right)\mathclose{}  = {\mathbb{E}}_{P} \mathopen{}\left[ \mathds{1} \mathopen{}\left\{ A \mathopen{}\left( {t}_{j}\right)\mathclose{}  \in  \,\allowbreak \mathrm{d} a,\allowbreak  \Delta  {N}^{a} \mathopen{}\left( {t}_{j}\right)\mathclose{}  = 1\right\}\mathclose{}  \mathrel{\mkern1mu|\mkern1mu} {\mathcal{G}}_{{t}_{j- 1}}\right]\mathclose{}\) \(P\)-a.s. for \(\mathcal{G} \in  \mathopen{}\left\{ \mathcal{F},\allowbreak  \mathcal{H}\right\}\mathclose{}\). On \(\mathopen{}\left( \Delta  {N}^{a} \mathopen{}\left( {t}_{j}\right)\mathclose{}  = 1,\allowbreak  {t}_{j} \leq  {T}^{G}\right)\mathclose{}\), we therefore obtain that \(P\)-a.s. 
\[
P \mathopen{}\left( A \mathopen{}\left( {t}_{j}\right)\mathclose{}  = 1 \mathrel{\mkern1mu|\mkern1mu} \Delta  {N}^{a} \mathopen{}\left( {t}_{j}\right)\mathclose{}  = 1, {\mathcal{H}}_{{t}_{j- 1}}\right)\mathclose{}  = P \mathopen{}\left( A \mathopen{}\left( {t}_{j}\right)\mathclose{}  = 1 \mathrel{\mkern1mu|\mkern1mu} \Delta  {N}^{a} \mathopen{}\left( {t}_{j}\right)\mathclose{}  = 1, {\mathcal{F}}_{{t}_{j- 1}}\right)\mathclose{} ,
\]
 as desired.

\section{\texorpdfstring{Equivalence between the exchangeability condition of \citet{ryalenPotentialOutcomes} applied to \(\mathds{1} \mathopen{}\left\{ {T}^{G} \leq  t\right\}\mathclose{}\) and kernel exchangeability}{Equivalence between the exchangeability condition of ryalenPotentialOutcomes applied to 1 \{T\textasciicircum{}G ≤ t\} and kernel exchangeability}}\label{section:ryalenExchangeability}

\begin{arxivtheorem}{lemma-app}{Lemma}{}
Assume that \({N}^{a} \mathopen{}\left( t\right)\mathclose{}\) is \({\mathcal{F}}_{t}\)-predictable. Then, the compensator of \(\mathds{1} \mathopen{}\left\{ {T}^{G} \leq  t\right\}\mathclose{}\) is the same with respect to both filtrations \({\mathcal{F}}_{t}\) and \({\mathcal{H}}_{t}\) (the exchangeability condition of \citet{ryalenPotentialOutcomes} applied to \(\mathds{1} \mathopen{}\left\{ {T}^{G} \leq  t\right\}\mathclose{}\)) if and only if Assumption~\ref{assumption:exchangeability} holds.
\end{arxivtheorem}
 
\begin{proof}[Proof]
We can write \(\mathds{1} \mathopen{}\left\{ {T}^{G} \leq  t\right\}\mathclose{}  = \int  \mathds{1} \mathopen{}\left\{ s \leq  {T}^{G} \wedge  t,\allowbreak  x \neq  G \mathopen{}\left( s\right)\mathclose{} \right\}\mathclose{}  {N}^{A} \mathopen{}\left( \,\allowbreak \mathrm{d} \mathopen{}\left( s,\allowbreak  x\right)\mathclose{} \right)\mathclose{}\). Thus, the compensator of \(\mathds{1} \mathopen{}\left\{ {T}^{G} \in  \,\allowbreak \mathrm{d} s\right\}\mathclose{}\) is \(\int _{\mathcal{A}} \mathds{1} \mathopen{}\left\{ s \leq  {T}^{G},\allowbreak  x \neq  G \mathopen{}\left( s\right)\mathclose{} \right\}\mathclose{}  {\pi }_{s} \mathopen{}\left( \,\allowbreak \mathrm{d} x;\allowbreak  \mathcal{G}\right)\mathclose{}  {\Lambda}^{a} \mathopen{}\left( \,\allowbreak \mathrm{d} s;\allowbreak  \mathcal{G}\right)\mathclose{}\) by \eqref{eq:kernels-A} for \(\mathcal{G} \in  \mathopen{}\left\{ \mathcal{F},\allowbreak  \mathcal{H}\right\}\mathclose{}\). When \({N}^{a} \mathopen{}\left( t\right)\mathclose{}\) is \({\mathcal{F}}_{t}\)-predictable, \({\Lambda}^{a} \mathopen{}\left( \,\allowbreak \mathrm{d} s;\allowbreak  \mathcal{G}\right)\mathclose{}  = {N}^{a} \mathopen{}\left( \,\allowbreak \mathrm{d} s\right)\mathclose{}\) (this follows directly by the definition of a compensator; see Equation (4.1.3) of \citet{last1995marked}). Therefore, exchangeability in \citet{ryalenPotentialOutcomes} is equivalent to      
\[
\begin{aligned}&\mathds{1} \mathopen{}\left\{ s \leq  {T}^{G}\right\}\mathclose{}  {\pi }_{s} \mathopen{}\left( {\mathopen{}\left\{ G \mathopen{}\left( s\right)\mathclose{} \right\}\mathclose{} }^{c}; \mathcal{F}\right)\mathclose{}  {N}^{a} \mathopen{}\left( \,\mathrm{d} s\right)\mathclose{}  &= \mathds{1} \mathopen{}\left\{ s \leq  {T}^{G}\right\}\mathclose{}  {\pi }_{s} \mathopen{}\left( {\mathopen{}\left\{ G \mathopen{}\left( s\right)\mathclose{} \right\}\mathclose{} }^{c}; \mathcal{H}\right)\mathclose{}  {N}^{a} \mathopen{}\left( \,\mathrm{d} s\right)\mathclose{} , \mkern18.0mu  P - \text{ a.s. }\end{aligned}
\]
 By \eqref{eq:stochastic-kernel}, this is equivalent to 
\begin{equation}
\begin{aligned}&\mathds{1} \mathopen{}\left\{ s \leq  {T}^{G}\right\}\mathclose{}  {\pi }_{s} \mathopen{}\left( \mathopen{}\left\{ G \mathopen{}\left( s\right)\mathclose{} \right\}\mathclose{} ; \mathcal{F}\right)\mathclose{}  {N}^{a} \mathopen{}\left( \,\mathrm{d} s\right)\mathclose{}  &= \mathds{1} \mathopen{}\left\{ s \leq  {T}^{G}\right\}\mathclose{}  {\pi }_{s} \mathopen{}\left( \mathopen{}\left\{ G \mathopen{}\left( s\right)\mathclose{} \right\}\mathclose{} ; \mathcal{H}\right)\mathclose{}  {N}^{a} \mathopen{}\left( \,\mathrm{d} s\right)\mathclose{} , \mkern18.0mu  P - \text{ a.s. }\end{aligned}\label{eq:ryalenEq}
\end{equation}
  Therefore, if kernel exchangeability holds, then exchangeability in \citet{ryalenPotentialOutcomes} follows immediately. Conversely, if exchangeability in \citet{ryalenPotentialOutcomes} holds, then by \eqref{eq:ryalenEq} evaluated at the set \(\mathopen{}\left\{ {T}^{a}_{\mathopen{}\left( k\right)\mathclose{} } \wedge  {T}^{G}\right\}\mathclose{}\) whenever \({T}^{a}_{\mathopen{}\left( k\right)\mathclose{} } \leq  \tau\) and \(k \in  \mathbb{N}\), we get Assumption~\ref{assumption:exchangeability}.
\end{proof}

\section{\texorpdfstring{Proof of Theorem~\ref{thm:identifiabilitymartingale}}{Proof of thm:identifiabilitymartingale}}\label{section:proof-identifiable}

As in the proof of Theorem 1 of \citet{ryalenPotentialOutcomes}, the basic idea is to show that the weighting process is a (uniformly integrable) martingale on the two filtrations \({\mathcal{F}}_{t}\) and \({\mathcal{H}}_{t}\). By the same conditioning argument as in \citet{ryalenPotentialOutcomes}, this yields identification. We do, however, provide this part of the argument for completeness.

We give the argument in the setting with completed filtrations as it is easier to follow. For the setting without completion, we would show that \(W\mathopen{}\left( \cdot ;\allowbreak  \mathcal{H}\right)\mathclose{}\) and \(W\mathopen{}\left( \cdot ;\allowbreak  \mathcal{F}\right)\mathclose{}\) (given below) are almost surely the same, with Corollary 10.2.5 of \citet{last1995marked} instead of Lemma 15.3.2 of \citet{cohen2015stochastic} in the arguments below. We would need to use the correspondence between marked point process filtrations and jump process filtrations given in Lemma~\ref{lemma:measure-theoretical-identities}. Separately, we would also need to use that division by \({\pi }_{s} \mathopen{}\left( \mathopen{}\left\{ x\right\}\mathclose{}  ;\allowbreak  \mathcal{H}\right)\mathclose{}\) is well-defined in the contexts in which it is used (positivity).  

We define the \({\mathcal{F}}_{t}\)-predictable kernel given by \({\pi }^{\ast }_{t} \mathopen{}\left( \,\allowbreak \mathrm{d} a\right)\mathclose{}  = {\delta }_{G \mathopen{}\left( t\right)\mathclose{} } \mathopen{}\left( \,\allowbreak \mathrm{d} a\right)\mathclose{}\) and first show that \(W\mathopen{}\left( t;\allowbreak  \mathcal{F}\right)\mathclose{}\) given in \eqref{eq:likelihood-ratio-F} is a \(P\)-\({\mathcal{H}}_{t}\)-martingale. Define 
\[
W\mathopen{}\left( t; \mathcal{H}\right)\mathclose{}  = \prod _{k: {T}^{a}_{\mathopen{}\left( k\right)\mathclose{} } \leq  t} \frac{\mathds{1} \mathopen{}\left\{ A \mathopen{}\left( {T}^{a}_{\mathopen{}\left( k\right)\mathclose{} }\right)\mathclose{} =G \mathopen{}\left( {T}^{a}_{\mathopen{}\left( k\right)\mathclose{} }\right)\mathclose{} \right\}\mathclose{} }{{\pi }_{{T}^{a}_{\mathopen{}\left( k\right)\mathclose{} }} \mathopen{}\left( \mathopen{}\left\{ G \mathopen{}\left( {T}^{a}_{\mathopen{}\left( k\right)\mathclose{} }\right)\mathclose{} \right\}\mathclose{} ; \mathcal{H}\right)\mathclose{} },
\]
 and note that 
\begin{equation}
W\mathopen{}\left( {T}^{a}_{\mathopen{}\left( k\right)\mathclose{} }; \mathcal{F}\right)\mathclose{}  \mathds{1} \mathopen{}\left\{ {T}^{G} \leq  {T}^{a}_{\mathopen{}\left( k\right)\mathclose{} }\right\}\mathclose{}  = W\mathopen{}\left( {T}^{a}_{\mathopen{}\left( k\right)\mathclose{} } ; \mathcal{H}\right)\mathclose{}  \mathds{1} \mathopen{}\left\{ {T}^{G} \leq  {T}^{a}_{\mathopen{}\left( k\right)\mathclose{} }\right\}\mathclose{}  = 0\label{eq:Wzeroset}
\end{equation}
  for all \(k \in  \mathbb{N}\) such that \({T}^{a}_{\mathopen{}\left( k\right)\mathclose{} } \leq  \tau\). By kernel exchangeability 
\begin{equation}
W \mathopen{}\left( {T}^{a}_{\mathopen{}\left( k\right)\mathclose{} } ; \mathcal{F}\right)\mathclose{}  \mathds{1} \mathopen{}\left\{ {T}^{G} > {T}^{a}_{\mathopen{}\left( k\right)\mathclose{} }\right\}\mathclose{}  = W \mathopen{}\left( {T}^{a}_{\mathopen{}\left( k\right)\mathclose{} } ; \mathcal{H}\right)\mathclose{}  \mathds{1} \mathopen{}\left\{ {T}^{G} > {T}^{a}_{\mathopen{}\left( k\right)\mathclose{} }\right\}\mathclose{} , P - \text{ a.s. }\label{eq:exchangeabilityW}
\end{equation}
  for all \(k \in  \mathbb{N}\) such that \({T}^{a}_{\mathopen{}\left( k\right)\mathclose{} } \leq  \tau\). From \eqref{eq:exchangeabilityW} and \eqref{eq:Wzeroset}, we have that \(W \mathopen{}\left( {T}^{a}_{\mathopen{}\left( k\right)\mathclose{} } ;\allowbreak  \mathcal{F}\right)\mathclose{}  = W \mathopen{}\left( {T}^{a}_{\mathopen{}\left( k\right)\mathclose{} } ;\allowbreak  \mathcal{H}\right)\mathclose{} ,\allowbreak  P - \text{ a.s. }\) for all \(k \in  \mathbb{N}\) such that \({T}^{a}_{\mathopen{}\left( k\right)\mathclose{} } \leq  \tau\). Since both processes are piecewise constant with (possible) jumps at \({T}^{a}_{\mathopen{}\left( k\right)\mathclose{} }\), it follows that \(W\mathopen{}\left( \cdot ;\allowbreak  \mathcal{F}\right)\mathclose{}\) and \(W\mathopen{}\left( \cdot ;\allowbreak  \mathcal{H}\right)\mathclose{}\) are indistinguishable, i.e., \(P \mathopen{}\left( {\cap }_{t \in  \mathopen{}\left[ 0,\allowbreak  \tau \right]\mathclose{} } W \mathopen{}\left( t;\allowbreak  \mathcal{F}\right)\mathclose{}  = W\mathopen{}\left( t;\allowbreak  \mathcal{H}\right)\mathclose{} \right)\mathclose{}  = P \mathopen{}\left( {\cap }_{k \in  \mathbb{N} } \mathopen{}\left( {\mathopen{}\left( {T}^{a}_{\mathopen{}\left( k\right)\mathclose{} } \leq  \tau \right)\mathclose{} }^{c} \cup  \mathopen{}\left( W \mathopen{}\left( {T}^{a}_{\mathopen{}\left( k\right)\mathclose{} };\allowbreak  \mathcal{F}\right)\mathclose{}  = W \mathopen{}\left( {T}^{a}_{\mathopen{}\left( k\right)\mathclose{} } ;\allowbreak  \mathcal{H}\right)\mathclose{} \right)\mathclose{} \right)\mathclose{} \right)\mathclose{}  = 1\).

Let \(n \in  \mathbb{N}\). Using the definition of the compensator (Equation (4.1.3) of \citet{last1995marked}), we have for all non-negative \({\mathcal{H}}_{t}\)-predictable functions \(f\mathopen{}\left( s\right)\mathclose{}\) 
\begin{equation}
\begin{aligned}& {\mathbb{E}}_{P} \mathopen{}\left[ \int ^{t}_{0} \mathds{1} \mathopen{}\left\{ s \leq  {T}^{a}_{\mathopen{}\left( n\right)\mathclose{} } \wedge  {T}^{G}\right\}\mathclose{}  f\mathopen{}\left( s\right)\mathclose{}  \frac{{\pi }^{\ast }_{s} \mathopen{}\left( \mathopen{}\left\{ {a}_{j}\right\}\mathclose{} ; \mathcal{F}\right)\mathclose{} }{{\pi }_{s} \mathopen{}\left( \mathopen{}\left\{ {a}_{j}\right\}\mathclose{} ; \mathcal{H}\right)\mathclose{} } {N}^{A} \mathopen{}\left( \,\mathrm{d} s, \mathopen{}\left\{ {a}_{j}\right\}\mathclose{} \right)\mathclose{} \right]\mathclose{}  \\
 &= {\mathbb{E}}_{P} \mathopen{}\left[ \int ^{t}_{0} \mathds{1} \mathopen{}\left\{ s \leq  {T}^{a}_{\mathopen{}\left( n\right)\mathclose{} } \wedge  {T}^{G}\right\}\mathclose{}  f\mathopen{}\left( s\right)\mathclose{}  \frac{{\pi }^{\ast }_{s} \mathopen{}\left( \mathopen{}\left\{ {a}_{j}\right\}\mathclose{} ; \mathcal{F}\right)\mathclose{} }{{\pi }_{s} \mathopen{}\left( \mathopen{}\left\{ {a}_{j}\right\}\mathclose{} ; \mathcal{H}\right)\mathclose{} } {\Lambda}^{A} \mathopen{}\left( \,\mathrm{d} s, \mathopen{}\left\{ {a}_{j}\right\}\mathclose{} ; \mathcal{H}\right)\mathclose{} \right]\mathclose{}  \\
 &= {\mathbb{E}}_{P} \mathopen{}\left[ \int ^{t}_{0} \mathds{1} \mathopen{}\left\{ s \leq  {T}^{a}_{\mathopen{}\left( n\right)\mathclose{} } \wedge  {T}^{G}\right\}\mathclose{}  f\mathopen{}\left( s\right)\mathclose{}  {\pi }^{\ast }_{s} \mathopen{}\left( \mathopen{}\left\{ {a}_{j}\right\}\mathclose{} ; \mathcal{F}\right)\mathclose{}  {\Lambda}^{a} \mathopen{}\left( \,\mathrm{d} s; \mathcal{H}\right)\mathclose{} \right]\mathclose{} .\end{aligned}\label{eq:predictableprojection-proof-thm1}
\end{equation}
  Note that the contribution to the second term where \({\pi }_{s} \mathopen{}\left( \mathopen{}\left\{ {a}_{j}\right\}\mathclose{} ;\allowbreak  \mathcal{H}\right)\mathclose{} =0\) is zero by Lemma~\ref{lemma:zerosetintegral}. With \(f\mathopen{}\left( s\right)\mathclose{} =1\), \eqref{eq:predictableprojection-proof-thm1} shows that 
\[
\begin{aligned}&{\mathbb{E}}_{P} \mathopen{}\left[ \int ^{t}_{0} \mathds{1} \mathopen{}\left\{ s \leq  {T}^{a}_{\mathopen{}\left( n\right)\mathclose{} } \wedge  {T}^{G}\right\}\mathclose{}  \frac{{\pi }^{\ast }_{s} \mathopen{}\left( \mathopen{}\left\{ {a}_{j}\right\}\mathclose{} ; \mathcal{F}\right)\mathclose{} }{{\pi }_{s} \mathopen{}\left( \mathopen{}\left\{ {a}_{j}\right\}\mathclose{} ; \mathcal{H}\right)\mathclose{} } {N}^{A} \mathopen{}\left( \,\mathrm{d} s, \mathopen{}\left\{ {a}_{j}\right\}\mathclose{} \right)\mathclose{} \right]\mathclose{}  \\
 &\leq  {\mathbb{E}}_{P} \mathopen{}\left[ {\Lambda}^{a} \mathopen{}\left( t \wedge  {T}^{a}_{\mathopen{}\left( n\right)\mathclose{} }; \mathcal{H}\right)\mathclose{} \right]\mathclose{}  = {\mathbb{E}}_{P} \mathopen{}\left[ {N}^{a} \mathopen{}\left( t \wedge  {T}^{a}_{\mathopen{}\left( n\right)\mathclose{} }\right)\mathclose{} \right]\mathclose{}  \leq  n < \infty .\end{aligned}
\]
 This implies that the process \(\int ^{t}_{0} \mathds{1} \mathopen{}\left\{ s \leq  {T}^{a}_{\mathopen{}\left( n\right)\mathclose{} } \wedge  {T}^{G}\right\}\mathclose{}  \frac{{\pi }^{\ast }_{s} \mathopen{}\left( \mathopen{}\left\{ {a}_{j}\right\}\mathclose{} ;\allowbreak  \mathcal{F}\right)\mathclose{} }{{\pi }_{s} \mathopen{}\left( \mathopen{}\left\{ {a}_{j}\right\}\mathclose{} ;\allowbreak  \mathcal{H}\right)\mathclose{} } {N}^{A} \mathopen{}\left( \,\allowbreak \mathrm{d} s,\allowbreak  \mathopen{}\left\{ {a}_{j}\right\}\mathclose{} \right)\mathclose{}\) is of integrable variation. \(\int ^{t}_{0} \mathds{1} \mathopen{}\left\{ s \leq  {T}^{a}_{\mathopen{}\left( n\right)\mathclose{} } \wedge  {T}^{G}\right\}\mathclose{}  \frac{{\pi }^{\ast }_{s} \mathopen{}\left( \mathopen{}\left\{ {a}_{j}\right\}\mathclose{} ;\allowbreak  \mathcal{F}\right)\mathclose{} }{{\pi }_{s} \mathopen{}\left( \mathopen{}\left\{ {a}_{j}\right\}\mathclose{} ;\allowbreak  \mathcal{H}\right)\mathclose{} } {\Lambda}^{A} \mathopen{}\left( \,\allowbreak \mathrm{d} s,\allowbreak  \mathopen{}\left\{ {a}_{j}\right\}\mathclose{} ;\allowbreak  \mathcal{H}\right)\mathclose{}\) is the compensator (Equation (4.1.3) of \citet{last1995marked}) by the first equality in \eqref{eq:predictableprojection-proof-thm1}, which shows by Corollary 8.2.12 of \citet{cohen2015stochastic} that \(\int ^{t}_{0} \mathds{1} \mathopen{}\left\{ s \leq  {T}^{a}_{\mathopen{}\left( n\right)\mathclose{} } \wedge  {T}^{G}\right\}\mathclose{}  \frac{{\pi }^{\ast }_{s} \mathopen{}\left( \mathopen{}\left\{ {a}_{j}\right\}\mathclose{} ;\allowbreak  \mathcal{F}\right)\mathclose{} }{{\pi }_{s} \mathopen{}\left( \mathopen{}\left\{ {a}_{j}\right\}\mathclose{} ;\allowbreak  \mathcal{H}\right)\mathclose{} } \mathopen{}\left( {N}^{A} \mathopen{}\left( \,\allowbreak \mathrm{d} s,\allowbreak  \mathopen{}\left\{ {a}_{j}\right\}\mathclose{} \right)\mathclose{}  -  {\Lambda}^{A} \mathopen{}\left( \,\allowbreak \mathrm{d} s,\allowbreak  \mathopen{}\left\{ {a}_{j}\right\}\mathclose{} ;\allowbreak  \mathcal{H}\right)\mathclose{} \right)\mathclose{}\) is a \(P\)-\({\mathcal{H}}_{t}\)-martingale for each \(j\) and \(n \in  \mathbb{N}\). Hence, \(\int ^{t}_{0} \mathds{1} \mathopen{}\left\{ s \leq  {T}^{G}\right\}\mathclose{}  \frac{{\pi }^{\ast }_{s} \mathopen{}\left( \mathopen{}\left\{ {a}_{j}\right\}\mathclose{} ;\allowbreak  \mathcal{F}\right)\mathclose{} }{{\pi }_{s} \mathopen{}\left( \mathopen{}\left\{ {a}_{j}\right\}\mathclose{} ;\allowbreak  \mathcal{H}\right)\mathclose{} } \mathopen{}\left( {N}^{A} \mathopen{}\left( \,\allowbreak \mathrm{d} s,\allowbreak  \mathopen{}\left\{ {a}_{j}\right\}\mathclose{} \right)\mathclose{}  -  {\Lambda}^{A} \mathopen{}\left( \,\allowbreak \mathrm{d} s,\allowbreak  \mathopen{}\left\{ {a}_{j}\right\}\mathclose{} ;\allowbreak  \mathcal{H}\right)\mathclose{} \right)\mathclose{}\) is a local \(P\)-\({\mathcal{H}}_{t}\)-martingale by definition since \({T}^{a}_{\mathopen{}\left( n\right)\mathclose{} } \uparrow  \infty\) almost surely (by \eqref{assumption:no_explosions}). Let \({K}_{t} \mathopen{}\left( \mathcal{G}\right)\mathclose{}\) for \(\mathcal{G} \in  \mathopen{}\left\{ \mathcal{F},\allowbreak  \mathcal{H}\right\}\mathclose{}\) be given by 
\begin{equation}
{K}_{t} \mathopen{}\left( \mathcal{G}\right)\mathclose{}  = \int  \mathds{1} \mathopen{}\left\{ s \leq  t \wedge  {T}^{G}\right\}\mathclose{}  \mathopen{}\left( \frac{{\pi }^{\ast }_{s} \mathopen{}\left( \mathopen{}\left\{ x\right\}\mathclose{} ; \mathcal{F}\right)\mathclose{} }{{\pi }_{s} \mathopen{}\left( \mathopen{}\left\{ x\right\}\mathclose{} ; \mathcal{G}\right)\mathclose{} } -  1\right)\mathclose{}  \mathopen{}\left( {N}^{A} \mathopen{}\left( \,\mathrm{d} \mathopen{}\left( s, x\right)\mathclose{} \right)\mathclose{}  -  {\Lambda}^{A} \mathopen{}\left( \,\mathrm{d} \mathopen{}\left( s, x\right)\mathclose{} ; \mathcal{G}\right)\mathclose{} \right)\mathclose{} .\label{eq:KtMG}
\end{equation}
  From \eqref{eq:KtMG}, we have 
\[
\begin{aligned}{K}_{t} \mathopen{}\left( \mathcal{H}\right)\mathclose{}  &= \sum _{j} \int ^{t}_{0} \mathds{1} \mathopen{}\left\{ s\leq {T}^{G}\right\}\mathclose{}  \frac{{\pi }^{\ast }_{s} \mathopen{}\left( \mathopen{}\left\{ {a}_{j}\right\}\mathclose{} ; \mathcal{F}\right)\mathclose{} }{{\pi }_{s} \mathopen{}\left( \mathopen{}\left\{ {a}_{j}\right\}\mathclose{} ; \mathcal{H}\right)\mathclose{} } \mathopen{}\left( {N}^{A} \mathopen{}\left( \,\mathrm{d} s, \mathopen{}\left\{ {a}_{j}\right\}\mathclose{} \right)\mathclose{}  -  {\Lambda}^{A} \mathopen{}\left( \,\mathrm{d} s, \mathopen{}\left\{ {a}_{j}\right\}\mathclose{} ; \mathcal{H}\right)\mathclose{} \right)\mathclose{}  \\
 &\quad  -  \mathopen{}\left( {N}^{a} \mathopen{}\left( t \wedge  {T}^{G}\right)\mathclose{}  -  {\Lambda}^{a} \mathopen{}\left( t \wedge  {T}^{G}; \mathcal{H}\right)\mathclose{} \right)\mathclose{} ,\end{aligned}
\]
 and we conclude that \({K}_{t} \mathopen{}\left( \mathcal{H}\right)\mathclose{}\) is a local \(P\)-\({\mathcal{H}}_{t}\)-martingale since it is a linear combination of such local martingales, noting that \(\mathopen{}\left( {N}^{a} \mathopen{}\left( t \wedge  {T}^{G}\right)\mathclose{}  -  {\Lambda}^{a} \mathopen{}\left( t \wedge  {T}^{G};\allowbreak  \mathcal{H}\right)\mathclose{} \right)\mathclose{}\) is a local \(P\)-\({\mathcal{H}}_{t}\)-martingale (by the same line of argument).

By Lemma~\ref{lemma:stochastic-exponential} and \({K}_{t} \mathopen{}\left( \mathcal{H}\right)\mathclose{}\) being a local \(P\)-\({\mathcal{H}}_{t}\)-martingale, Lemma 15.3.2 of \citet{cohen2015stochastic} shows that \(W\mathopen{}\left( s;\allowbreak  \mathcal{H}\right)\mathclose{}\) is a \(P\)-\({\mathcal{H}}_{t}\)-local martingale. Since \(W \mathopen{}\left( \cdot ;\allowbreak  \mathcal{H}\right)\mathclose{}\) is bounded from below (by zero), it is a supermartingale. This follows since for \(s\leq t\), we have \({\mathbb{E}}_{P} \mathopen{}\left[ W\mathopen{}\left( t \wedge  {S}_{\mathopen{}\left( n\right)\mathclose{} };\allowbreak  \mathcal{H}\right)\mathclose{}  \mathrel{\mkern1mu|\mkern1mu} {\mathcal{H}}_{s}\right]\mathclose{}  = W\mathopen{}\left( s \wedge  {S}_{\mathopen{}\left( n\right)\mathclose{} };\allowbreak  \mathcal{H}\right)\mathclose{}\), where \({S}_{\mathopen{}\left( n\right)\mathclose{} } \uparrow  \infty\) almost surely for some \({\mathcal{H}}_{t}\)-stopping times \({S}_{\mathopen{}\left( n\right)\mathclose{} }\). Taking limits as \(n \to  \infty\) and applying Fatou's lemma, we obtain \({\mathbb{E}}_{P} \mathopen{}\left[ W\mathopen{}\left( t;\allowbreak  \mathcal{H}\right)\mathclose{}  \mathrel{\mkern1mu|\mkern1mu} {\mathcal{H}}_{s}\right]\mathclose{}  \leq  W\mathopen{}\left( s;\allowbreak  \mathcal{H}\right)\mathclose{}\). Hence, 
\[
1={\mathbb{E}}_{P} \mathopen{}\left[ W\mathopen{}\left( \tau  ; \mathcal{F}\right)\mathclose{} \right]\mathclose{}  ={\mathbb{E}}_{P} \mathopen{}\left[ W\mathopen{}\left( \tau ; \mathcal{H}\right)\mathclose{} \right]\mathclose{}  \leq  {\mathbb{E}}_{P} \mathopen{}\left[ W\mathopen{}\left( s; \mathcal{H}\right)\mathclose{} \right]\mathclose{}  \leq  {\mathbb{E}}_{P} \mathopen{}\left[ W\mathopen{}\left( 0; \mathcal{H}\right)\mathclose{} \right]\mathclose{}  = 1.
\]
 Thus, for all \(s \in  \mathcal{T}\), we have 
\begin{equation}
{\mathbb{E}}_{P} \mathopen{}\left[ W\mathopen{}\left( s; \mathcal{H}\right)\mathclose{} \right]\mathclose{}  = 1.\label{eq:expectation-one-H}
\end{equation}
  Using the fact that the product integral and the stochastic exponential are the same, together with \eqref{eq:stochastic-exponential} and \eqref{eq:expectation-one-H}, we conclude from Lemma 15.3.2 of \citet{cohen2015stochastic} that \(W\) is a \(P\)-\({\mathcal{H}}_{t}\)-martingale since \({K}_{t} \mathopen{}\left( \mathcal{H}\right)\mathclose{}\) is a local \(P\)-\({\mathcal{H}}_{t}\)-martingale.

We now show how this statement implies identifiability. Let \(Q\) be a measure defined by \(Q = W\mathopen{}\left( \tau  ;\allowbreak  \mathcal{F}\right)\mathclose{}  \cdot  P\), which is a probability measure under the assumptions stated for the theorem. For all measurable sets \({B}_{1},\allowbreak  \ldots ,\allowbreak  {B}_{k}\), all \({t}_{1},\allowbreak  \ldots ,\allowbreak  {t}_{k} \in  \mathcal{T}\), and all \(k \in  \mathbb{N}\), we have 
\begin{equation}
\begin{aligned}{\mathbb{E}}_{P} \mathopen{}\left[ \mathds{1} \mathopen{}\left\{ Y \mathopen{}\left( {t}_{1}\right)\mathclose{}  \in  {B}_{1}, \ldots , Y \mathopen{}\left( {t}_{k}\right)\mathclose{}  \in  {B}_{k}\right\}\mathclose{}  W \mathopen{}\left( \tau ; \mathcal{F}\right)\mathclose{} \right]\mathclose{}  &= {\mathbb{E}}_{Q} \mathopen{}\left[ \mathds{1} \mathopen{}\left\{ Y \mathopen{}\left( {t}_{1}\right)\mathclose{}  \in  {B}_{1}, \ldots , Y \mathopen{}\left( {t}_{k}\right)\mathclose{}  \in  {B}_{k}\right\}\mathclose{} \right]\mathclose{}  \\
 &\overset{\mathopen{}\left( a\right)\mathclose{} }{=} {\mathbb{E}}_{Q} \mathopen{}\left[ \mathds{1} \mathopen{}\left\{ {Y}^{g} \mathopen{}\left( {t}_{1}\right)\mathclose{}  \in  {B}_{1}, \ldots , {Y}^{g} \mathopen{}\left( {t}_{k}\right)\mathclose{}  \in  {B}_{k}\right\}\mathclose{} \right]\mathclose{}  \\
 &= {\mathbb{E}}_{P} \mathopen{}\left[ \mathds{1} \mathopen{}\left\{ {Y}^{g} \mathopen{}\left( {t}_{1}\right)\mathclose{}  \in  {B}_{1}, \ldots , {Y}^{g} \mathopen{}\left( {t}_{k}\right)\mathclose{}  \in  {B}_{k}\right\}\mathclose{}  W \mathopen{}\left( \tau ; \mathcal{F}\right)\mathclose{} \right]\mathclose{}  \\
 &= {\mathbb{E}}_{P} \mathopen{}\left[ \mathds{1} \mathopen{}\left\{ {Y}^{g} \mathopen{}\left( {t}_{1}\right)\mathclose{}  \in  {B}_{1}, \ldots , {Y}^{g} \mathopen{}\left( {t}_{k}\right)\mathclose{}  \in  {B}_{k}\right\}\mathclose{}  {\mathbb{E}}_{P} \mathopen{}\left[ W\mathopen{}\left( \tau  ; \mathcal{F}\right)\mathclose{}  \mathrel{\mkern1mu|\mkern1mu} {\mathcal{H}}_{0}\right]\mathclose{} \right]\mathclose{}  \\
 &= {\mathbb{E}}_{P} \mathopen{}\left[ \mathds{1} \mathopen{}\left\{ {Y}^{g} \mathopen{}\left( {t}_{1}\right)\mathclose{}  \in  {B}_{1}, \ldots , {Y}^{g} \mathopen{}\left( {t}_{k}\right)\mathclose{}  \in  {B}_{k}\right\}\mathclose{}  W \mathopen{}\left( 0; \mathcal{F}\right)\mathclose{} \right]\mathclose{}  \\
 &= {\mathbb{E}}_{P} \mathopen{}\left[ \mathds{1} \mathopen{}\left\{ {Y}^{g} \mathopen{}\left( {t}_{1}\right)\mathclose{}  \in  {B}_{1}, \ldots , {Y}^{g} \mathopen{}\left( {t}_{k}\right)\mathclose{}  \in  {B}_{k}\right\}\mathclose{} \right]\mathclose{} ,\end{aligned}\label{eq:identification-via-martingale}
\end{equation}
  where in \(\mathopen{}\left( a\right)\mathclose{}\) we use that \({Y}^{g} \mathopen{}\left( t\right)\mathclose{}  = Y \mathopen{}\left( t\right)\mathclose{}\) \(Q\)-a.s. (consistency) since 
\[
Q \mathopen{}\left( {T}^{G} > \tau \right)\mathclose{}  = {\mathbb{E}}_{P} \mathopen{}\left[ W\mathopen{}\left( \tau ; \mathcal{F}\right)\mathclose{}  \mathds{1} \mathopen{}\left\{ {T}^{G} > \tau \right\}\mathclose{} \right]\mathclose{}  = {\mathbb{E}}_{P} \mathopen{}\left[ W\mathopen{}\left( \tau ; \mathcal{F}\right)\mathclose{} \right]\mathclose{}  = 1.
\]

\begin{arxivtheorem}{lemma-app}{Lemma}{}\label{lemma:stochastic-exponential}
For \(\mathcal{G} \in  \mathopen{}\left\{ \mathcal{F},\allowbreak  \mathcal{H}\right\}\mathclose{}\), we have 
\begin{equation}
W\mathopen{}\left( t; \mathcal{G}\right)\mathclose{}  = \Prodi _{s \leq  t} \mathopen{}\left( 1+\,\mathrm{d} {K}_{s} \mathopen{}\left( \mathcal{G}\right)\mathclose{} \right)\mathclose{} .\label{eq:stochastic-exponential}
\end{equation}
  Here, \(\Prodi _{s \leq  t}\) denotes the product integral \citep{gill1990survey}. Furthermore, \(\Delta  {K}_{t} \mathopen{}\left( \mathcal{G}\right)\mathclose{}  \geq  - 1\) for every \(t \in  \mathcal{T}\).
\end{arxivtheorem}
  
\begin{proof}[Proof]
We consider the argument for \(\mathcal{H}\) with the argument for \(\mathcal{F}\) following similarly. First, we see that 
\begin{equation}
\begin{aligned}W\mathopen{}\left( t; \mathcal{H}\right)\mathclose{}  &= \prod _{k: {T}^{a}_{\mathopen{}\left( k\right)\mathclose{} } \leq  t} \frac{\mathds{1} \mathopen{}\left\{ A \mathopen{}\left( {T}^{a}_{\mathopen{}\left( k\right)\mathclose{} }\right)\mathclose{} =G \mathopen{}\left( {T}^{a}_{\mathopen{}\left( k\right)\mathclose{} }\right)\mathclose{} \right\}\mathclose{} }{{\pi }_{{T}^{a}_{\mathopen{}\left( k\right)\mathclose{} }} \mathopen{}\left( \mathopen{}\left\{ A \mathopen{}\left( {T}^{a}_{\mathopen{}\left( k\right)\mathclose{} }\right)\mathclose{} \right\}\mathclose{} ; \mathcal{H}\right)\mathclose{} } = \prod _{k: {T}^{a}_{\mathopen{}\left( k\right)\mathclose{} } \leq  t} \frac{{\pi }^{\ast }_{{T}^{a}_{\mathopen{}\left( k\right)\mathclose{} }} \mathopen{}\left( \mathopen{}\left\{ A \mathopen{}\left( {T}^{a}_{\mathopen{}\left( k\right)\mathclose{} }\right)\mathclose{} \right\}\mathclose{} ; \mathcal{F}\right)\mathclose{} }{{\pi }_{{T}^{a}_{\mathopen{}\left( k\right)\mathclose{} }} \mathopen{}\left( \mathopen{}\left\{ A \mathopen{}\left( {T}^{a}_{\mathopen{}\left( k\right)\mathclose{} }\right)\mathclose{} \right\}\mathclose{} ; \mathcal{H}\right)\mathclose{} } \\
 &= \prod _{s \leq  t} \mathopen{}\left( 1+\mathopen{}\left( \frac{{\pi }^{\ast }_{s} \mathopen{}\left( \mathopen{}\left\{ A \mathopen{}\left( s\right)\mathclose{} \right\}\mathclose{} ; \mathcal{F}\right)\mathclose{} }{{\pi }_{s} \mathopen{}\left( \mathopen{}\left\{ A \mathopen{}\left( s\right)\mathclose{} \right\}\mathclose{} ; \mathcal{H}\right)\mathclose{} } -  1\right)\mathclose{}  \Delta  {N}^{a} \mathopen{}\left( s\right)\mathclose{} \right)\mathclose{}  \\
 &= \prod _{s \leq  t} \mathopen{}\left( 1+\mathds{1} \mathopen{}\left\{ s \leq  {T}^{G}\right\}\mathclose{}  \mathopen{}\left( \frac{{\pi }^{\ast }_{s} \mathopen{}\left( \mathopen{}\left\{ A \mathopen{}\left( s\right)\mathclose{} \right\}\mathclose{} ; \mathcal{F}\right)\mathclose{} }{{\pi }_{s} \mathopen{}\left( \mathopen{}\left\{ A \mathopen{}\left( s\right)\mathclose{} \right\}\mathclose{} ; \mathcal{H}\right)\mathclose{} } -  1\right)\mathclose{}  \Delta  {N}^{a} \mathopen{}\left( s\right)\mathclose{} \right)\mathclose{}  = \Prodi _{s \leq  t} \mathopen{}\left( 1+\,\mathrm{d} {K}^{\prime }_{s} \mathopen{}\left( \mathcal{H}\right)\mathclose{} \right)\mathclose{} ,\end{aligned}\label{eq:K1}
\end{equation}
  where 
\begin{equation}
\begin{aligned}{K}^{\prime }_{t} \mathopen{}\left( \mathcal{H}\right)\mathclose{}  &= \int  \mathds{1} \mathopen{}\left\{ s \leq  t \wedge  {T}^{G}\right\}\mathclose{}  \mathopen{}\left( \frac{{\pi }^{\ast }_{s} \mathopen{}\left( \mathopen{}\left\{ x\right\}\mathclose{} ; \mathcal{F}\right)\mathclose{} }{{\pi }_{s} \mathopen{}\left( \mathopen{}\left\{ x\right\}\mathclose{} ; \mathcal{H}\right)\mathclose{} } -  1\right)\mathclose{}  {N}^{A} \mathopen{}\left( \,\mathrm{d} \mathopen{}\left( s, x\right)\mathclose{} \right)\mathclose{} .\end{aligned}\label{eq:Kdef}
\end{equation}

Additionally, 
\begin{equation}
\begin{aligned}&\int  \mathds{1} \mathopen{}\left\{ s \leq  t \wedge  {T}^{G}\right\}\mathclose{}  \mathopen{}\left( \frac{{\pi }^{\ast }_{s} \mathopen{}\left( \mathopen{}\left\{ x\right\}\mathclose{} ; \mathcal{F}\right)\mathclose{} }{{\pi }_{s} \mathopen{}\left( \mathopen{}\left\{ x\right\}\mathclose{} ; \mathcal{H}\right)\mathclose{} } -  1\right)\mathclose{}  {\Lambda}^{A} \mathopen{}\left( \,\mathrm{d} \mathopen{}\left( s, x\right)\mathclose{} ; \mathcal{H}\right)\mathclose{}  \\
 &=\int  \int _{\mathcal{A}} \mathds{1} \mathopen{}\left\{ s \leq  t \wedge  {T}^{G}\right\}\mathclose{}  \mathopen{}\left( \frac{{\pi }^{\ast }_{s} \mathopen{}\left( \mathopen{}\left\{ x\right\}\mathclose{} ; \mathcal{F}\right)\mathclose{} }{{\pi }_{s} \mathopen{}\left( \mathopen{}\left\{ x\right\}\mathclose{} ; \mathcal{H}\right)\mathclose{} } -  1\right)\mathclose{}  {\pi }_{s} \mathopen{}\left( \,\mathrm{d} x; \mathcal{H}\right)\mathclose{}  {\Lambda}^{a} \mathopen{}\left( \,\mathrm{d} s; \mathcal{H}\right)\mathclose{}  \\
 &=\int  \mathds{1} \mathopen{}\left\{ s \leq  t \wedge  {T}^{G}\right\}\mathclose{}  \int _{\mathcal{A}} \mathopen{}\left( \frac{{\pi }^{\ast }_{s} \mathopen{}\left( \mathopen{}\left\{ x\right\}\mathclose{} ; \mathcal{F}\right)\mathclose{} }{{\pi }_{s} \mathopen{}\left( \mathopen{}\left\{ x\right\}\mathclose{} ; \mathcal{H}\right)\mathclose{} } -  1\right)\mathclose{}  {\pi }_{s} \mathopen{}\left( \,\mathrm{d} x; \mathcal{H}\right)\mathclose{}  {\Lambda}^{a} \mathopen{}\left( \,\mathrm{d} s; \mathcal{H}\right)\mathclose{}  \\
 &=\int  \mathds{1} \mathopen{}\left\{ s \leq  t \wedge  {T}^{G}\right\}\mathclose{}  \sum _{x \in  \mathcal{A}} \mathopen{}\left( \frac{{\pi }^{\ast }_{s} \mathopen{}\left( \mathopen{}\left\{ x\right\}\mathclose{} ; \mathcal{F}\right)\mathclose{} }{{\pi }_{s} \mathopen{}\left( \mathopen{}\left\{ x\right\}\mathclose{} ; \mathcal{H}\right)\mathclose{} } -  1\right)\mathclose{}  {\pi }_{s} \mathopen{}\left( \mathopen{}\left\{ x\right\}\mathclose{} ; \mathcal{H}\right)\mathclose{}  {\Lambda}^{a} \mathopen{}\left( \,\mathrm{d} s; \mathcal{H}\right)\mathclose{}  \\
 &=\int  \mathds{1} \mathopen{}\left\{ s \leq  t \wedge  {T}^{G}\right\}\mathclose{}  \sum _{x \in  \mathcal{A}} \frac{{\pi }^{\ast }_{s} \mathopen{}\left( \mathopen{}\left\{ x\right\}\mathclose{} ; \mathcal{F}\right)\mathclose{} }{{\pi }_{s} \mathopen{}\left( \mathopen{}\left\{ x\right\}\mathclose{} ; \mathcal{H}\right)\mathclose{} }{\pi }_{s} \mathopen{}\left( \mathopen{}\left\{ x\right\}\mathclose{} ; \mathcal{H}\right)\mathclose{}  {\Lambda}^{a} \mathopen{}\left( \,\mathrm{d} s; \mathcal{H}\right)\mathclose{}  - \int  \mathds{1} \mathopen{}\left\{ s \leq  t \wedge  {T}^{G}\right\}\mathclose{}  {\Lambda}^{a} \mathopen{}\left( \,\mathrm{d} s; \mathcal{H}\right)\mathclose{} .\end{aligned}\label{eq:K2}
\end{equation}
  Here, we note that the integrals are well-defined by Lemma~\ref{lemma:zerosetintegral}. Specifically, we have 
\begin{equation}
\begin{aligned}&\int  \mathds{1} \mathopen{}\left\{ s \leq  {T}^{G} \wedge  t\right\}\mathclose{}  \frac{{\pi }^{\ast }_{s} \mathopen{}\left( \mathopen{}\left\{ x\right\}\mathclose{} ; \mathcal{F}\right)\mathclose{} }{{\pi }_{s} \mathopen{}\left( \mathopen{}\left\{ x\right\}\mathclose{} ; \mathcal{H}\right)\mathclose{} }{\pi }_{s} \mathopen{}\left( \,\mathrm{d} x; \mathcal{H}\right)\mathclose{}  {\Lambda}^{a} \mathopen{}\left( \,\mathrm{d} s; \mathcal{H}\right)\mathclose{}  \\
 &\overset{\eqref{eq:zerosetintegral}}{=} \int  \mathds{1} \mathopen{}\left\{ s \leq  {T}^{G} \wedge  t\right\}\mathclose{}  \mathds{1} \mathopen{}\left\{ \mathopen{}\left( {\pi }^{\ast }_{s} \mathopen{}\left( \mathopen{}\left\{ x\right\}\mathclose{} \right)\mathclose{}  = 0 \vee  \mathopen{}\left( {\pi }_{s} \mathopen{}\left( \mathopen{}\left\{ x\right\}\mathclose{} ; \mathcal{H}\right)\mathclose{}  > 0\right)\mathclose{} \right)\mathclose{} \right\}\mathclose{} \frac{{\pi }^{\ast }_{s} \mathopen{}\left( \mathopen{}\left\{ x\right\}\mathclose{} ; \mathcal{F}\right)\mathclose{} }{{\pi }_{s} \mathopen{}\left( \mathopen{}\left\{ x\right\}\mathclose{} ; \mathcal{H}\right)\mathclose{} } {\pi }_{s} \mathopen{}\left( \,\mathrm{d} x; \mathcal{H}\right)\mathclose{}  {\Lambda}^{a} \mathopen{}\left( \,\mathrm{d} s; \mathcal{H}\right)\mathclose{}  \\
 &=\int  \mathds{1} \mathopen{}\left\{ s \leq  {T}^{G} \wedge  t\right\}\mathclose{}  \mathds{1} \mathopen{}\left\{ \mathopen{}\left( {\pi }^{\ast }_{s} \mathopen{}\left( \mathopen{}\left\{ x\right\}\mathclose{} \right)\mathclose{}  = 0 \vee  \mathopen{}\left( {\pi }_{s} \mathopen{}\left( \mathopen{}\left\{ x\right\}\mathclose{} ; \mathcal{H}\right)\mathclose{}  > 0\right)\mathclose{} \right)\mathclose{} \right\}\mathclose{}  {\pi }^{\ast }_{s} \mathopen{}\left( \,\mathrm{d} x; \mathcal{F}\right)\mathclose{}  {\Lambda}^{a} \mathopen{}\left( \,\mathrm{d} s; \mathcal{H}\right)\mathclose{}  \\
 &\overset{\eqref{eq:zerosetintegral}}{=}\int  \mathds{1} \mathopen{}\left\{ s \leq  {T}^{G} \wedge  t\right\}\mathclose{}  {\pi }^{\ast }_{s} \mathopen{}\left( \,\mathrm{d} x; \mathcal{F}\right)\mathclose{}  {\Lambda}^{a} \mathopen{}\left( \,\mathrm{d} s; \mathcal{H}\right)\mathclose{}  =\int  \mathds{1} \mathopen{}\left\{ s \leq  {T}^{G} \wedge  t\right\}\mathclose{}  {\Lambda}^{a} \mathopen{}\left( \,\mathrm{d} s; \mathcal{H}\right)\mathclose{} .\end{aligned}\label{eq:ProofTerm2}
\end{equation}
  Using \eqref{eq:K2} and \eqref{eq:ProofTerm2} shows that \(\int  \mathds{1} \mathopen{}\left\{ s \leq  t \wedge  {T}^{G}\right\}\mathclose{}  \mathopen{}\left( \frac{{\pi }^{\ast }_{s} \mathopen{}\left( \mathopen{}\left\{ x\right\}\mathclose{} ;\allowbreak  \mathcal{F}\right)\mathclose{} }{{\pi }_{s} \mathopen{}\left( \mathopen{}\left\{ x\right\}\mathclose{} ;\allowbreak  \mathcal{H}\right)\mathclose{} } -  1\right)\mathclose{}  {\Lambda}^{A} \mathopen{}\left( \,\allowbreak \mathrm{d} \mathopen{}\left( s,\allowbreak  x\right)\mathclose{} ;\allowbreak  \mathcal{H}\right)\mathclose{}  = 0,\allowbreak  P - \text{ a.s. }\) From this, we obtain \({K}^{\prime }_{t} \mathopen{}\left( \mathcal{H}\right)\mathclose{}  = {K}_{t} \mathopen{}\left( \mathcal{H}\right)\mathclose{}\). Using \eqref{eq:K1}, we get \eqref{eq:stochastic-exponential}.

Finally, for the last statement, we note that 
\[
\Delta  {K}_{t} \mathopen{}\left( \mathcal{H}\right)\mathclose{}  = \sum _{x \in  \mathcal{A}} \mathds{1} \mathopen{}\left\{ t \leq  {T}^{G}\right\}\mathclose{}  \mathopen{}\left( \frac{{\pi }^{\ast }_{t} \mathopen{}\left( \mathopen{}\left\{ x\right\}\mathclose{} ; \mathcal{F}\right)\mathclose{} }{{\pi }_{t} \mathopen{}\left( \mathopen{}\left\{ x\right\}\mathclose{} ; \mathcal{H}\right)\mathclose{} } -  1\right)\mathclose{}  {N}^{A} \mathopen{}\left( \mathopen{}\left\{ t\right\}\mathclose{} , \mathopen{}\left\{ x\right\}\mathclose{} \right)\mathclose{}  \geq  - 1.
\]
\end{proof}

\begin{arxivtheorem}{lemma-app}{Lemma}{}\label{lemma:zerosetintegral}
Under positivity and kernel exchangeability, for each \(x \in  \mathcal{A}\), 
\begin{equation}
\begin{aligned}& \int  \mathds{1} \mathopen{}\left\{ s \leq  {T}^{G} \wedge  t\right\}\mathclose{}  \mathds{1} \mathopen{}\left\{ \mathopen{}\left( {\pi }^{\ast }_{s} \mathopen{}\left( \mathopen{}\left\{ x\right\}\mathclose{} \right)\mathclose{}  = 1, {\pi }_{s} \mathopen{}\left( \mathopen{}\left\{ x\right\}\mathclose{} ; \mathcal{H}\right)\mathclose{}  = 0\right)\mathclose{} \right\}\mathclose{}  {\Lambda}^{a} \mathopen{}\left( \,\mathrm{d} s; \mathcal{H}\right)\mathclose{}  = 0, P - \text{ a.s. }\end{aligned}\label{eq:zerosetintegral}
\end{equation}
\end{arxivtheorem}

\begin{proof}[Proof]
To show \eqref{eq:zerosetintegral}, we use the definition of the compensator (Equation (4.1.3) of \citet{last1995marked}) and get that 
\[
\begin{aligned}&{\mathbb{E}}_{P} \mathopen{}\left[ \int  \mathds{1} \mathopen{}\left\{ s \leq  {T}^{G} \wedge  t\right\}\mathclose{}  \mathds{1} \mathopen{}\left\{ {\pi }^{\ast }_{s} \mathopen{}\left( \mathopen{}\left\{ x\right\}\mathclose{} \right)\mathclose{}  = 1, {\pi }_{s} \mathopen{}\left( \mathopen{}\left\{ x\right\}\mathclose{} ; \mathcal{H}\right)\mathclose{}  = 0\right\}\mathclose{} {\Lambda}^{a} \mathopen{}\left( \,\mathrm{d} s; \mathcal{H}\right)\mathclose{} \right]\mathclose{}  \\
 &= {\mathbb{E}}_{P} \mathopen{}\left[ \int  \mathds{1} \mathopen{}\left\{ s \leq  {T}^{G} \wedge  t\right\}\mathclose{}  \mathds{1} \mathopen{}\left\{ {\pi }^{\ast }_{s} \mathopen{}\left( \mathopen{}\left\{ x\right\}\mathclose{} \right)\mathclose{}  = 1, {\pi }_{s} \mathopen{}\left( \mathopen{}\left\{ x\right\}\mathclose{} ; \mathcal{H}\right)\mathclose{}  = 0\right\}\mathclose{}  {N}^{a} \mathopen{}\left( \,\mathrm{d} s\right)\mathclose{} \right]\mathclose{}  \\
 &= {\mathbb{E}}_{P} \mathopen{}\left[ \int  \mathds{1} \mathopen{}\left\{ s \leq  {T}^{G} \wedge  t\right\}\mathclose{}  \mathds{1} \mathopen{}\left\{ {\pi }^{\ast }_{s} \mathopen{}\left( \mathopen{}\left\{ x\right\}\mathclose{} \right)\mathclose{}  = 1, {\pi }_{s} \mathopen{}\left( \mathopen{}\left\{ x\right\}\mathclose{} ; \mathcal{F}\right)\mathclose{}  = 0\right\}\mathclose{}  {N}^{a} \mathopen{}\left( \,\mathrm{d} s\right)\mathclose{} \right]\mathclose{}  =0,\end{aligned}
\]
 by exchangeability (in the second equality) and positivity (in the last equality).
\end{proof}

\section{\texorpdfstring{Dependence on choice of kernels}{Dependence on choice of kernels}}\label{section:kernel-independence-choice}

\begin{arxivtheorem}{lemma-app}{Lemma}{}\label{lemma:choice-independence}
Suppose that \({\Lambda}^{a} \mathopen{}\left( \mathopen{}\left\{ t\right\}\mathclose{} ;\allowbreak  \mathcal{F}\right)\mathclose{}  < \infty\) for every \(t \in  \mathcal{T}\), which, in particular, holds if \({\Lambda}^{a} \mathopen{}\left( \mathopen{}\left( 0,\allowbreak  t\right]\mathclose{} ;\allowbreak \mathcal{F}\right)\mathclose{}  <\infty\) for every \(t \in  \mathcal{T}\), and that \({\pi }_{t} \mathopen{}\left( \,\allowbreak \mathrm{d} a;\allowbreak  \mathcal{F}\right)\mathclose{}  {\Lambda}^{a} \mathopen{}\left( \,\allowbreak \mathrm{d} t;\allowbreak  \mathcal{F}\right)\mathclose{}\) and \({\pi }^{\prime }_{t} \mathopen{}\left( \,\allowbreak \mathrm{d} a;\allowbreak  \mathcal{F}\right)\mathclose{}  {\mathopen{}\left( {\Lambda}^{a}\right)\mathclose{} }^{\prime } \mathopen{}\left( \,\allowbreak \mathrm{d} t;\allowbreak  \mathcal{F}\right)\mathclose{}\) are both \(P\)-\({\mathcal{F}}_{t}\)-compensators of \({N}^{A} \mathopen{}\left( \,\allowbreak \mathrm{d} \mathopen{}\left( t,\allowbreak  a\right)\mathclose{} \right)\mathclose{}\), such that \({\pi }_{t} \mathopen{}\left( \,\allowbreak \mathrm{d} a;\allowbreak  \mathcal{F}\right)\mathclose{}\) and \({\pi }^{\prime }_{t} \mathopen{}\left( \,\allowbreak \mathrm{d} a;\allowbreak  \mathcal{F}\right)\mathclose{}\) are both \({\mathcal{F}}_{t}\)-predictable kernels. Then, for all measurable sets \(B \subseteq  \mathcal{A}\), we have that for every \(k \in  \mathbb{N}\) 
\[
\mathds{1} \mathopen{}\left\{ {T}^{a}_{\mathopen{}\left( k\right)\mathclose{} } \leq  \tau \right\}\mathclose{}  {\pi }_{{T}^{a}_{\mathopen{}\left( k\right)\mathclose{} }} \mathopen{}\left( B;\mathcal{F}\right)\mathclose{}  = \mathds{1} \mathopen{}\left\{ {T}^{a}_{\mathopen{}\left( k\right)\mathclose{} } \leq  \tau \right\}\mathclose{}  {\pi }^{\prime }_{{T}^{a}_{\mathopen{}\left( k\right)\mathclose{} }}\mathopen{}\left( B;\mathcal{F}\right)\mathclose{} , P - \text{ a.s. }
\]
\end{arxivtheorem}

\begin{proof}[Proof]
We have for all non-negative \({\mathcal{F}}_{t}\)-predictable functions \(f\mathopen{}\left( s,\allowbreak x\right)\mathclose{}\) that 
\begin{equation}
\begin{aligned}{\mathbb{E}}_{P} \mathopen{}\left[ \int  f\mathopen{}\left( s,x\right)\mathclose{}  {\pi }^{\prime }_{s} \mathopen{}\left( \,\mathrm{d} x; \mathcal{F}\right)\mathclose{}  {\mathopen{}\left( {\Lambda}^{a}\right)\mathclose{} }^{\prime } \mathopen{}\left( \,\mathrm{d} s; \mathcal{F}\right)\mathclose{} \right]\mathclose{}  &= {\mathbb{E}}_{P} \mathopen{}\left[ \int  \sum _{x \in  \mathcal{A}} f\mathopen{}\left( s,x\right)\mathclose{}  {\pi }^{\prime }_{s} \mathopen{}\left( \mathopen{}\left\{ x\right\}\mathclose{} ; \mathcal{F}\right)\mathclose{}  {\mathopen{}\left( {\Lambda}^{a}\right)\mathclose{} }^{\prime } \mathopen{}\left( \,\mathrm{d} s; \mathcal{F}\right)\mathclose{} \right]\mathclose{}  \\
 &= {\mathbb{E}}_{P} \mathopen{}\left[ \int  \sum _{x \in  \mathcal{A}} f\mathopen{}\left( s,x\right)\mathclose{}  {\pi }^{\prime }_{s} \mathopen{}\left( \mathopen{}\left\{ x\right\}\mathclose{} ; \mathcal{F}\right)\mathclose{}  {N}^{a} \mathopen{}\left( \,\mathrm{d} s\right)\mathclose{} \right]\mathclose{}  \\
 &= {\mathbb{E}}_{P} \mathopen{}\left[ \int  \sum _{x \in  \mathcal{A}} f\mathopen{}\left( s,x\right)\mathclose{}  {\pi }^{\prime }_{s} \mathopen{}\left( \mathopen{}\left\{ x\right\}\mathclose{} ; \mathcal{F}\right)\mathclose{}  {\Lambda}^{a} \mathopen{}\left( \,\mathrm{d} s; \mathcal{F}\right)\mathclose{} \right]\mathclose{}  \\
 &= {\mathbb{E}}_{P} \mathopen{}\left[ \int  f\mathopen{}\left( s,x\right)\mathclose{}  {\pi }^{\prime }_{s} \mathopen{}\left( \,\mathrm{d} x; \mathcal{F}\right)\mathclose{}  {\Lambda}^{a} \mathopen{}\left( \,\mathrm{d} s; \mathcal{F}\right)\mathclose{} \right]\mathclose{}\end{aligned}\label{eq:kernel-independence-calc}
\end{equation}
  by the definition of the compensator (Equation (4.1.3) of \citet{last1995marked}). Hence, \({\pi }^{\prime }_{t} \mathopen{}\left( \,\allowbreak \mathrm{d} x;\allowbreak  \mathcal{F}\right)\mathclose{}  {\Lambda}^{a} \mathopen{}\left( \,\allowbreak \mathrm{d} t;\allowbreak  \mathcal{F}\right)\mathclose{}\) is a \(P\)-\({\mathcal{F}}_{t}\)-compensator of \({N}^{A} \mathopen{}\left( \,\allowbreak \mathrm{d} \mathopen{}\left( t,\allowbreak  a\right)\mathclose{} \right)\mathclose{}\). Using \({\Lambda}^{a} \mathopen{}\left( \mathopen{}\left\{ t\right\}\mathclose{} ;\allowbreak  \mathcal{F}\right)\mathclose{}  < \infty\) for every \(t \in  \mathcal{T}\) and that \(\mathds{1} \mathopen{}\left\{ {T}_{\infty } \mathopen{}\left( {\Lambda}^{a}\right)\mathclose{}  < t\right\}\mathclose{} =0\) almost surely (\({T}_{\infty } \mathopen{}\left( {\Lambda}^{a}\right)\mathclose{} ={T}_{\infty }\) \(P\)-a.s. (Theorem 4.1.7 (ii) of \citet{last1995marked}) and \({T}_{\infty } = \infty\) \(P\)-a.s. by the no-explosion condition), Theorem 4.2.1 of \citet{last1995marked} states that \({\pi }^{\prime }_{t} \mathopen{}\left( \,\allowbreak \mathrm{d} a;\allowbreak  \mathcal{F}\right)\mathclose{}  = {\pi }_{t} \mathopen{}\left( \,\allowbreak \mathrm{d} a;\allowbreak  \mathcal{F}\right)\mathclose{}\) \({\Lambda}^{a} \mathopen{}\left( \,\allowbreak \mathrm{d} t,\allowbreak  \omega \right)\mathclose{}  P \mathopen{}\left( \,\allowbreak \mathrm{d} \omega \right)\mathclose{}\)-almost everywhere. Hence, 
\begin{equation}
\begin{aligned}& {\mathbb{E}}_{P} \mathopen{}\left[ \mathds{1} \mathopen{}\left\{ {T}^{a}_{\mathopen{}\left( k\right)\mathclose{} } \leq  \tau \right\}\mathclose{}  \mathds{1} \mathopen{}\left\{ {\pi }_{{T}^{a}_{\mathopen{}\left( k\right)\mathclose{} }} \mathopen{}\left( B;\mathcal{F}\right)\mathclose{}  \neq  {\pi }^{\prime }_{{T}^{a}_{\mathopen{}\left( k\right)\mathclose{} }}\mathopen{}\left( B;\mathcal{F}\right)\mathclose{} \right\}\mathclose{} \right]\mathclose{}  \\
 &= {\mathbb{E}}_{P} \mathopen{}\left[ \int  \mathds{1} \mathopen{}\left\{ {T}^{a}_{\mathopen{}\left( k- 1\right)\mathclose{} } < t \leq  {T}^{a}_{\mathopen{}\left( k\right)\mathclose{} }\right\}\mathclose{}  \mathds{1} \mathopen{}\left\{ {\pi }_{t} \mathopen{}\left( B;\mathcal{F}\right)\mathclose{}  \neq  {\pi }^{\prime }_{t}\mathopen{}\left( B;\mathcal{F}\right)\mathclose{} \right\}\mathclose{}  {N}^{a} \mathopen{}\left( \,\mathrm{d} t\right)\mathclose{} \right]\mathclose{}  \\
 &= {\mathbb{E}}_{P} \mathopen{}\left[ \int  \mathds{1} \mathopen{}\left\{ {T}^{a}_{\mathopen{}\left( k- 1\right)\mathclose{} } < t \leq  {T}^{a}_{\mathopen{}\left( k\right)\mathclose{} }\right\}\mathclose{}  \mathds{1} \mathopen{}\left\{ {\pi }_{t} \mathopen{}\left( B;\mathcal{F}\right)\mathclose{}  \neq  {\pi }^{\prime }_{t}\mathopen{}\left( B;\mathcal{F}\right)\mathclose{} \right\}\mathclose{}  {\Lambda}^{a} \mathopen{}\left( \,\mathrm{d} t; \mathcal{F}\right)\mathclose{} \right]\mathclose{}  = 0,\end{aligned}\label{eq:kernel-independence-equal-kernels}
\end{equation}
  as desired using the definition of the compensator (Equation (4.1.3) of \citet{last1995marked}), noting that the functions \(t \mapsto  \mathds{1} \mathopen{}\left\{ {\pi }_{t} \mathopen{}\left( B;\allowbreak \mathcal{F}\right)\mathclose{}  \neq  {\pi }^{\prime }_{t}\mathopen{}\left( B;\allowbreak \mathcal{F}\right)\mathclose{} \right\}\mathclose{}\) and \(t \mapsto  \mathds{1} \mathopen{}\left\{ {T}^{a}_{\mathopen{}\left( k- 1\right)\mathclose{} } < t \leq  {T}^{a}_{\mathopen{}\left( k\right)\mathclose{} }\right\}\mathclose{}\) are \({\mathcal{F}}_{t}\)-predictable (Theorem 2.1.21 of \citet{last1995marked}).
\end{proof}

\section{\texorpdfstring{Proof of a sufficient criterion for \(W\) to satisfy \({\mathbb{E}}_{P} \mathopen{}\left[ W\mathopen{}\left( t;\allowbreak  \mathcal{F}\right)\mathclose{} \right]\mathclose{} =1\) for all \(t \in  \mathcal{T}\)}{Proof of a sufficient criterion for W to satisfy E\_P [W(t; F)]=1 for all t ∈ T}}\label{section:proof-positivity}

The statement holds both when the filtration \(\mathcal{F}\) is completed by adding all \(P\)-null sets to it and when it is not completed (completeness is described in Theorem~\ref{thm:identifiabilitymartingale}). The proof is simpler in the first case, which is what we will present here. For the other case, see Theorem 10.2.2 of \citet{last1995marked}. With \({K}_{t} \mathopen{}\left( \mathcal{F}\right)\mathclose{}\) given in \eqref{eq:KtMG} such that \(W\mathopen{}\left( t;\allowbreak  \mathcal{F}\right)\mathclose{}  = \Prodi _{s \leq  t} \mathopen{}\left( 1+\,\allowbreak \mathrm{d} {K}_{s} \mathopen{}\left( \mathcal{F}\right)\mathclose{} \right)\mathclose{}\) and \(\Delta  {K}_{t} \mathopen{}\left( \mathcal{F}\right)\mathclose{}  \geq  - 1\) by Lemma~\ref{lemma:stochastic-exponential}, Lemma 15.3.2 of \citet{cohen2015stochastic} then shows that \(W\mathopen{}\left( t;\allowbreak  \mathcal{F}\right)\mathclose{}\) is a local \(P\)-\({\mathcal{F}}_{t}\)-martingale. By definition, this means that there exists a sequence of stopping times \({S}_{n} \uparrow  \infty\) such that for all \(n \in  \mathbb{N}\), \(W \mathopen{}\left( t \wedge  {S}_{n};\allowbreak  \mathcal{F}\right)\mathclose{}\) is a \(P\)-\({\mathcal{F}}_{t}\)-martingale, that is, \({\mathbb{E}}_{P} \mathopen{}\left[ W \mathopen{}\left( t \wedge  {S}_{n};\allowbreak  \mathcal{F}\right)\mathclose{}  \mathrel{\mkern1mu|\mkern1mu} {\mathcal{F}}_{s}\right]\mathclose{}  = W \mathopen{}\left( s \wedge  {S}_{n};\allowbreak  \mathcal{F}\right)\mathclose{}\) for \(s\leq t\) and all \(n \in  \mathbb{N}\). Since \(W\) is uniformly bounded by our assumptions, dominated convergence for conditional expectations shows that \(W\) is a full \(P\)-\({\mathcal{F}}_{t}\)-martingale. This implies that \({\mathbb{E}}_{P} \mathopen{}\left[ W\mathopen{}\left( \tau ;\allowbreak  \mathcal{F}\right)\mathclose{} \right]\mathclose{}  = {\mathbb{E}}_{P} \mathopen{}\left[ W\mathopen{}\left( 0;\allowbreak  \mathcal{F}\right)\mathclose{} \right]\mathclose{}  = {\mathbb{E}}_{P} \mathopen{}\left[ 1\right]\mathclose{}  = 1\).

\section{\texorpdfstring{Proof of Theorem~\ref{thm:FGSR}}{Proof of thm:FGSR}}\label{section:proof-FGSR}

Overall, the proof of the statement requires two main steps. First, we show that discrete-time filtrations can approximate the continuous-time filtration. Then, we use FGSR and a classical identity expressing the intensities as limiting probabilities of there being a jump in a small interval divided by the length of that interval and show that the treatment kernels are the same almost surely on a countable set of times. By the regularity conditions, this will ensure the kernels are the same at the treatment-decision times.

For the first step, we consider a sequence of partitions from \(0\) up to \(\tau\) which tend to the identity, that is, \(0 = {t}^{n\ast }_{0} < {t}^{n\ast }_{1} < \ldots  < {t}^{n\ast }_{{k}_{n}} = \tau\) and \(\sup _{j} |{t}^{n\ast }_{j} -  {t}^{n\ast }_{j- 1}| \to  0\) as \(n \to  \infty\). Denote this partition by \({\mathcal{P}}^{\ast }_{n}\). For \(n \in  \mathbb{N}\), let \({\mathcal{P}}_{n}\) be the partition that contains all previous partitions of \(\mathopen{}\left[ 0,\allowbreak  \tau \right]\mathclose{}\) given by 
\[
\begin{aligned}{\mathcal{P}}_{n} &= {\cup }^{n}_{j=1} {\mathcal{P}}^{\ast }_{j}, \mkern18.0mu  {\mathcal{P}}_{\infty } &= {\cup }^{\infty }_{n=1} {\mathcal{P}}^{\ast }_{n}.\end{aligned}
\]
 Then \({\mathcal{P}}_{n} \uparrow  {\mathcal{P}}_{\infty }\). Let \(Z\mathopen{}\left( s\right)\mathclose{}  = \mathopen{}\left( X\mathopen{}\left( s\right)\mathclose{} ,\allowbreak A \mathopen{}\left( s\right)\mathclose{} \right)\mathclose{}\) and \({\mathcal{F}}^{{\mathcal{P}}_{n}}_{t} = \sigma \mathopen{}\left( Z\mathopen{}\left( s\right)\mathclose{} : s \leq  t,\allowbreak  s \in  {\mathcal{P}}_{n}\right)\mathclose{}\). Then, we have that \({\mathcal{F}}^{{\mathcal{P}}_{n}}_{t} \uparrow  {\mathcal{F}}^{{\mathcal{P}}_{\infty }}_{t}\). We now claim that \({\mathcal{F}}^{{\mathcal{P}}_{\infty }}_{t} = {\mathcal{F}}_{t}\) for \(t \in  {\mathcal{P}}_{\infty }\). To see this, first note that \({\mathcal{F}}_{t}\) includes all time points so that \({\mathcal{F}}^{{\mathcal{P}}_{\infty }}_{t} \subseteq  {\mathcal{F}}_{t}\). Now consider \(Z\mathopen{}\left( s\right)\mathclose{}\) for some \(s \leq  t\). If \(s \in  {\mathcal{P}}_{\infty }\), then \(Z\mathopen{}\left( s\right)\mathclose{}\) is \({\mathcal{F}}^{{\mathcal{P}}_{\infty }}_{t}\)-measurable. On the other hand, if \(s \notin  {\mathcal{P}}_{\infty }\), then, since \(Z\) is càdlàg (right-continuous with left limits), we have that \(Z\mathopen{}\left( s\right)\mathclose{}  = \lim _{n \to  \infty } Z\mathopen{}\left( {r}_{n}\right)\mathclose{}\) for some sequence \({r}_{n} \downarrow  s\) with \({r}_{n} \in  {\mathcal{P}}_{\infty }\). This shows that \(Z\mathopen{}\left( s\right)\mathclose{}\) is \({\mathcal{F}}^{{\mathcal{P}}_{\infty }}_{t}\)-measurable since each \(Z\mathopen{}\left( {r}_{n}\right)\mathclose{}\) is \({\mathcal{F}}^{{\mathcal{P}}_{\infty }}_{t}\)-measurable. Hence, \({\mathcal{F}}_{t} \subseteq  {\mathcal{F}}^{{\mathcal{P}}_{\infty }}_{t}\).

Now let \(t \in  {\mathcal{P}}_{\infty } \cap  \mathopen{}\left[ 0,\allowbreak  \tau \right)\mathclose{}\). We can choose \({\pi }_{t} \mathopen{}\left( \,\allowbreak \mathrm{d} x;\allowbreak  \mathcal{F}\right)\mathclose{}  = \frac{{\lambda }^{A}_{t} \mathopen{}\left( \,\allowbreak \mathrm{d} x;\allowbreak  \mathcal{F}\right)\mathclose{} }{{\lambda }^{a}_{t} \mathopen{}\left( \mathcal{F}\right)\mathclose{} }\) as a kernel satisfying \eqref{eq:kernels-A} with \(\frac{0}{0}={\delta }_{{a}_{0}}\). Note that on \(\mathopen{}\left( {\lambda }^{a}_{t+} \mathopen{}\left( \mathcal{F}\right)\mathclose{}  > 0,\allowbreak  {\lambda }^{a}_{t+} \mathopen{}\left( \mathcal{H}\right)\mathclose{}  > 0\right)\mathclose{}\), we have 
\begin{equation}
\begin{aligned}{\pi }_{t +} \mathopen{}\left( \,\mathrm{d} x; \mathcal{F}\right)\mathclose{}  &= \frac{{\lambda }^{A}_{t +} \mathopen{}\left( \,\mathrm{d} x; \mathcal{F}\right)\mathclose{} }{{\lambda }^{a}_{t+} \mathopen{}\left( \mathcal{F}\right)\mathclose{} } = \lim _{h \downarrow  0} \frac{\frac{P \mathopen{}\left( {N}^{a} \mathopen{}\left( t+h\right)\mathclose{}  -  {N}^{a} \mathopen{}\left( t\right)\mathclose{}  = 1, A \mathopen{}\left( t + h\right)\mathclose{}  \in  \,\mathrm{d} x \mathrel{\mkern1mu|\mkern1mu} {\mathcal{F}}_{t}\right)\mathclose{} }{h}}{\frac{P \mathopen{}\left( {N}^{a} \mathopen{}\left( t+h\right)\mathclose{}  -  {N}^{a} \mathopen{}\left( t\right)\mathclose{}  = 1 \mathrel{\mkern1mu|\mkern1mu} {\mathcal{F}}_{t}\right)\mathclose{} }{h}} \\
 &= \lim _{h \downarrow  0} \frac{\lim _{n \to  \infty } P \mathopen{}\left( {N}^{a} \mathopen{}\left( t+h\right)\mathclose{}  -  {N}^{a} \mathopen{}\left( t\right)\mathclose{}  = 1, A \mathopen{}\left( t + h\right)\mathclose{}  \in  \,\mathrm{d} x \mathrel{\mkern1mu|\mkern1mu} {\mathcal{F}}^{{\mathcal{P}}_{n}}_{t}\right)\mathclose{} }{\lim _{n \to  \infty } P \mathopen{}\left( {N}^{a} \mathopen{}\left( t+h\right)\mathclose{}  -  {N}^{a} \mathopen{}\left( t\right)\mathclose{}  = 1 \mathrel{\mkern1mu|\mkern1mu} {\mathcal{F}}^{{\mathcal{P}}_{n}}_{t}\right)\mathclose{} }.\end{aligned}\label{eq:FTSRpart}
\end{equation}
  The second equality follows using standard results about intensities, i.e., Theorem 8.3.13 of \citet{last1995marked}. The third equality follows from the martingale convergence property of conditional expectations and the fact that \({\mathcal{F}}^{{\mathcal{P}}_{n}}_{t} \uparrow  {\mathcal{F}}_{t}\), as we argued previously. Now pick the partition \({\mathcal{P}}^{\ast }_{n}\) such that the mesh at the \(n\)th step is \(< \frac{{C}^{\ast }}{{n}^{2}}\), that is, \(\sup _{j} |{t}^{n\ast }_{j} -  {t}^{n\ast }_{j- 1}| < \frac{{C}^{\ast }}{{n}^{2}}\) for some \({C}^{\ast } > 0\). For each \(n\), let \(j \mathopen{}\left( t,\allowbreak  n\right)\mathclose{}\) be an index such that \({t}^{n}_{j \mathopen{}\left( t,\allowbreak  n\right)\mathclose{} - 1} \leq  t < {t}^{n}_{j \mathopen{}\left( t,\allowbreak  n\right)\mathclose{} }\), where \(0={t}^{n}_{0} < {t}^{n}_{1} < \ldots\) denote the partition points of \({\mathcal{P}}_{n}\). We find that 
\begin{equation}
\begin{aligned}&|{\mathbb{E}}_{P} \mathopen{}\left[ \mathds{1} \mathopen{}\left\{ {N}^{a} \mathopen{}\left( t+h\right)\mathclose{}  -  {N}^{a} \mathopen{}\left( {t}^{n}_{j \mathopen{}\left( t, n\right)\mathclose{} - 1}\right)\mathclose{}  = 1\right\}\mathclose{}  \mathrel{\mkern1mu|\mkern1mu} {\mathcal{F}}^{{\mathcal{P}}_{n}}_{t}\right]\mathclose{}  -  {\mathbb{E}}_{P} \mathopen{}\left[ \mathds{1} \mathopen{}\left\{ {N}^{a} \mathopen{}\left( t+h\right)\mathclose{}  -  {N}^{a} \mathopen{}\left( t\right)\mathclose{}  = 1\right\}\mathclose{}  \mathrel{\mkern1mu|\mkern1mu} {\mathcal{F}}^{{\mathcal{P}}_{n}}_{t}\right]\mathclose{}  |\\
 &\leq  {\mathbb{E}}_{P} \mathopen{}\left[ |\mathds{1} \mathopen{}\left\{ {N}^{a} \mathopen{}\left( t+h\right)\mathclose{}  -  {N}^{a} \mathopen{}\left( {t}^{n}_{j \mathopen{}\left( t, n\right)\mathclose{} - 1}\right)\mathclose{}  = 1\right\}\mathclose{}  -  \mathds{1} \mathopen{}\left\{ {N}^{a} \mathopen{}\left( t+h\right)\mathclose{}  -  {N}^{a} \mathopen{}\left( t\right)\mathclose{}  = 1\right\}\mathclose{} | | {\mathcal{F}}^{{\mathcal{P}}_{n}}_{t}\right]\mathclose{}  \to  0, \\
 \\
 &|{\mathbb{E}}_{P} \mathopen{}\left[ \mathds{1} \mathopen{}\left\{ A \mathopen{}\left( t + h\right)\mathclose{}  \in  \,\mathrm{d} x, {N}^{a} \mathopen{}\left( t+h\right)\mathclose{}  -  {N}^{a} \mathopen{}\left( {t}^{n}_{j \mathopen{}\left( t, n\right)\mathclose{} - 1}\right)\mathclose{}  = 1\right\}\mathclose{}  \mathrel{\mkern1mu|\mkern1mu} {\mathcal{F}}^{{\mathcal{P}}_{n}}_{t}\right]\mathclose{}  \\
 &\quad  -  {\mathbb{E}}_{P} \mathopen{}\left[ \mathds{1} \mathopen{}\left\{ A \mathopen{}\left( t + h\right)\mathclose{}  \in  \,\mathrm{d} x, {N}^{a} \mathopen{}\left( t+h\right)\mathclose{}  -  {N}^{a} \mathopen{}\left( t\right)\mathclose{}  = 1\right\}\mathclose{}  \mathrel{\mkern1mu|\mkern1mu} {\mathcal{F}}^{{\mathcal{P}}_{n}}_{t}\right]\mathclose{}  | \\
 &\leq {\mathbb{E}}_{P} \mathopen{}\left[ |\mathds{1} \mathopen{}\left\{ {N}^{a} \mathopen{}\left( t+h\right)\mathclose{}  -  {N}^{a} \mathopen{}\left( {t}^{n}_{j \mathopen{}\left( t, n\right)\mathclose{} - 1}\right)\mathclose{}  = 1\right\}\mathclose{}  -  \mathds{1} \mathopen{}\left\{ {N}^{a} \mathopen{}\left( t+h\right)\mathclose{}  -  {N}^{a} \mathopen{}\left( t\right)\mathclose{}  = 1\right\}\mathclose{} | | {\mathcal{F}}^{{\mathcal{P}}_{n}}_{t}\right]\mathclose{}  \to  0,\end{aligned}\label{eq:regularityFTSR}
\end{equation}
  almost surely as \(n \to  \infty\) for each \(t\) and fixed \(h>0\) since \({t}^{n}_{j \mathopen{}\left( t,\allowbreak  n\right)\mathclose{} - 1} = t\) eventually in \(n\) because the partitions are nested.

  By \eqref{eq:regularityFTSR} and \eqref{eq:FTSRpart}, we obtain that 
\[
\begin{aligned}{\pi }_{t +} \mathopen{}\left( \,\mathrm{d} x; \mathcal{F}\right)\mathclose{}  &= \lim _{h \downarrow  0} \frac{\lim _{n \to  \infty } P \mathopen{}\left( {N}^{a} \mathopen{}\left( t+h\right)\mathclose{}  -  {N}^{a} \mathopen{}\left( {t}^{n}_{j \mathopen{}\left( t, n\right)\mathclose{} - 1}\right)\mathclose{}  = 1, A \mathopen{}\left( t + h\right)\mathclose{}  \in  \,\mathrm{d} x \mathrel{\mkern1mu|\mkern1mu} {\mathcal{F}}^{{\mathcal{P}}_{n}}_{t}\right)\mathclose{} }{\lim _{n \to  \infty } P \mathopen{}\left( {N}^{a} \mathopen{}\left( t+h\right)\mathclose{}  -  {N}^{a} \mathopen{}\left( {t}^{n}_{j \mathopen{}\left( t, n\right)\mathclose{} - 1}\right)\mathclose{}  = 1 \mathrel{\mkern1mu|\mkern1mu} {\mathcal{F}}^{{\mathcal{P}}_{n}}_{t}\right)\mathclose{} } \\
 &= \lim _{h \downarrow  0} \lim _{n \to  \infty } P \mathopen{}\left( A \mathopen{}\left( t + h\right)\mathclose{}  \in  \,\mathrm{d} x \mathrel{\mkern1mu|\mkern1mu} {N}^{a} \mathopen{}\left( t+h\right)\mathclose{}  -  {N}^{a} \mathopen{}\left( {t}^{n}_{j \mathopen{}\left( t, n\right)\mathclose{} - 1}\right)\mathclose{}  = 1, {\mathcal{F}}^{{\mathcal{P}}_{n}}_{t}\right)\mathclose{}  \\
 &= \lim _{h \downarrow  0} \lim _{n \to  \infty } P \mathopen{}\left( A \mathopen{}\left( t + h\right)\mathclose{}  \in  \,\mathrm{d} x \mathrel{\mkern1mu|\mkern1mu} {N}^{a} \mathopen{}\left( t+h\right)\mathclose{}  -  {N}^{a} \mathopen{}\left( {t}^{n}_{j \mathopen{}\left( t, n\right)\mathclose{} - 1}\right)\mathclose{}  = 1, {\mathcal{F}}^{{\mathcal{P}}_{n}}_{{t}^{n}_{j \mathopen{}\left( t, n\right)\mathclose{} - 1}}\right)\mathclose{} .\end{aligned}
\]

By the same steps, we conclude that 
\[
{\pi }_{t +} \mathopen{}\left( \,\mathrm{d} x; \mathcal{H}\right)\mathclose{}  = \lim _{h \downarrow  0} \lim _{n \to  \infty } P \mathopen{}\left( A \mathopen{}\left( t + h\right)\mathclose{}  \in  \,\mathrm{d} x \mathrel{\mkern1mu|\mkern1mu} {N}^{a} \mathopen{}\left( t+h\right)\mathclose{}  -  {N}^{a} \mathopen{}\left( {t}^{n}_{j \mathopen{}\left( t, n\right)\mathclose{} - 1}\right)\mathclose{}  = 1, {\mathcal{F}}^{{\mathcal{P}}_{n}}_{{t}^{n}_{j \mathopen{}\left( t, n\right)\mathclose{} - 1}}, {Y}^{g} \mathopen{}\left( \tau \right)\mathclose{} \right)\mathclose{}
\]
 on \(\mathopen{}\left( {\lambda }^{a}_{t+} \mathopen{}\left( \mathcal{F}\right)\mathclose{}  > 0,\allowbreak  {\lambda }^{a}_{t+} \mathopen{}\left( \mathcal{H}\right)\mathclose{}  > 0\right)\mathclose{}\). Let 
{\small
\[
\resizebox{\dimexpr\linewidth-4em\relax}{!}{$\displaystyle {E}_{n h} = \mathds{1} \mathopen{}\left\{ P \mathopen{}\left( {N}^{a} \mathopen{}\left( t+h\right)\mathclose{}  -  {N}^{a} \mathopen{}\left( {t}^{n}_{j \mathopen{}\left( t, n\right)\mathclose{} - 1}\right)\mathclose{}  = 1\mathrel{\mkern1mu|\mkern1mu} {\mathcal{F}}^{{\mathcal{P}}_{n}}_{{t}^{n}_{j \mathopen{}\left( t, n\right)\mathclose{} - 1}}\right)\mathclose{}  > 0, P \mathopen{}\left( {N}^{a} \mathopen{}\left( t+h\right)\mathclose{}  -  {N}^{a} \mathopen{}\left( {t}^{n}_{j \mathopen{}\left( t, n\right)\mathclose{} - 1}\right)\mathclose{}  = 1\mathrel{\mkern1mu|\mkern1mu} {\mathcal{F}}^{{\mathcal{P}}_{n}}_{{t}^{n}_{j \mathopen{}\left( t, n\right)\mathclose{} - 1}}, {Y}^{g} \mathopen{}\left( \tau \right)\mathclose{} \right)\mathclose{}  > 0\right\}\mathclose{}$}
\]
}
. By the arguments given earlier, \(\lim _{h \downarrow  0} \lim _{n \to  \infty } {E}_{n h} = 1\) on \(\mathopen{}\left( {\lambda }^{a}_{t+} \mathopen{}\left( \mathcal{F}\right)\mathclose{}  > 0,\allowbreak  {\lambda }^{a}_{t+} \mathopen{}\left( \mathcal{H}\right)\mathclose{}  > 0\right)\mathclose{}\).  We conclude by FGSR on \(\mathopen{}\left( {\lambda }^{a}_{t+} \mathopen{}\left( \mathcal{F}\right)\mathclose{}  > 0,\allowbreak  {\lambda }^{a}_{t+} \mathopen{}\left( \mathcal{H}\right)\mathclose{}  > 0\right)\mathclose{}\): 
\[
\begin{aligned}{\pi }_{t +} \mathopen{}\left( \,\mathrm{d} x; \mathcal{F}\right)\mathclose{}  &= \lim _{h \downarrow  0} \lim _{n \to  \infty } P \mathopen{}\left( A \mathopen{}\left( t + h\right)\mathclose{}  \in  \,\mathrm{d} x \mathrel{\mkern1mu|\mkern1mu} {N}^{a} \mathopen{}\left( t+h\right)\mathclose{}  -  {N}^{a} \mathopen{}\left( {t}^{n}_{j \mathopen{}\left( t, n\right)\mathclose{} - 1}\right)\mathclose{}  = 1, {\mathcal{F}}^{{\mathcal{P}}_{n}}_{{t}^{n}_{j \mathopen{}\left( t, n\right)\mathclose{} - 1}}\right)\mathclose{}  \\
 &= \lim _{h \downarrow  0} \lim _{n \to  \infty } {E}_{n h} P \mathopen{}\left( A \mathopen{}\left( t + h\right)\mathclose{}  \in  \,\mathrm{d} x \mathrel{\mkern1mu|\mkern1mu} {N}^{a} \mathopen{}\left( t+h\right)\mathclose{}  -  {N}^{a} \mathopen{}\left( {t}^{n}_{j \mathopen{}\left( t, n\right)\mathclose{} - 1}\right)\mathclose{}  = 1, {\mathcal{F}}^{{\mathcal{P}}_{n}}_{{t}^{n}_{j \mathopen{}\left( t, n\right)\mathclose{} - 1}}\right)\mathclose{}  \\
 &\overset{\mathopen{}\left( c\right)\mathclose{} }{=} \lim _{h \downarrow  0} \lim _{n \to  \infty } {E}_{n h} P \mathopen{}\left( A \mathopen{}\left( t + h\right)\mathclose{}  \in  \,\mathrm{d} x \mathrel{\mkern1mu|\mkern1mu} {N}^{a} \mathopen{}\left( t+h\right)\mathclose{}  -  {N}^{a} \mathopen{}\left( {t}^{n}_{j \mathopen{}\left( t, n\right)\mathclose{} - 1}\right)\mathclose{}  = 1, {\mathcal{F}}^{{\mathcal{P}}_{n}}_{{t}^{n}_{j \mathopen{}\left( t, n\right)\mathclose{} - 1}}, {Y}^{g} \mathopen{}\left( \tau \right)\mathclose{} \right)\mathclose{}  \\
 &= \lim _{h \downarrow  0} \lim _{n \to  \infty } P \mathopen{}\left( A \mathopen{}\left( t + h\right)\mathclose{}  \in  \,\mathrm{d} x \mathrel{\mkern1mu|\mkern1mu} {N}^{a} \mathopen{}\left( t+h\right)\mathclose{}  -  {N}^{a} \mathopen{}\left( {t}^{n}_{j \mathopen{}\left( t, n\right)\mathclose{} - 1}\right)\mathclose{}  = 1, {\mathcal{F}}^{{\mathcal{P}}_{n}}_{{t}^{n}_{j \mathopen{}\left( t, n\right)\mathclose{} - 1}}, {Y}^{g} \mathopen{}\left( \tau \right)\mathclose{} \right)\mathclose{}  \\
 &= {\pi }_{t +} \mathopen{}\left( \,\mathrm{d} x; \mathcal{H}\right)\mathclose{} .\end{aligned}
\]
 In \(\mathopen{}\left( c\right)\mathclose{}\), we use \eqref{eq:cond-ind-new-measure-2}. From this, we have that \({\lambda }^{a}_{t+} \mathopen{}\left( \mathcal{F}\right)\mathclose{}  {\lambda }^{a}_{t+} \mathopen{}\left( \mathcal{H}\right)\mathclose{}  {\pi }_{t +} \mathopen{}\left( \,\allowbreak \mathrm{d} x;\allowbreak  \mathcal{F}\right)\mathclose{}  = {\lambda }^{a}_{t+} \mathopen{}\left( \mathcal{F}\right)\mathclose{}  {\lambda }^{a}_{t+} \mathopen{}\left( \mathcal{H}\right)\mathclose{}  {\pi }_{t +} \mathopen{}\left( \,\allowbreak \mathrm{d} x;\allowbreak  \mathcal{H}\right)\mathclose{}\) for all \(t \in  {\mathcal{P}}_{\infty } \cap  \mathopen{}\left[ 0,\allowbreak  \tau \right)\mathclose{}\), \(P\)-a.s. Note that 
\begin{equation}
\begin{aligned}{\lambda }^{a}_{t+} \mathopen{}\left( \mathcal{F}\right)\mathclose{}  {\lambda }^{a}_{t+} \mathopen{}\left( \mathcal{H}\right)\mathclose{}  {\pi }_{t +} \mathopen{}\left( \,\mathrm{d} x; \mathcal{F}\right)\mathclose{}  &= {\lambda }^{A}_{t+} \mathopen{}\left( \,\mathrm{d} x; \mathcal{F}\right)\mathclose{}  {\lambda }^{a}_{t+} \mathopen{}\left( \mathcal{H}\right)\mathclose{} , \\
 {\lambda }^{a}_{t+} \mathopen{}\left( \mathcal{F}\right)\mathclose{}  {\lambda }^{a}_{t+} \mathopen{}\left( \mathcal{H}\right)\mathclose{}  {\pi }_{t +} \mathopen{}\left( \,\mathrm{d} x; \mathcal{H}\right)\mathclose{}  &= {\lambda }^{a}_{t+} \mathopen{}\left( \mathcal{F}\right)\mathclose{}  {\lambda }^{A}_{t +} \mathopen{}\left( \,\mathrm{d} x; \mathcal{H}\right)\mathclose{} .\end{aligned}\label{eq:lambdas}
\end{equation}
  From this, we get that, by the càdlàg property of the quantities in \eqref{eq:lambdas}, \(P \mathopen{}\left( {\cap }_{t \in  \mathopen{}\left( 0,\allowbreak \tau \right)\mathclose{} } \mathopen{}\left( {\lambda }^{a}_{t+} \mathopen{}\left( \mathcal{F}\right)\mathclose{}  {\lambda }^{a}_{t+} \mathopen{}\left( \mathcal{H}\right)\mathclose{}  {\pi }_{t+} \mathopen{}\left( B;\allowbreak  \mathcal{F}\right)\mathclose{}  = {\lambda }^{a}_{t+} \mathopen{}\left( \mathcal{F}\right)\mathclose{}  {\lambda }^{a}_{t+} \mathopen{}\left( \mathcal{H}\right)\mathclose{}  {\pi }_{t+} \mathopen{}\left( B;\allowbreak  \mathcal{H}\right)\mathclose{} \right)\mathclose{} \right)\mathclose{} =1\) for subsets \(B \subseteq  \mathcal{A}\). By the assumed càglàd property, \(P \mathopen{}\left( {\cap }_{t \in  \mathopen{}\left( 0,\allowbreak  \tau \right)\mathclose{} } \mathopen{}\left( {\lambda }^{a}_{t} \mathopen{}\left( \mathcal{F}\right)\mathclose{}  {\lambda }^{a}_{t} \mathopen{}\left( \mathcal{H}\right)\mathclose{}  {\pi }_{t} \mathopen{}\left( B;\allowbreak  \mathcal{F}\right)\mathclose{}  = {\lambda }^{a}_{t} \mathopen{}\left( \mathcal{F}\right)\mathclose{}  {\lambda }^{a}_{t} \mathopen{}\left( \mathcal{H}\right)\mathclose{}  {\pi }_{t} \mathopen{}\left( B;\allowbreak  \mathcal{H}\right)\mathclose{} \right)\mathclose{} \right)\mathclose{} =1\) for subsets \(B \subseteq  \mathcal{A}\). Using this, we obtain that on \({T}^{a}_{\mathopen{}\left( k\right)\mathclose{} } < \tau\) 
\[
\begin{aligned}&{\lambda }^{a}_{{T}^{a}_{\mathopen{}\left( k\right)\mathclose{} }} \mathopen{}\left( \mathcal{F}\right)\mathclose{}  {\lambda }^{a}_{{T}^{a}_{\mathopen{}\left( k\right)\mathclose{} }} \mathopen{}\left( \mathcal{H}\right)\mathclose{}  {\pi }_{{T}^{a}_{\mathopen{}\left( k\right)\mathclose{} }} \mathopen{}\left( \,\mathrm{d} x; \mathcal{F}\right)\mathclose{}  = {\lambda }^{a}_{{T}^{a}_{\mathopen{}\left( k\right)\mathclose{} }} \mathopen{}\left( \mathcal{F}\right)\mathclose{}  {\lambda }^{a}_{{T}^{a}_{\mathopen{}\left( k\right)\mathclose{} }} \mathopen{}\left( \mathcal{H}\right)\mathclose{}  {\pi }_{{T}^{a}_{\mathopen{}\left( k\right)\mathclose{} }} \mathopen{}\left( \,\mathrm{d} x; \mathcal{H}\right)\mathclose{} .\end{aligned}
\]
 Now we use that \({\lambda }^{a}_{{T}^{a}_{\mathopen{}\left( k\right)\mathclose{} }} \mathopen{}\left( \mathcal{F}\right)\mathclose{}  > 0\) and \({\lambda }^{a}_{{T}^{a}_{\mathopen{}\left( k\right)\mathclose{} }} \mathopen{}\left( \mathcal{H}\right)\mathclose{}  > 0\) hold almost surely on \({T}^{a}_{\mathopen{}\left( k\right)\mathclose{} } \leq  \tau\) (Exercise 8.3.14 of \citet{last1995marked}) and get \({\pi }_{{T}^{a}_{\mathopen{}\left( k\right)\mathclose{} }} \mathopen{}\left( \,\allowbreak \mathrm{d} x;\allowbreak  \mathcal{F}\right)\mathclose{}  = {\pi }_{{T}^{a}_{\mathopen{}\left( k\right)\mathclose{} }} \mathopen{}\left( \,\allowbreak \mathrm{d} x;\allowbreak  \mathcal{H}\right)\mathclose{}\) on \({T}^{a}_{\mathopen{}\left( k\right)\mathclose{} } < \tau\) and also on \({T}^{a}_{\mathopen{}\left( k\right)\mathclose{} } \leq  \tau\) (since \(P \mathopen{}\left( {T}^{a}_{\mathopen{}\left( k\right)\mathclose{} }=\tau \right)\mathclose{}  = 0\) under the intensity condition), which, in particular, implies Assumption~\ref{assumption:exchangeability}.

\section{\texorpdfstring{Proof of Theorem~\ref{thm:sequentialcriterion}}{Proof of thm:sequentialcriterion}}\label{section:proof-sequentialcriterion}

We prove the theorem by using properties of marked point process kernels. We first show that the property \eqref{eq:sequentialcriterion-treatevent} implies the existence of kernels as specified in the theorem. In the proof, we will use the objects defined in Section~\ref{section:correspondence} and \eqref{eq:point-process-filtration}. This ensures that we can apply the appropriate results from \citet{last1995marked}. Let \(\mathcal{G} \in  \mathopen{}\left\{ \mathcal{F},\allowbreak  \mathcal{H}\right\}\mathclose{}\).

By Theorem 4.1.11 (i) of \citet{last1995marked}, there exists a compensator \(\Lambda \mathopen{}\left( \,\allowbreak \mathrm{d} \mathopen{}\left( t,\allowbreak x\right)\mathclose{} ;\allowbreak  \mathcal{G}\right)\mathclose{}\) of \(N\) that satisfies \(\Lambda \mathopen{}\left( \mathopen{}\left\{ t\right\}\mathclose{}  \times  \mathcal{I};\allowbreak  \mathcal{G}\right)\mathclose{}  \leq  1\). By this property, we obtain by \eqref{assumption:no_explosions} and Theorem 4.1.7 (ii) of \citet{last1995marked} that \({T}_{\infty } = {T}_{\infty } \mathopen{}\left( \Lambda\right)\mathclose{}  \coloneqq  \inf  \mathopen{}\left\{ t: \Lambda \mathopen{}\left( \mathopen{}\left( 0,\allowbreak t\right]\mathclose{}  \times  \mathcal{I};\allowbreak  \mathcal{G}\right)\mathclose{}  = \infty \right\}\mathclose{}  = \infty\) almost surely. Therefore, \(\mathds{1} \mathopen{}\left\{ {T}^{\mathcal{G}}_{\infty } \mathopen{}\left( \Lambda\right)\mathclose{}  < t\right\}\mathclose{}  \Lambda \mathopen{}\left( \mathopen{}\left\{ t\right\}\mathclose{}  \times  \mathcal{I};\allowbreak  \mathcal{G}\right)\mathclose{}  \equiv  0\) and the desired conditions of Theorem 4.2.1 of \citet{last1995marked} have been fulfilled. There therefore exists a \({\mathcal{G}}_{t}\)-predictable stochastic kernel \(\kappa\) from \(\Omega  \times  {\mathbb{R} }_{+}\) to \(\mathcal{I}\) such that 
\begin{equation}
\begin{aligned}\Lambda \mathopen{}\left( \,\mathrm{d} \mathopen{}\left( t, z\right)\mathclose{} ; \mathcal{G}\right)\mathclose{}  &= {\kappa }_{t} \mathopen{}\left( \,\mathrm{d} z; \mathcal{G}\right)\mathclose{}  \Lambda \mathopen{}\left( \,\mathrm{d} t \times  \mathcal{I}; \mathcal{G}\right)\mathclose{} .\end{aligned}\label{eq:kernels-N}
\end{equation}

We define preliminary kernels \(\pi\) from \(\Omega  \times  {\mathbb{R} }_{+}\) to \(\mathcal{A}\) such that 
\begin{equation}
\begin{aligned}{\pi }_{t} \mathopen{}\left( \,\mathrm{d} a; \mathcal{G}\right)\mathclose{}  &= \frac{{\kappa }_{t} \mathopen{}\left( \,\mathrm{d} a \times  \mathcal{L} \times  \mathopen{}\left\{ 3\right\}\mathclose{} ; \mathcal{G}\right)\mathclose{} }{{\kappa }_{t} \mathopen{}\left( \mathcal{A} \times  \mathcal{L} \times  \mathopen{}\left\{ 3\right\}\mathclose{} ; \mathcal{G}\right)\mathclose{} } \\\end{aligned}\label{eq:kernel-ratio}
\end{equation}
  with \(\frac{0}{0}={\delta }_{{a}_{0}}\). We note that this choice satisfies \eqref{eq:kernels-A} and \eqref{eq:stochastic-kernel}. Indeed, we have 
\[
\begin{aligned}{\Lambda}^{a} \mathopen{}\left( \,\mathrm{d} t; \mathcal{G}\right)\mathclose{}  &= {\kappa }_{t} \mathopen{}\left( \mathcal{A} \times  \mathcal{L} \times  \mathopen{}\left\{ 3\right\}\mathclose{} ; \mathcal{G}\right)\mathclose{}  \Lambda \mathopen{}\left( \,\mathrm{d} t \times  \mathcal{I}; \mathcal{G}\right)\mathclose{} , \\
 {\Lambda}^{A} \mathopen{}\left( \,\mathrm{d} \mathopen{}\left( t, a\right)\mathclose{} ; \mathcal{G}\right)\mathclose{}  &= {\kappa }_{t} \mathopen{}\left( \,\mathrm{d} a \times  \mathcal{L} \times  \mathopen{}\left\{ 3\right\}\mathclose{} ; \mathcal{G}\right)\mathclose{}  \Lambda \mathopen{}\left( \,\mathrm{d} t \times  \mathcal{I}; \mathcal{G}\right)\mathclose{} , \\\end{aligned}
\]
 since \({N}^{a} \mathopen{}\left( \,\allowbreak \mathrm{d} t\right)\mathclose{}  = N \mathopen{}\left( \,\allowbreak \mathrm{d} t \times  \mathcal{A} \times  \mathcal{L} \times  \mathopen{}\left\{ 3\right\}\mathclose{} \right)\mathclose{}\) and \({N}^{A} \mathopen{}\left( \,\allowbreak \mathrm{d} \mathopen{}\left( t,\allowbreak  a\right)\mathclose{} \right)\mathclose{}  = N \mathopen{}\left( \,\allowbreak \mathrm{d} t \times  \,\allowbreak \mathrm{d} a \times  \mathcal{L} \times  \mathopen{}\left\{ 3\right\}\mathclose{} \right)\mathclose{}\). Applying Theorem 4.3.2 of \citet{last1995marked} to the numerator and denominator of \eqref{eq:kernel-ratio}, we obtain 
\begin{equation}
\begin{aligned}{\pi }_{{T}_{\mathopen{}\left( k\right)\mathclose{} }} \mathopen{}\left( \,\mathrm{d} a; \mathcal{G}\right)\mathclose{}  &= \frac{P \mathopen{}\left( {A}_{\mathopen{}\left( k\right)\mathclose{} } \in  \,\mathrm{d} a, {D}_{\mathopen{}\left( k\right)\mathclose{} } = 3 \mathrel{\mkern1mu|\mkern1mu}{T}_{\mathopen{}\left( k\right)\mathclose{} }, {\mathcal{G}}_{{T}_{\mathopen{}\left( k- 1\right)\mathclose{} }}\right)\mathclose{} }{P \mathopen{}\left( {D}_{\mathopen{}\left( k\right)\mathclose{} } = 3 \mathrel{\mkern1mu|\mkern1mu} {T}_{\mathopen{}\left( k\right)\mathclose{} }, {\mathcal{G}}_{{T}_{\mathopen{}\left( k- 1\right)\mathclose{} }}\right)\mathclose{} },\end{aligned}\label{eq:pi-at-event}
\end{equation}
  with the same convention \(\frac{0}{0}={\delta }_{{a}_{0}}\) for \({T}_{\mathopen{}\left( k\right)\mathclose{} } \leq  \tau\). We have on \(\mathopen{}\left( {D}_{\mathopen{}\left( k\right)\mathclose{} } = 3\right)\mathclose{}\), \(P\)-a.s.

\begin{equation}
\begin{aligned}\frac{P \mathopen{}\left( {T}_{\mathopen{}\left( k\right)\mathclose{} } = {T}^{G}, {D}_{\mathopen{}\left( k\right)\mathclose{} } = 3 \mathrel{\mkern1mu|\mkern1mu} {T}_{\mathopen{}\left( k\right)\mathclose{} }, {\mathcal{G}}_{{T}_{\mathopen{}\left( k- 1\right)\mathclose{} }}\right)\mathclose{} }{P \mathopen{}\left( {D}_{\mathopen{}\left( k\right)\mathclose{} } = 3 \mathrel{\mkern1mu|\mkern1mu} {T}_{\mathopen{}\left( k\right)\mathclose{} }, {\mathcal{G}}_{{T}_{\mathopen{}\left( k- 1\right)\mathclose{} }}\right)\mathclose{} } &=\mathds{1} \mathopen{}\left\{ {T}_{\mathopen{}\left( k\right)\mathclose{} } \leq  {T}^{G}\right\}\mathclose{}  \frac{P \mathopen{}\left( {T}_{\mathopen{}\left( k\right)\mathclose{} } = {T}^{G}, {D}_{\mathopen{}\left( k\right)\mathclose{} } = 3 \mathrel{\mkern1mu|\mkern1mu} {T}_{\mathopen{}\left( k\right)\mathclose{} }, {\mathcal{G}}_{{T}_{\mathopen{}\left( k- 1\right)\mathclose{} }}\right)\mathclose{} }{P \mathopen{}\left( {D}_{\mathopen{}\left( k\right)\mathclose{} } = 3 \mathrel{\mkern1mu|\mkern1mu} {T}_{\mathopen{}\left( k\right)\mathclose{} }, {\mathcal{G}}_{{T}_{\mathopen{}\left( k- 1\right)\mathclose{} }}\right)\mathclose{} } \\
 &=\mathds{1} \mathopen{}\left\{ {T}_{\mathopen{}\left( k\right)\mathclose{} } \leq  {T}^{G}\right\}\mathclose{}  \frac{P \mathopen{}\left( {A}_{\mathopen{}\left( k\right)\mathclose{} } \neq  G \mathopen{}\left( {T}_{\mathopen{}\left( k\right)\mathclose{} }\right)\mathclose{} , {D}_{\mathopen{}\left( k\right)\mathclose{} } = 3 \mathrel{\mkern1mu|\mkern1mu} {T}_{\mathopen{}\left( k\right)\mathclose{} }, {\mathcal{G}}_{{T}_{\mathopen{}\left( k- 1\right)\mathclose{} }}\right)\mathclose{} }{P \mathopen{}\left( {D}_{\mathopen{}\left( k\right)\mathclose{} } = 3 \mathrel{\mkern1mu|\mkern1mu} {T}_{\mathopen{}\left( k\right)\mathclose{} }, {\mathcal{G}}_{{T}_{\mathopen{}\left( k- 1\right)\mathclose{} }}\right)\mathclose{} } \\
 &=\mathds{1} \mathopen{}\left\{ {T}_{\mathopen{}\left( k\right)\mathclose{} } \leq  {T}^{G}\right\}\mathclose{}  \mathopen{}\left( 1- {\pi }_{{T}_{\mathopen{}\left( k\right)\mathclose{} }} \mathopen{}\left( \mathopen{}\left\{ G \mathopen{}\left( {T}_{\mathopen{}\left( k\right)\mathclose{} }\right)\mathclose{} \right\}\mathclose{} ; \mathcal{G}\right)\mathclose{} \right)\mathclose{} .\end{aligned}\label{eq:pi-at-event-2}
\end{equation}
  By the definition of exchangeability (Assumption~\ref{assumption:exchangeability}), it suffices to establish that on \(\mathopen{}\left( {T}_{\mathopen{}\left( k\right)\mathclose{} } \leq  {T}^{G},\allowbreak  {D}_{\mathopen{}\left( k\right)\mathclose{} }= 3\right)\mathclose{}\), \(\mathopen{}\left( 1- {\pi }_{{T}_{\mathopen{}\left( k\right)\mathclose{} }} \mathopen{}\left( \mathopen{}\left\{ G \mathopen{}\left( {T}_{\mathopen{}\left( k\right)\mathclose{} }\right)\mathclose{} \right\}\mathclose{} ;\allowbreak  \mathcal{H}\right)\mathclose{} \right)\mathclose{} = \mathopen{}\left( 1- {\pi }_{{T}_{\mathopen{}\left( k\right)\mathclose{} }} \mathopen{}\left( \mathopen{}\left\{ G \mathopen{}\left( {T}_{\mathopen{}\left( k\right)\mathclose{} }\right)\mathclose{} \right\}\mathclose{} ;\allowbreak  \mathcal{F}\right)\mathclose{} \right)\mathclose{} ,\allowbreak  P - \text{ a.s. }\) This follows directly from \eqref{eq:cond-ind-new-measure} and \eqref{eq:pi-at-event-2}.

Conversely, suppose that we are given predictable kernels \({\pi }_{t} \mathopen{}\left( \,\allowbreak \mathrm{d} a ;\allowbreak  \mathcal{F}\right)\mathclose{}\) and \({\pi }_{t} \mathopen{}\left( \,\allowbreak \mathrm{d} a ;\allowbreak  \mathcal{H}\right)\mathclose{}\) which satisfy \eqref{eq:kernels-A} and \eqref{eq:stochastic-kernel} such that Assumption~\ref{assumption:exchangeability} holds.

We have that \({\pi }_{t} \mathopen{}\left( \,\allowbreak \mathrm{d} a;\allowbreak  \mathcal{G}\right)\mathclose{}  {\kappa }_{t} \mathopen{}\left( \mathcal{A} \times  \mathcal{L} \times  \mathopen{}\left\{ 3\right\}\mathclose{} ;\allowbreak  \mathcal{G}\right)\mathclose{}  \Lambda \mathopen{}\left( \,\allowbreak \mathrm{d} t \times  \mathcal{I};\allowbreak  \mathcal{G}\right)\mathclose{}\) is a \(P\)-\({\mathcal{G}}_{t}\)-compensator of \({N}^{A} \mathopen{}\left( \,\allowbreak \mathrm{d} \mathopen{}\left( t,\allowbreak  a\right)\mathclose{} \right)\mathclose{}  = N \mathopen{}\left( \,\allowbreak \mathrm{d} \mathopen{}\left( t,\allowbreak  a\right)\mathclose{}  \times  \mathcal{L} \times  \mathopen{}\left\{ 3\right\}\mathclose{} \right)\mathclose{}\) with \({\kappa }_{t} \mathopen{}\left( \,\allowbreak \mathrm{d} z;\allowbreak  \mathcal{G}\right)\mathclose{}\) given in \eqref{eq:kernels-N} by the calculation in \eqref{eq:kernel-independence-calc}. Applying Theorem 4.3.2 of \citet{last1995marked} once more, we obtain that \eqref{eq:pi-at-event} holds on treatment events. In particular, \eqref{eq:pi-at-event-2} also holds on treatment events. This shows the desired statement by \eqref{eq:cond-ind-new-measure}.

\subsection{\texorpdfstring{Equivalence of \eqref{eq:car} and \eqref{eq:sequentialcriterion-treatevent}}{Equivalence of eq:car and eq:sequentialcriterion-treatevent}}
 It suffices to show the equivalence of the stated equalities on \(\mathopen{}\left( {T}_{\mathopen{}\left( k\right)\mathclose{} } \leq  \tau \right)\mathclose{}\) as the statements hold vacuously otherwise. Defining \({\mathcal{H}}^{X}_{{T}_{\mathopen{}\left( k\right)\mathclose{} }} = {\mathcal{F}}^{X}_{{T}_{\mathopen{}\left( k\right)\mathclose{} }} \vee  \sigma \mathopen{}\left( {Y}^{g}\right)\mathclose{}\) and using Theorem 2.2.14 of \citet{last1995marked} to provide the relation \({\mathcal{F}}_{{T}_{\mathopen{}\left( k\right)\mathclose{} }} = {\mathcal{F}}^{X}_{{T}_{\mathopen{}\left( k\right)\mathclose{} }} \vee  \sigma \mathopen{}\left( {A}_{\mathopen{}\left( 1\right)\mathclose{} },\allowbreak  \ldots ,\allowbreak  {A}_{\mathopen{}\left( k\right)\mathclose{} }\right)\mathclose{}\), we note that \(P\)-a.s. 
{\small
\[
\resizebox{\dimexpr\linewidth-4em\relax}{!}{$\displaystyle \begin{aligned}\mathds{1} \mathopen{}\left\{ {D}_{\mathopen{}\left( k\right)\mathclose{} }= 3\right\}\mathclose{}  \frac{P \mathopen{}\left( {T}^{G} = {T}_{\mathopen{}\left( k\right)\mathclose{} }, {D}_{\mathopen{}\left( k\right)\mathclose{} }= 3 \mathrel{\mkern1mu|\mkern1mu} {\mathcal{G}}_{{T}_{\mathopen{}\left( k- 1\right)\mathclose{} }}, {T}_{\mathopen{}\left( k\right)\mathclose{} }\right)\mathclose{} }{P \mathopen{}\left( {D}_{\mathopen{}\left( k\right)\mathclose{} }= 3 \mathrel{\mkern1mu|\mkern1mu} {\mathcal{G}}_{{T}_{\mathopen{}\left( k- 1\right)\mathclose{} }}, {T}_{\mathopen{}\left( k\right)\mathclose{} }\right)\mathclose{} } &= \mathds{1} \mathopen{}\left\{ {D}_{\mathopen{}\left( k\right)\mathclose{} }= 3\right\}\mathclose{}  \frac{P \mathopen{}\left( {T}^{G} = {T}_{\mathopen{}\left( k\right)\mathclose{} }, {D}_{\mathopen{}\left( k\right)\mathclose{} }= 3 \mathrel{\mkern1mu|\mkern1mu} {\mathcal{G}}_{{T}_{\mathopen{}\left( k- 1\right)\mathclose{} }}, {T}_{\mathopen{}\left( k\right)\mathclose{} }, 3\right)\mathclose{} }{P \mathopen{}\left( {D}_{\mathopen{}\left( k\right)\mathclose{} }= 3 \mathrel{\mkern1mu|\mkern1mu} {\mathcal{G}}_{{T}_{\mathopen{}\left( k- 1\right)\mathclose{} }}, {T}_{\mathopen{}\left( k\right)\mathclose{} }, 3\right)\mathclose{} } \\
 &\overset{\mathopen{}\left( a\right)\mathclose{} }{=} \mathds{1} \mathopen{}\left\{ {D}_{\mathopen{}\left( k\right)\mathclose{} }= 3\right\}\mathclose{}  P \mathopen{}\left( {T}^{G} = {T}_{\mathopen{}\left( k\right)\mathclose{} } \mathrel{\mkern1mu|\mkern1mu} {\mathcal{G}}_{{T}_{\mathopen{}\left( k- 1\right)\mathclose{} }}, {T}_{\mathopen{}\left( k\right)\mathclose{} }, {D}_{\mathopen{}\left( k\right)\mathclose{} }\right)\mathclose{}  \\
 &=\mathds{1} \mathopen{}\left\{ {D}_{\mathopen{}\left( k\right)\mathclose{} }= 3\right\}\mathclose{} P \mathopen{}\left( {T}^{G} = {T}_{\mathopen{}\left( k\right)\mathclose{} } \mathrel{\mkern1mu|\mkern1mu} {\mathcal{G}}_{{T}_{\mathopen{}\left( k- 1\right)\mathclose{} }}, {L}_{\mathopen{}\left( k\right)\mathclose{} }, {T}_{\mathopen{}\left( k\right)\mathclose{} }, {D}_{\mathopen{}\left( k\right)\mathclose{} }\right)\mathclose{}  \\
 &=P \mathopen{}\left( {T}^{G} = {T}_{\mathopen{}\left( k\right)\mathclose{} } \mathrel{\mkern1mu|\mkern1mu} {\mathcal{G}}_{{T}_{\mathopen{}\left( k- 1\right)\mathclose{} }}, {L}_{\mathopen{}\left( k\right)\mathclose{} }, {T}_{\mathopen{}\left( k\right)\mathclose{} }, {D}_{\mathopen{}\left( k\right)\mathclose{} }\right)\mathclose{}  \\
 &= \mathds{1} \mathopen{}\left\{ {T}_{\mathopen{}\left( k\right)\mathclose{} } \leq  {T}^{G}\right\}\mathclose{}  P \mathopen{}\left( {T}^{G} = {T}_{\mathopen{}\left( k\right)\mathclose{} } \mathrel{\mkern1mu|\mkern1mu} {\mathcal{G}}^{X}_{{T}_{\mathopen{}\left( k\right)\mathclose{} }}, {A}_{\mathopen{}\left( k- 1\right)\mathclose{} }, \ldots , {A}_{\mathopen{}\left( 1\right)\mathclose{} }\right)\mathclose{}  \\
 &\overset{\mathopen{}\left( b\right)\mathclose{} }{=} \mathds{1} \mathopen{}\left\{ {T}_{\mathopen{}\left( k\right)\mathclose{} } \leq  {T}^{G}\right\}\mathclose{}  P \mathopen{}\left( {T}^{G} = {T}_{\mathopen{}\left( k\right)\mathclose{} } \mathrel{\mkern1mu|\mkern1mu} {\mathcal{G}}^{X}_{{T}_{\mathopen{}\left( k\right)\mathclose{} }}, {T}_{\mathopen{}\left( k\right)\mathclose{} } \leq  {T}^{G}\right)\mathclose{} .\end{aligned}$}
\]
}
 To get \(\mathopen{}\left( a\right)\mathclose{}\) with \(\mathcal{G}=\mathcal{F}\), by Theorem 2.2.14 of \citet{last1995marked}, it suffices to look at the conditional expectation given \({T}_{\mathopen{}\left( k\right)\mathclose{} },\allowbreak  {D}_{\mathopen{}\left( k\right)\mathclose{} },\allowbreak  {\Phi }_{{T}_{\mathopen{}\left( k- 1\right)\mathclose{} }},\allowbreak  L \mathopen{}\left( 0\right)\mathclose{}\); on \({D}_{\mathopen{}\left( k\right)\mathclose{} } = 3\), the two random variables \(\mathopen{}\left( {T}_{\mathopen{}\left( k\right)\mathclose{} },\allowbreak  {D}_{\mathopen{}\left( k\right)\mathclose{} },\allowbreak  {\Phi }_{{T}_{\mathopen{}\left( k- 1\right)\mathclose{} }},\allowbreak  L \mathopen{}\left( 0\right)\mathclose{} \right)\mathclose{}\) and \(\mathopen{}\left( {T}_{\mathopen{}\left( k\right)\mathclose{} },\allowbreak  3,\allowbreak  {\Phi }_{{T}_{\mathopen{}\left( k- 1\right)\mathclose{} }},\allowbreak  L \mathopen{}\left( 0\right)\mathclose{} \right)\mathclose{}\) are almost surely the same, which suffices by Theorem A3.18 of \citet{last1995marked}. \(\mathopen{}\left( b\right)\mathclose{}\) and the other case \(\mathcal{G} = \mathcal{H}\) are similar. This shows that \eqref{eq:car} and \eqref{eq:sequentialcriterion-treatevent} are equivalent by \eqref{eq:cond-ind-new-measure}.

\section{\texorpdfstring{Proof of Theorem~\ref{thm:existencecounterfactuals}}{Proof of thm:existencecounterfactuals}}\label{proof:construct}
  The construction follows Section 6 of \citet{RobinsLongitudinal2001} somewhat closely. Because of \eqref{eq:event-time-status}, \eqref{eq:marked-points}, and \eqref{eq:recovering-processes}, we can equivalently work with the representation \(\mathopen{}\left( {\Phi }_{\tau },\allowbreak  L \mathopen{}\left( 0\right)\mathclose{} \right)\mathclose{}\) instead of \(\mathopen{}\left( X,\allowbreak  A\right)\mathclose{}\). The basic idea is to construct potential outcome variables for all possible treatment sequences. Evaluating these along the regime, we obtain potential outcome variables for the regimes of interest. The observed data are constructed from the potential outcome variables along the factual treatment variables. Then, we check that the variables satisfy the desired relations.

Generally, the regular conditional distributions of every variable in \(\mathopen{}\left( {A}_{\mathopen{}\left( k\right)\mathclose{} },\allowbreak  {L}_{\mathopen{}\left( k\right)\mathclose{} },\allowbreak  {D}_{\mathopen{}\left( k\right)\mathclose{} },\allowbreak  {T}_{\mathopen{}\left( k\right)\mathclose{} },\allowbreak  \ldots ,\allowbreak  L \mathopen{}\left( 0\right)\mathclose{} \right)\mathclose{}\) given a finite number of the others exist (e.g., Theorem 8.37 of \citet{klenke2008probability}) because \(\mathopen{}\left( {A}_{\mathopen{}\left( k\right)\mathclose{} },\allowbreak  {L}_{\mathopen{}\left( k\right)\mathclose{} },\allowbreak  {D}_{\mathopen{}\left( k\right)\mathclose{} },\allowbreak  {T}_{\mathopen{}\left( k\right)\mathclose{} },\allowbreak  \ldots ,\allowbreak  L \mathopen{}\left( 0\right)\mathclose{} \right)\mathclose{}\) is an \({\mathbb{R} }^{j}\)-valued random variable for some \(j \in  \mathbb{N}\). (We identify \(\infty\) and each occurrence of \(\text{\O}\) with fixed values outside the corresponding bounded state spaces.)

The idea is then, for each variable \({V}_{1}\) given \({V}_{2}\), to pick a "sampler" \({F}^{- 1}_{{V}_{1} \mathrel{\mkern1mu|\mkern1mu} {V}_{2}}\) (a generalization of the conditional quantile function) such that 
\begin{equation}
\mathopen{}\left( u, {v}_{2}\right)\mathclose{}  \mapsto  {F}^{- 1}_{{V}_{1} \mathrel{\mkern1mu|\mkern1mu} {V}_{2}} \mathopen{}\left( u, {v}_{2}\right)\mathclose{}\label{eq:quantile-function-regularity}
\end{equation}
  is measurable and use independent uniformly distributed variables to construct the potential outcome processes. When \(U \perp  {V}_{2}\) and \(U\) is continuously uniformly distributed on \(\mathopen{}\left( 0,\allowbreak 1\right)\mathclose{}\), the conditional distribution of \({F}^{- 1}_{{V}_{1} \mathrel{\mkern1mu|\mkern1mu} {V}_{2}} \mathopen{}\left( U,\allowbreak  {V}_{2}\right)\mathclose{}\) given \({V}_{2}\) is the same as the conditional distribution of \({V}_{1}\) given \({V}_{2}\). The construction in \eqref{eq:quantile-function-regularity} is explicitly given in Theorem 3.5.6 of \citet{ronn2014conditioning}.

\subsection{\texorpdfstring{Construction of potential outcome processes}{Construction of potential outcome processes}}\label{section:construct-counterfactuals}

Let \(\mathopen{}\left( {\Omega }^{\prime },\allowbreak  {\mathcal{F}}^{\prime },\allowbreak  {P}^{\prime }\right)\mathclose{}\) be a probability space such that \(\mathopen{}\left( {U}^{L}_{0},\allowbreak  {U}^{1}_{T},\allowbreak  {U}^{1}_{D},\allowbreak  {U}^{1}_{L},\allowbreak  {U}^{1}_{A},\allowbreak  \ldots ,\allowbreak  {U}^{n}_{T},\allowbreak  {U}^{n}_{D},\allowbreak  {U}^{n}_{L},\allowbreak  {U}^{n}_{A}\right)\mathclose{}\) are independent, uniformly distributed variables on \(\mathopen{}\left( 0,\allowbreak  1\right)\mathclose{}\) for all \(n \in  \mathbb{N}\), i.e., \(\mathopen{}\left( {\Omega }^{\prime },\allowbreak  {\mathcal{F}}^{\prime },\allowbreak  {P}^{\prime }\right)\mathclose{}  = \mathopen{}\left( {\mathopen{}\left( 0,\allowbreak  1\right)\mathclose{} }^{\infty },\allowbreak  \mathcal{B} \mathopen{}\left( {\mathopen{}\left( 0,\allowbreak  1\right)\mathclose{} }^{\infty }\right)\mathclose{} ,\allowbreak  {\lambda }^{\infty }\right)\mathclose{}\), where \(\mathcal{B} \mathopen{}\left( {\mathopen{}\left( 0,\allowbreak  1\right)\mathclose{} }^{\infty }\right)\mathclose{}\) denotes the Borel \(\sigma\)-algebra on \({\mathopen{}\left( 0,\allowbreak  1\right)\mathclose{} }^{\infty }\) and \(\lambda\) denotes the Lebesgue measure on \(\mathopen{}\left( 0,\allowbreak 1\right)\mathclose{}\).

Initially, let \({a}^{\prime }_{0} \in  \mathcal{A} \cup  \mathopen{}\left\{ \text{\O} \right\}\mathclose{}\) be arbitrary and define using \eqref{eq:quantile-function-regularity} 
\[
\begin{aligned}{L}_{\mathopen{}\left( 0\right)\mathclose{} } &= L \mathopen{}\left( 0\right)\mathclose{}  = {F}^{- 1}_{L \mathopen{}\left( 0\right)\mathclose{} } \mathopen{}\left( {U}^{L}_{0}\right)\mathclose{} , \mkern18.0mu  {T}_{\mathopen{}\left( 1\right)\mathclose{} } \mathopen{}\left( {a}^{\prime }_{0}\right)\mathclose{}  = {F}^{- 1}_{{T}_{\mathopen{}\left( 1\right)\mathclose{} } \mathrel{\mkern1mu|\mkern1mu} {L}_{\mathopen{}\left( 0\right)\mathclose{} }} \mathopen{}\left( {U}^{1}_{T}, {L}_{\mathopen{}\left( 0\right)\mathclose{} }\right)\mathclose{} , \\
 {D}_{\mathopen{}\left( 1\right)\mathclose{} } \mathopen{}\left( {a}^{\prime }_{0}\right)\mathclose{}  &= {F}^{- 1}_{{D}_{\mathopen{}\left( 1\right)\mathclose{} } \mathrel{\mkern1mu|\mkern1mu} {T}_{\mathopen{}\left( 1\right)\mathclose{} }, {L}_{\mathopen{}\left( 0\right)\mathclose{} }} \mathopen{}\left( {U}^{1}_{D}, \mathopen{}\left( {T}_{\mathopen{}\left( 1\right)\mathclose{} } \mathopen{}\left( {a}^{\prime }_{0}\right)\mathclose{} , {L}_{\mathopen{}\left( 0\right)\mathclose{} }\right)\mathclose{} \right)\mathclose{} , \\
 {L}_{\mathopen{}\left( 1\right)\mathclose{} } \mathopen{}\left( {a}^{\prime }_{0}\right)\mathclose{}  &= {F}^{- 1}_{{L}_{\mathopen{}\left( 1\right)\mathclose{} } \mathrel{\mkern1mu|\mkern1mu} {D}_{\mathopen{}\left( 1\right)\mathclose{} }, {T}_{\mathopen{}\left( 1\right)\mathclose{} }, {L}_{\mathopen{}\left( 0\right)\mathclose{} }} \mathopen{}\left( {U}^{1}_{L}, \mathopen{}\left( {D}_{\mathopen{}\left( 1\right)\mathclose{} } \mathopen{}\left( {a}^{\prime }_{0}\right)\mathclose{} , {T}_{\mathopen{}\left( 1\right)\mathclose{} } \mathopen{}\left( {a}^{\prime }_{0}\right)\mathclose{} , {L}_{\mathopen{}\left( 0\right)\mathclose{} }\right)\mathclose{} \right)\mathclose{} .\end{aligned}
\]

Then recursively define \({\overline{a}}_{k} = \mathopen{}\left( {a}^{\prime }_{0},\allowbreak {a}^{\prime }_{1},\allowbreak  \ldots ,\allowbreak  {a}^{\prime }_{k}\right)\mathclose{}\) for every \({a}^{\prime }_{k} \in  \mathcal{A} \cup  \mathopen{}\left\{ \text{\O} \right\}\mathclose{}\) and \(k \in  \mathbb{N}\) and let 
\[
{H}_{k} = \mathopen{}\left( {A}_{\mathopen{}\left( k\right)\mathclose{} }, {T}_{\mathopen{}\left( k\right)\mathclose{} }, {D}_{\mathopen{}\left( k\right)\mathclose{} }, {L}_{\mathopen{}\left( k\right)\mathclose{} }, \ldots , {A}_{\mathopen{}\left( 1\right)\mathclose{} }, {T}_{\mathopen{}\left( 1\right)\mathclose{} }, {D}_{\mathopen{}\left( 1\right)\mathclose{} }, {L}_{\mathopen{}\left( 1\right)\mathclose{} }, L \mathopen{}\left( 0\right)\mathclose{} \right)\mathclose{}
\]
 and 
\[
{H}^{{\overline{a}}_{k}}_{k} = \mathopen{}\left( {a}^{\ast }_{k}, {T}_{\mathopen{}\left( k\right)\mathclose{} } \mathopen{}\left( {\overline{a}}_{k- 1}\right)\mathclose{} , {D}_{\mathopen{}\left( k\right)\mathclose{} } \mathopen{}\left( {\overline{a}}_{k- 1}\right)\mathclose{} , {L}_{\mathopen{}\left( k\right)\mathclose{} } \mathopen{}\left( {\overline{a}}_{k- 1}\right)\mathclose{} , \ldots , {a}^{\ast }_{1}, {T}_{\mathopen{}\left( 1\right)\mathclose{} } \mathopen{}\left( {a}^{\prime }_{0}\right)\mathclose{} , {D}_{\mathopen{}\left( 1\right)\mathclose{} } \mathopen{}\left( {a}^{\prime }_{0}\right)\mathclose{} , {L}_{\mathopen{}\left( 1\right)\mathclose{} } \mathopen{}\left( {a}^{\prime }_{0}\right)\mathclose{} , L \mathopen{}\left( 0\right)\mathclose{} \right)\mathclose{}
\]
 be the histories of the observed and potential outcome processes, respectively, up to event \(k\) with \({H}^{{\overline{a}}_{0}}_{0} = {H}_{0} = L \mathopen{}\left( 0\right)\mathclose{}\). Put \({a}^{\ast }_{k} = {a}^{\ast }_{k- 1} \mathds{1} \mathopen{}\left\{ {D}_{\mathopen{}\left( k\right)\mathclose{} } \mathopen{}\left( {\overline{a}}_{k- 1}\right)\mathclose{}  \neq  3\right\}\mathclose{}  + {a}^{\prime }_{k} \mathds{1} \mathopen{}\left\{ {D}_{\mathopen{}\left( k\right)\mathclose{} } \mathopen{}\left( {\overline{a}}_{k- 1}\right)\mathclose{}  = 3\right\}\mathclose{}\) and \({a}^{\ast }_{k} = \text{\O}\) if \({D}_{\mathopen{}\left( k\right)\mathclose{} } \mathopen{}\left( {\overline{a}}_{k- 1}\right)\mathclose{}  = \text{\O}\) with \({a}^{\ast }_{0} = {a}^{\prime }_{0}\). Note that here we carry the value of \({a}^{\ast }_{k- 1}\) forward when the event is not a treatment-decision event. We then iteratively define for \(k\geq 2\) and \({\overline{a}}_{k}\) in accordance with \eqref{eq:quantile-function-regularity} 
\[
\begin{aligned}{T}_{\mathopen{}\left( k\right)\mathclose{} } \mathopen{}\left( {\overline{a}}_{k- 1}\right)\mathclose{}  &= \begin{cases}{F}^{- 1}_{{T}_{\mathopen{}\left( k\right)\mathclose{} }- {T}_{\mathopen{}\left( k- 1\right)\mathclose{} } \mathrel{\mkern1mu|\mkern1mu} {H}_{k- 1}} \mathopen{}\left( {U}^{k}_{T}, {H}^{{\overline{a}}_{k- 1}}_{k- 1}\right)\mathclose{}  + {T}_{\mathopen{}\left( k- 1\right)\mathclose{} } \mathopen{}\left( {\overline{a}}_{k- 2}\right)\mathclose{}  \text{ if } {T}_{\mathopen{}\left( k- 1\right)\mathclose{} } \mathopen{}\left( {\overline{a}}_{k- 2}\right)\mathclose{}  \leq  \tau \\\infty  \text{ otherwise }\end{cases}, \\
 {D}_{\mathopen{}\left( k\right)\mathclose{} } \mathopen{}\left( {\overline{a}}_{k- 1}\right)\mathclose{}  &= \begin{cases}{F}^{- 1}_{{D}_{\mathopen{}\left( k\right)\mathclose{} } \mathrel{\mkern1mu|\mkern1mu} {T}_{\mathopen{}\left( k\right)\mathclose{} }, {H}_{k- 1}} \mathopen{}\left( {U}^{k}_{D}, \mathopen{}\left( {T}_{\mathopen{}\left( k\right)\mathclose{} } \mathopen{}\left( {\overline{a}}_{k- 1}\right)\mathclose{} , {H}^{{\overline{a}}_{k- 1}}_{k- 1}\right)\mathclose{} \right)\mathclose{}  \text{ if } {T}_{\mathopen{}\left( k\right)\mathclose{} } \mathopen{}\left( {\overline{a}}_{k- 1}\right)\mathclose{}  \leq  \tau \\\text{\O}  \text{ otherwise }\end{cases}, \\
 {L}_{\mathopen{}\left( k\right)\mathclose{} } \mathopen{}\left( {\overline{a}}_{k- 1}\right)\mathclose{}  &= \begin{cases}{F}^{- 1}_{{L}_{\mathopen{}\left( k\right)\mathclose{} } \mathrel{\mkern1mu|\mkern1mu} {D}_{\mathopen{}\left( k\right)\mathclose{} }, {T}_{\mathopen{}\left( k\right)\mathclose{} }, {H}_{k- 1}} \mathopen{}\left( {U}^{k}_{L}, \mathopen{}\left( {D}_{\mathopen{}\left( k\right)\mathclose{} } \mathopen{}\left( {\overline{a}}_{k- 1}\right)\mathclose{} , {T}_{\mathopen{}\left( k\right)\mathclose{} } \mathopen{}\left( {\overline{a}}_{k- 1}\right)\mathclose{} , {H}^{{\overline{a}}_{k- 1}}_{k- 1}\right)\mathclose{} \right)\mathclose{} \\\quad  \quad  \text{ if } {T}_{\mathopen{}\left( k\right)\mathclose{} } \mathopen{}\left( {\overline{a}}_{k- 1}\right)\mathclose{}  \leq  \tau  \wedge  {D}_{\mathopen{}\left( k\right)\mathclose{} } \mathopen{}\left( {\overline{a}}_{k- 1}\right)\mathclose{}  = 4\\{L}_{\mathopen{}\left( k- 1\right)\mathclose{} } \mathopen{}\left( {\overline{a}}_{k- 2}\right)\mathclose{}  \text{ if } {T}_{\mathopen{}\left( k\right)\mathclose{} } \mathopen{}\left( {\overline{a}}_{k- 1}\right)\mathclose{}  \leq  \tau  \wedge  {D}_{\mathopen{}\left( k\right)\mathclose{} } \mathopen{}\left( {\overline{a}}_{k- 1}\right)\mathclose{}  \neq  4\\\text{\O}  \text{ otherwise }\end{cases}.\end{aligned}
\]
 The above (\({\mathopen{}\left( {T}_{\mathopen{}\left( k\right)\mathclose{} } \mathopen{}\left( {\overline{a}}_{k- 1}\right)\mathclose{} ,\allowbreak  {D}_{\mathopen{}\left( k\right)\mathclose{} } \mathopen{}\left( {\overline{a}}_{k- 1}\right)\mathclose{} ,\allowbreak  {L}_{\mathopen{}\left( k\right)\mathclose{} } \mathopen{}\left( {\overline{a}}_{k- 1}\right)\mathclose{} \right)\mathclose{} }_{k\geq 1}\)) then represents a marked point process by definition, which satisfies the restrictions that we put on \({L}_{\mathopen{}\left( k\right)\mathclose{} }\) in case of non-covariate events. We can also impose the terminal event restriction if need be. If the samplers take values outside the desired sets, we modify them accordingly.

\subsubsection{\texorpdfstring{Construction of the potential outcome process of interest}{Construction of the potential outcome process of interest}}
 There is a measurable function \({h}_{k}\) based on \(g\) such that \(G \mathopen{}\left( {T}_{\mathopen{}\left( k\right)\mathclose{} }\right)\mathclose{}  = {h}_{k} \mathopen{}\left( {T}_{\mathopen{}\left( k\right)\mathclose{} },\allowbreak  {H}_{k- 1}\right)\mathclose{}\) (put \({h}_{k} \mathopen{}\left( \infty ,\allowbreak  {h}^{\prime }\right)\mathclose{}  = \text{\O}\) for any \({h}^{\prime }\)). Let 
\[
\begin{aligned}\mathopen{}\left( {T}^{g}_{\mathopen{}\left( k\right)\mathclose{} }, {D}^{g}_{\mathopen{}\left( k\right)\mathclose{} }, {L}^{g}_{\mathopen{}\left( k\right)\mathclose{} }\right)\mathclose{} &=\begin{cases}\mathopen{}\left( {T}_{\mathopen{}\left( k\right)\mathclose{} } \mathopen{}\left( {G}^{g}_{k- 1}\right)\mathclose{} , {D}_{\mathopen{}\left( k\right)\mathclose{} } \mathopen{}\left( {G}^{g}_{k- 1}\right)\mathclose{} , {L}_{\mathopen{}\left( k\right)\mathclose{} } \mathopen{}\left( {G}^{g}_{k- 1}\right)\mathclose{} \right)\mathclose{}  \text{ if } k>1\\\mathopen{}\left( {T}_{\mathopen{}\left( 1\right)\mathclose{} }, {D}_{\mathopen{}\left( 1\right)\mathclose{} }, {L}_{\mathopen{}\left( 1\right)\mathclose{} }\right)\mathclose{}  \text{ if } k=1\end{cases}, \\
 {G}^{g}_{k} &= \mathopen{}\left( {a}_{0}, {h}_{1}\mathopen{}\left( {T}_{\mathopen{}\left( 1\right)\mathclose{} }, L \mathopen{}\left( 0\right)\mathclose{} \right)\mathclose{} , \ldots , {h}_{k}\mathopen{}\left( {T}^{g}_{\mathopen{}\left( k\right)\mathclose{} }, {H}^{{G}^{g}_{k- 1}}_{k- 1}\right)\mathclose{} \right)\mathclose{} .\end{aligned}
\]
 By \eqref{eq:recovering-processes}, we set (with \({L}^{g}_{\mathopen{}\left( 0\right)\mathclose{} } = L\mathopen{}\left( 0\right)\mathclose{}\) and \({T}^{g}_{\mathopen{}\left( 0\right)\mathclose{} }=0\))  
{\small
\[
\resizebox{\dimexpr\linewidth-4em\relax}{!}{$\displaystyle \begin{aligned}{X}^{g} \mathopen{}\left( t\right)\mathclose{}  &= \sum _{k} \mathds{1} \mathopen{}\left\{ {T}^{g}_{\mathopen{}\left( k- 1\right)\mathclose{} } \leq  t < {T}^{g}_{\mathopen{}\left( k\right)\mathclose{} }\right\}\mathclose{}  \mathopen{}\left( {L}^{g}_{\mathopen{}\left( k- 1\right)\mathclose{} }, \sum _{{k}^{\prime } \leq  k- 1} \mathds{1} \mathopen{}\left\{ {D}^{g}_{\mathopen{}\left( {k}^{\prime }\right)\mathclose{} }= 3\right\}\mathclose{} , \sum _{{k}^{\prime } \leq  k- 1} \mathds{1} \mathopen{}\left\{ {D}^{g}_{\mathopen{}\left( {k}^{\prime }\right)\mathclose{} } = 4\right\}\mathclose{} , \sum _{{k}^{\prime } \leq  k- 1} \mathds{1} \mathopen{}\left\{ {D}^{g}_{\mathopen{}\left( {k}^{\prime }\right)\mathclose{} } = 2\right\}\mathclose{} \right)\mathclose{} ,\end{aligned}$}
\]
}
  which is a jump process. If \({X}^{g}\) explodes at \({T}^{g}_{\infty }\), we set \({X}^{g} \mathopen{}\left( t\right)\mathclose{}\) to some arbitrary value for \(t \geq  {T}^{g}_{\infty }\). The constructed process then satisfies the fourth statement of the theorem.

\subsubsection{\texorpdfstring{Construction of the observed process}{Construction of the observed process}}
 We construct the observed process iteratively. Let \({T}_{\mathopen{}\left( k\right)\mathclose{} } = {T}_{\mathopen{}\left( k\right)\mathclose{} } \mathopen{}\left( {\overline{A}}_{k- 1}\right)\mathclose{}\), \({D}_{\mathopen{}\left( k\right)\mathclose{} } = {D}_{\mathopen{}\left( k\right)\mathclose{} } \mathopen{}\left( {\overline{A}}_{k- 1}\right)\mathclose{}\), \({L}_{\mathopen{}\left( k\right)\mathclose{} } = {L}_{\mathopen{}\left( k\right)\mathclose{} } \mathopen{}\left( {\overline{A}}_{k- 1}\right)\mathclose{}\), and \({A}_{\mathopen{}\left( k\right)\mathclose{} } ={F}^{- 1}_{{A}_{\mathopen{}\left( k\right)\mathclose{} } \mathrel{\mkern1mu|\mkern1mu} {L}_{\mathopen{}\left( k\right)\mathclose{} },\allowbreak  {D}_{\mathopen{}\left( k\right)\mathclose{} },\allowbreak  {T}_{\mathopen{}\left( k\right)\mathclose{} },\allowbreak  {H}_{k- 1}} \mathopen{}\left( {U}^{k}_{\mathopen{}\left( A\right)\mathclose{} },\allowbreak  \mathopen{}\left( {L}_{\mathopen{}\left( k\right)\mathclose{} },\allowbreak  {D}_{\mathopen{}\left( k\right)\mathclose{} },\allowbreak  {T}_{\mathopen{}\left( k\right)\mathclose{} },\allowbreak  {H}_{k- 1}\right)\mathclose{} \right)\mathclose{}\) with \({\overline{A}}_{k} = \mathopen{}\left( {a}_{0},\allowbreak  {A}_{\mathopen{}\left( 1\right)\mathclose{} },\allowbreak  \ldots ,\allowbreak  {A}_{\mathopen{}\left( k\right)\mathclose{} }\right)\mathclose{}\). By \eqref{eq:recovering-processes}, we set (with \({L}_{\mathopen{}\left( 0\right)\mathclose{} } = L\mathopen{}\left( 0\right)\mathclose{}\) and \({T}_{\mathopen{}\left( 0\right)\mathclose{} }=0\)) 
\[
\begin{aligned}X \mathopen{}\left( t\right)\mathclose{}  &= \sum _{n} \mathds{1} \mathopen{}\left\{ {T}_{\mathopen{}\left( n- 1\right)\mathclose{} } \leq  t < {T}_{\mathopen{}\left( n\right)\mathclose{} }\right\}\mathclose{}  \\
 &\mkern18.0mu  \times  \mathopen{}\left( {L}_{\mathopen{}\left( n- 1\right)\mathclose{} },\sum _{{n}^{\prime } \leq  n- 1} \mathds{1} \mathopen{}\left\{ {D}_{\mathopen{}\left( {n}^{\prime }\right)\mathclose{} } = 3\right\}\mathclose{} , \sum _{{n}^{\prime } \leq  n- 1} \mathds{1} \mathopen{}\left\{ {D}_{\mathopen{}\left( {n}^{\prime }\right)\mathclose{} } = 4\right\}\mathclose{} , \sum _{{n}^{\prime } \leq  n- 1} \mathds{1} \mathopen{}\left\{ {D}_{\mathopen{}\left( {n}^{\prime }\right)\mathclose{} } = 2\right\}\mathclose{} \right)\mathclose{} , \\
 A \mathopen{}\left( t\right)\mathclose{}  &=\sum _{n} \mathds{1} \mathopen{}\left\{ {T}_{\mathopen{}\left( n- 1\right)\mathclose{} } \leq  t < {T}_{\mathopen{}\left( n\right)\mathclose{} }\right\}\mathclose{}  \mathopen{}\left( {A}_{\mathopen{}\left( n- 1\right)\mathclose{} }\right)\mathclose{} .\end{aligned}
\]
 For every \(k \in  \mathbb{N}\), we have by construction 
\begin{equation}
\begin{aligned}{P}^{\prime }\mathopen{}\left( \mathopen{}\left( {T}_{\mathopen{}\left( k\right)\mathclose{} }, {D}_{\mathopen{}\left( k\right)\mathclose{} }, {L}_{\mathopen{}\left( k\right)\mathclose{} }, {A}_{\mathopen{}\left( k\right)\mathclose{} }, \ldots , L \mathopen{}\left( 0\right)\mathclose{} \right)\mathclose{}  \in  \,\mathrm{d} \mathopen{}\left( {t}_{k},{d}_{k},{l}_{k},{a}_{k}, \ldots , {l}_{0}\right)\mathclose{} \right)\mathclose{}  \\
 = P \mathopen{}\left( \mathopen{}\left( {T}_{\mathopen{}\left( k\right)\mathclose{} }, {D}_{\mathopen{}\left( k\right)\mathclose{} }, {L}_{\mathopen{}\left( k\right)\mathclose{} }, {A}_{\mathopen{}\left( k\right)\mathclose{} }, \ldots , L \mathopen{}\left( 0\right)\mathclose{} \right)\mathclose{}  \in  \,\mathrm{d} \mathopen{}\left( {t}_{k},{d}_{k},{l}_{k},{a}_{k}, \ldots , {l}_{0}\right)\mathclose{} \right)\mathclose{} .\end{aligned}\label{eq:fidi}
\end{equation}
  To see this, we first apply Theorem 3.5.6 of \citet{ronn2014conditioning} to conclude that the variables \emph{only} defined using the quantile functions have the correct joint distribution. The distribution property is then preserved because the variables are modified on null sets only. Since the probability measures agree on their finite-dimensional distributions (e.g., Theorem 14.35 of \citet{klenke2008probability}), we obtain that \(\mathopen{}\left( {\mathopen{}\left( {T}_{\mathopen{}\left( n\right)\mathclose{} },\allowbreak  {D}_{\mathopen{}\left( n\right)\mathclose{} },\allowbreak  {L}_{\mathopen{}\left( n\right)\mathclose{} },\allowbreak  {A}_{\mathopen{}\left( n\right)\mathclose{} }\right)\mathclose{} }_{n\geq 1},\allowbreak  {L}_{\mathopen{}\left( 0\right)\mathclose{} }\right)\mathclose{}\) has the same distribution under \({P}^{\prime }\) as \(\mathopen{}\left( {\mathopen{}\left( {T}_{\mathopen{}\left( n\right)\mathclose{} },\allowbreak  {D}_{\mathopen{}\left( n\right)\mathclose{} },\allowbreak  {L}_{\mathopen{}\left( n\right)\mathclose{} },\allowbreak  {A}_{\mathopen{}\left( n\right)\mathclose{} }\right)\mathclose{} }_{n\geq 1},\allowbreak  {L}_{\mathopen{}\left( 0\right)\mathclose{} }\right)\mathclose{}\) has under \(P\).

Using that \(\mathopen{}\left( X,\allowbreak  A\right)\mathclose{}\) is a measurable function of \({\mathopen{}\left( {T}_{\mathopen{}\left( n\right)\mathclose{} },\allowbreak  {D}_{\mathopen{}\left( n\right)\mathclose{} },\allowbreak  {L}_{\mathopen{}\left( n\right)\mathclose{} },\allowbreak  {A}_{\mathopen{}\left( n\right)\mathclose{} }\right)\mathclose{} }_{n\geq 1}\) and \({L}_{\mathopen{}\left( 0\right)\mathclose{} }\) (see \eqref{eq:recovering-processes}), we obtain the desired statement about finite-dimensional distributions, showing the third statement.

\subsection{\texorpdfstring{Checking the conditions}{Checking the conditions}}

We now prove the remaining conclusions of the theorem.

\subsubsection{\texorpdfstring{Consistency}{Consistency}}

By construction, we have, \({P}^{\prime }\)-a.s., 
\begin{equation}
\begin{aligned}\mathds{1} \mathopen{}\left\{ {T}_{\mathopen{}\left( k- 1\right)\mathclose{} } \leq  t < {T}_{\mathopen{}\left( k\right)\mathclose{} }\right\}\mathclose{}  {X}^{g} \mathopen{}\left( t\right)\mathclose{}  \mathds{1} \mathopen{}\left\{ t < {T}^{G}\right\}\mathclose{}  &= \mathds{1} \mathopen{}\left\{ {T}_{\mathopen{}\left( k- 1\right)\mathclose{} } \leq  t < {T}_{\mathopen{}\left( k\right)\mathclose{} }\right\}\mathclose{}  {X}^{g} \mathopen{}\left( t\right)\mathclose{}  \mathds{1} \mathopen{}\left\{ {T}_{\mathopen{}\left( k\right)\mathclose{} } \leq  {T}^{G}\right\}\mathclose{}  \\
 &= \mathds{1} \mathopen{}\left\{ {T}^{g}_{\mathopen{}\left( k- 1\right)\mathclose{} } \leq  t < {T}^{g}_{\mathopen{}\left( k\right)\mathclose{} }\right\}\mathclose{}  {X}^{g} \mathopen{}\left( t\right)\mathclose{}  \mathds{1} \mathopen{}\left\{ {T}_{\mathopen{}\left( k\right)\mathclose{} } \leq  {T}^{G}\right\}\mathclose{}  \\
 &= \mathds{1} \mathopen{}\left\{ {T}^{g}_{\mathopen{}\left( k- 1\right)\mathclose{} } \leq  t < {T}^{g}_{\mathopen{}\left( k\right)\mathclose{} }\right\}\mathclose{}  {X}^{g} \mathopen{}\left( {T}^{g}_{\mathopen{}\left( k- 1\right)\mathclose{} }\right)\mathclose{}  \mathds{1} \mathopen{}\left\{ {T}_{\mathopen{}\left( k\right)\mathclose{} } \leq  {T}^{G}\right\}\mathclose{}  \\
 &= \mathds{1} \mathopen{}\left\{ {T}_{\mathopen{}\left( k- 1\right)\mathclose{} } \leq  t < {T}_{\mathopen{}\left( k\right)\mathclose{} }\right\}\mathclose{}  X \mathopen{}\left( {T}_{\mathopen{}\left( k- 1\right)\mathclose{} }\right)\mathclose{}  \mathds{1} \mathopen{}\left\{ {T}_{\mathopen{}\left( k\right)\mathclose{} } \leq  {T}^{G}\right\}\mathclose{}  \\
 &= \mathds{1} \mathopen{}\left\{ {T}_{\mathopen{}\left( k- 1\right)\mathclose{} } \leq  t < {T}_{\mathopen{}\left( k\right)\mathclose{} }\right\}\mathclose{}  X\mathopen{}\left( t\right)\mathclose{}  \mathds{1} \mathopen{}\left\{ t < {T}^{G}\right\}\mathclose{} .\end{aligned}\label{eq:consistency1}
\end{equation}
  Also, 
\begin{equation}
\begin{aligned}\mathds{1} \mathopen{}\left\{ {T}_{\mathopen{}\left( k- 1\right)\mathclose{} } \leq  t < {T}_{\mathopen{}\left( k\right)\mathclose{} }\right\}\mathclose{}  {X}^{g} \mathopen{}\left( t\right)\mathclose{}  \mathds{1} \mathopen{}\left\{ t = {T}^{G}\right\}\mathclose{}  &= {X}^{g} \mathopen{}\left( {T}^{G}\right)\mathclose{}  \mathds{1} \mathopen{}\left\{ {T}_{\mathopen{}\left( k- 1\right)\mathclose{} } = {T}^{G}\right\}\mathclose{}  \mathds{1} \mathopen{}\left\{ t = {T}^{G}\right\}\mathclose{} \\
 &= {X}^{g} \mathopen{}\left( {T}^{G}\right)\mathclose{}  \mathds{1} \mathopen{}\left\{ {T}^{g}_{\mathopen{}\left( k- 1\right)\mathclose{} } = {T}^{G}\right\}\mathclose{}  \mathds{1} \mathopen{}\left\{ t = {T}^{G}\right\}\mathclose{} \\
 &= X \mathopen{}\left( {T}^{G}\right)\mathclose{}  \mathds{1} \mathopen{}\left\{ {T}_{\mathopen{}\left( k- 1\right)\mathclose{} } = {T}^{G}\right\}\mathclose{}  \mathds{1} \mathopen{}\left\{ t = {T}^{G}\right\}\mathclose{} \\
 &=\mathds{1} \mathopen{}\left\{ {T}_{\mathopen{}\left( k- 1\right)\mathclose{} } \leq  t < {T}_{\mathopen{}\left( k\right)\mathclose{} }\right\}\mathclose{}  X \mathopen{}\left( t\right)\mathclose{}  \mathds{1} \mathopen{}\left\{ t = {T}^{G}\right\}\mathclose{} .\end{aligned}\label{eq:consistency2}
\end{equation}
  Hence, by summing over the events and using \eqref{eq:consistency1} and \eqref{eq:consistency2}, we get that 
\begin{equation}
\begin{aligned}{X}^{g} \mathopen{}\left( t\right)\mathclose{}  \mathds{1} \mathopen{}\left\{ t \leq  {T}^{G}\right\}\mathclose{}  &= \sum _{k} \mathds{1} \mathopen{}\left\{ {T}_{\mathopen{}\left( k- 1\right)\mathclose{} } \leq  t < {T}_{\mathopen{}\left( k\right)\mathclose{} }\right\}\mathclose{}  {X}^{g} \mathopen{}\left( t\right)\mathclose{}  \mathds{1} \mathopen{}\left\{ t \leq  {T}^{G}\right\}\mathclose{}  \\
 &=\sum _{k} \mathds{1} \mathopen{}\left\{ {T}_{\mathopen{}\left( k- 1\right)\mathclose{} } \leq  t < {T}_{\mathopen{}\left( k\right)\mathclose{} }\right\}\mathclose{}  X \mathopen{}\left( t\right)\mathclose{}  \mathds{1} \mathopen{}\left\{ t \leq  {T}^{G}\right\}\mathclose{}  = X \mathopen{}\left( t\right)\mathclose{}  \mathds{1} \mathopen{}\left\{ t \leq  {T}^{G}\right\}\mathclose{} .\end{aligned}\label{eq:consistency3}
\end{equation}

\subsubsection{\texorpdfstring{Exchangeability}{Exchangeability}}

Let \({H}^{X}_{k} = \mathopen{}\left( {T}_{\mathopen{}\left( k\right)\mathclose{} },\allowbreak  {D}_{\mathopen{}\left( k\right)\mathclose{} },\allowbreak  {L}_{\mathopen{}\left( k\right)\mathclose{} },\allowbreak  \ldots ,\allowbreak  {T}_{\mathopen{}\left( 1\right)\mathclose{} },\allowbreak  {D}_{\mathopen{}\left( 1\right)\mathclose{} },\allowbreak  {L}_{\mathopen{}\left( 1\right)\mathclose{} },\allowbreak  L \mathopen{}\left( 0\right)\mathclose{} \right)\mathclose{}\). Since the \(U\)'s are mutually independent, we have by standard properties of conditional independence 
\begin{equation}
\begin{aligned}&{\mathopen{}\left( {U}^{j}_{\mathopen{}\left( T\right)\mathclose{} }, {U}^{j}_{\mathopen{}\left( D\right)\mathclose{} }, {U}^{j}_{\mathopen{}\left( L\right)\mathclose{} }\right)\mathclose{} }_{j > k} \perp  {U}^{k}_{\mathopen{}\left( A\right)\mathclose{} }\perp  \mathopen{}\left( {\mathopen{}\left( {U}^{j}_{\mathopen{}\left( T\right)\mathclose{} }, {U}^{j}_{\mathopen{}\left( D\right)\mathclose{} }, {U}^{j}_{\mathopen{}\left( L\right)\mathclose{} }, {U}^{j}_{\mathopen{}\left( A\right)\mathclose{} }\right)\mathclose{} }_{j < k}, {U}^{k}_{\mathopen{}\left( T\right)\mathclose{} }, {U}^{k}_{\mathopen{}\left( D\right)\mathclose{} }, {U}^{k}_{\mathopen{}\left( L\right)\mathclose{} }, {U}^{L}_{0}\right)\mathclose{}  \\
 & \Rightarrow  {\mathopen{}\left( {U}^{j}_{\mathopen{}\left( T\right)\mathclose{} }, {U}^{j}_{\mathopen{}\left( D\right)\mathclose{} }, {U}^{j}_{\mathopen{}\left( L\right)\mathclose{} }\right)\mathclose{} }_{j > k} \perp  {U}^{k}_{\mathopen{}\left( A\right)\mathclose{} }\perp  \mathopen{}\left( {H}^{X}_{k}, {A}_{\mathopen{}\left( k- 1\right)\mathclose{} }, \ldots , {A}_{\mathopen{}\left( 1\right)\mathclose{} }\right)\mathclose{}  \\
 & \Rightarrow  {\mathopen{}\left( {U}^{j}_{\mathopen{}\left( T\right)\mathclose{} }, {U}^{j}_{\mathopen{}\left( D\right)\mathclose{} }, {U}^{j}_{\mathopen{}\left( L\right)\mathclose{} }\right)\mathclose{} }_{j > k} \perp  {U}^{k}_{\mathopen{}\left( A\right)\mathclose{} } | \mathopen{}\left( {H}^{X}_{k}, {A}_{\mathopen{}\left( k- 1\right)\mathclose{} }, \ldots , {A}_{\mathopen{}\left( 1\right)\mathclose{} }\right)\mathclose{}  \\
 & \Rightarrow  \mathopen{}\left( {\mathopen{}\left( {U}^{j}_{\mathopen{}\left( T\right)\mathclose{} }, {U}^{j}_{\mathopen{}\left( D\right)\mathclose{} }, {U}^{j}_{\mathopen{}\left( L\right)\mathclose{} }\right)\mathclose{} }_{j > k}, {H}^{X}_{k}, {A}_{\mathopen{}\left( k- 1\right)\mathclose{} }, \ldots , {A}_{\mathopen{}\left( 1\right)\mathclose{} }\right)\mathclose{}  \perp  \mathopen{}\left( {U}^{k}_{\mathopen{}\left( A\right)\mathclose{} }, {H}^{X}_{k}, {A}_{\mathopen{}\left( k- 1\right)\mathclose{} }, \ldots , {A}_{\mathopen{}\left( 1\right)\mathclose{} }\right)\mathclose{}  | {H}^{X}_{k}, {A}_{\mathopen{}\left( k- 1\right)\mathclose{} }, \ldots , {A}_{\mathopen{}\left( 1\right)\mathclose{} }.\end{aligned}\label{eq:independenceu}
\end{equation}
  To get the last statement, we use symmetry of conditional independence and, e.g., Theorem 3.4.1 of \citet{ronn2014conditioning} twice. With \({X}^{g}_{\mathopen{}\left( j\right)\mathclose{} } = \mathopen{}\left( {T}^{g}_{\mathopen{}\left( j\right)\mathclose{} },\allowbreak {L}^{g}_{\mathopen{}\left( j\right)\mathclose{} },\allowbreak  \mathds{1} \mathopen{}\left\{ {D}^{g}_{\mathopen{}\left( j\right)\mathclose{} }= 3\right\}\mathclose{} ,\allowbreak  \mathds{1} \mathopen{}\left\{ {D}^{g}_{\mathopen{}\left( j\right)\mathclose{} } = 4\right\}\mathclose{} ,\allowbreak  \mathds{1} \mathopen{}\left\{ {D}^{g}_{\mathopen{}\left( j\right)\mathclose{} } = 2\right\}\mathclose{} \right)\mathclose{}\) and \({X}_{\mathopen{}\left( j\right)\mathclose{} } = \mathopen{}\left( \mathopen{}\left( {T}_{\mathopen{}\left( j\right)\mathclose{} },\allowbreak {L}_{\mathopen{}\left( j\right)\mathclose{} },\allowbreak  \mathds{1} \mathopen{}\left\{ {D}_{\mathopen{}\left( j\right)\mathclose{} }= 3\right\}\mathclose{} ,\allowbreak  \mathds{1} \mathopen{}\left\{ {D}_{\mathopen{}\left( j\right)\mathclose{} } = 4\right\}\mathclose{} ,\allowbreak  \mathds{1} \mathopen{}\left\{ {D}_{\mathopen{}\left( j\right)\mathclose{} } = 2\right\}\mathclose{} \right)\mathclose{} \right)\mathclose{}\) for \(j\geq 1\), there are measurable functions \({m}_{j,\allowbreak k}\) such that \({X}^{g}_{\mathopen{}\left( j\right)\mathclose{} } = {m}_{j,\allowbreak k} \mathopen{}\left( {\mathopen{}\left( {U}^{i}_{\mathopen{}\left( T\right)\mathclose{} },\allowbreak  {U}^{i}_{\mathopen{}\left( D\right)\mathclose{} },\allowbreak  {U}^{i}_{\mathopen{}\left( L\right)\mathclose{} }\right)\mathclose{} }_{j\geq i > k},\allowbreak  {H}^{{g}^{\prime }}_{k}\right)\mathclose{}\) with \({H}^{{g}^{\prime }}_{k} = \mathopen{}\left( {T}^{g}_{\mathopen{}\left( k\right)\mathclose{} },\allowbreak  {D}^{g}_{\mathopen{}\left( k\right)\mathclose{} },\allowbreak  {L}^{g}_{\mathopen{}\left( k\right)\mathclose{} },\allowbreak  \ldots ,\allowbreak  {T}^{g}_{\mathopen{}\left( 1\right)\mathclose{} },\allowbreak  {D}^{g}_{\mathopen{}\left( 1\right)\mathclose{} },\allowbreak  {L}^{g}_{\mathopen{}\left( 1\right)\mathclose{} },\allowbreak  L \mathopen{}\left( 0\right)\mathclose{} \right)\mathclose{}\). Let \({X}^{\prime }_{\mathopen{}\left( j,\allowbreak k\right)\mathclose{} } = {m}_{j,\allowbreak k} \mathopen{}\left( {\mathopen{}\left( {U}^{i}_{\mathopen{}\left( T\right)\mathclose{} },\allowbreak  {U}^{i}_{\mathopen{}\left( D\right)\mathclose{} },\allowbreak  {U}^{i}_{\mathopen{}\left( L\right)\mathclose{} }\right)\mathclose{} }_{j\geq i > k},\allowbreak  {H}^{X}_{k}\right)\mathclose{}\). By the decomposition property of conditional independence and \eqref{eq:independenceu}, it holds that 
\begin{equation}
{\mathopen{}\left( {X}^{\prime }_{\mathopen{}\left( j,k\right)\mathclose{} }\right)\mathclose{} }_{j > k} \perp  \mathds{1} \mathopen{}\left\{ {T}^{G} = {T}_{\mathopen{}\left( k\right)\mathclose{} }\right\}\mathclose{}  \mathrel{\mkern1mu|\mkern1mu} {H}^{X}_{k}, {A}_{\mathopen{}\left( k- 1\right)\mathclose{} }, \ldots , {A}_{\mathopen{}\left( 1\right)\mathclose{} }.\label{eq:independencex}
\end{equation}
  Now, we have 
\[
\begin{aligned}&{P}^{\prime } \mathopen{}\left( {T}^{G} = {T}_{\mathopen{}\left( k\right)\mathclose{} } \mathrel{\mkern1mu|\mkern1mu} {\mathopen{}\left( {X}^{g}_{\mathopen{}\left( j\right)\mathclose{} }\right)\mathclose{} }_{j \geq 1}, {H}^{X}_{k}, {A}_{\mathopen{}\left( k- 1\right)\mathclose{} }, \ldots , {A}_{\mathopen{}\left( 1\right)\mathclose{} }\right)\mathclose{}  \\
 &= {P}^{\prime } \mathopen{}\left( {T}^{G} = {T}_{\mathopen{}\left( k\right)\mathclose{} } \mathrel{\mkern1mu|\mkern1mu} {\mathopen{}\left( {X}^{g}_{\mathopen{}\left( j\right)\mathclose{} }\right)\mathclose{} }_{j > k}, {\mathopen{}\left( {X}^{g}_{\mathopen{}\left( j\right)\mathclose{} }\right)\mathclose{} }_{j \leq  k}, {H}^{X}_{k}, {A}_{\mathopen{}\left( k- 1\right)\mathclose{} }, \ldots , {A}_{\mathopen{}\left( 1\right)\mathclose{} }\right)\mathclose{}  \\
 &\overset{\mathopen{}\left( a\right)\mathclose{} }{=} {P}^{\prime } \mathopen{}\left( {T}^{G} = {T}_{\mathopen{}\left( k\right)\mathclose{} } \mathrel{\mkern1mu|\mkern1mu} {\mathopen{}\left( {X}^{\prime }_{\mathopen{}\left( j,k\right)\mathclose{} }\right)\mathclose{} }_{j > k}, {H}^{X}_{k}, {A}_{\mathopen{}\left( k- 1\right)\mathclose{} }, \ldots , {A}_{\mathopen{}\left( 1\right)\mathclose{} }\right)\mathclose{}  \\
 &\overset{\eqref{eq:independencex}}{=} {P}^{\prime } \mathopen{}\left( {T}^{G} = {T}_{\mathopen{}\left( k\right)\mathclose{} } \mathrel{\mkern1mu|\mkern1mu} {H}^{X}_{k}, {A}_{\mathopen{}\left( k- 1\right)\mathclose{} }, \ldots , {A}_{\mathopen{}\left( 1\right)\mathclose{} }\right)\mathclose{} .\end{aligned}
\]
 In \(\mathopen{}\left( a\right)\mathclose{}\), we use that 
\[
\begin{aligned}&{P}^{\prime } \mathopen{}\left( {T}^{G} = {T}_{\mathopen{}\left( k\right)\mathclose{} } \mathrel{\mkern1mu|\mkern1mu} {\mathopen{}\left( {X}^{g}_{\mathopen{}\left( j\right)\mathclose{} }\right)\mathclose{} }_{j > k}, {\mathopen{}\left( {X}^{g}_{\mathopen{}\left( j\right)\mathclose{} }\right)\mathclose{} }_{j \leq  k}, {H}^{X}_{k}, {A}_{\mathopen{}\left( k- 1\right)\mathclose{} }, \ldots , {A}_{\mathopen{}\left( 1\right)\mathclose{} }\right)\mathclose{}  \\
 &= \mathds{1} \mathopen{}\left\{ {T}_{\mathopen{}\left( k\right)\mathclose{} } \leq  {T}^{G}\right\}\mathclose{}  {P}^{\prime } \mathopen{}\left( {T}^{G} = {T}_{\mathopen{}\left( k\right)\mathclose{} } \mathrel{\mkern1mu|\mkern1mu} {\mathopen{}\left( {X}^{g}_{\mathopen{}\left( j\right)\mathclose{} }\right)\mathclose{} }_{j > k}, {\mathopen{}\left( {X}^{g}_{\mathopen{}\left( j\right)\mathclose{} }\right)\mathclose{} }_{j \leq  k}, {H}^{X}_{k}, {A}_{\mathopen{}\left( k- 1\right)\mathclose{} }, \ldots , {A}_{\mathopen{}\left( 1\right)\mathclose{} }\right)\mathclose{}  \\
 &= \mathds{1} \mathopen{}\left\{ {T}_{\mathopen{}\left( k\right)\mathclose{} } \leq  {T}^{G}\right\}\mathclose{}  {P}^{\prime } \mathopen{}\left( {T}^{G} = {T}_{\mathopen{}\left( k\right)\mathclose{} } \mathrel{\mkern1mu|\mkern1mu} {\mathopen{}\left( {X}^{\prime }_{\mathopen{}\left( j,k\right)\mathclose{} }\right)\mathclose{} }_{j > k}, {\mathopen{}\left( {X}_{\mathopen{}\left( j\right)\mathclose{} }\right)\mathclose{} }_{j \leq  k}, {H}^{X}_{k}, {A}_{\mathopen{}\left( k- 1\right)\mathclose{} }, \ldots , {A}_{\mathopen{}\left( 1\right)\mathclose{} }\right)\mathclose{}  \\
 &= {P}^{\prime } \mathopen{}\left( {T}^{G} = {T}_{\mathopen{}\left( k\right)\mathclose{} } \mathrel{\mkern1mu|\mkern1mu} {\mathopen{}\left( {X}^{\prime }_{\mathopen{}\left( j,k\right)\mathclose{} }\right)\mathclose{} }_{j > k}, {\mathopen{}\left( {X}_{\mathopen{}\left( j\right)\mathclose{} }\right)\mathclose{} }_{j \leq  k}, {H}^{X}_{k}, {A}_{\mathopen{}\left( k- 1\right)\mathclose{} }, \ldots , {A}_{\mathopen{}\left( 1\right)\mathclose{} }\right)\mathclose{} . \\\end{aligned}
\]
 Here, we use that on \(\mathopen{}\left( {T}_{\mathopen{}\left( k\right)\mathclose{} } \leq  {T}^{G}\right)\mathclose{}\), \({\mathopen{}\left( {X}^{g}_{\mathopen{}\left( j\right)\mathclose{} }\right)\mathclose{} }_{j > k} = {\mathopen{}\left( {X}^{\prime }_{\mathopen{}\left( j,\allowbreak k\right)\mathclose{} }\right)\mathclose{} }_{j > k}\) and \({\mathopen{}\left( {X}^{g}_{\mathopen{}\left( j\right)\mathclose{} }\right)\mathclose{} }_{j \leq  k} = {\mathopen{}\left( {X}_{\mathopen{}\left( j\right)\mathclose{} }\right)\mathclose{} }_{j \leq  k}\) hold almost surely and Theorem A3.18 of \citet{last1995marked}. Hence, \({\mathopen{}\left( {X}^{g}_{\mathopen{}\left( j\right)\mathclose{} }\right)\mathclose{} }_{j \geq  1}\perp  \mathds{1} \mathopen{}\left\{ {T}^{G} = {T}_{\mathopen{}\left( k\right)\mathclose{} }\right\}\mathclose{}  \mathrel{\mkern1mu|\mkern1mu} {H}^{X}_{k},\allowbreak  {A}_{\mathopen{}\left( k- 1\right)\mathclose{} },\allowbreak  \ldots ,\allowbreak  {A}_{\mathopen{}\left( 1\right)\mathclose{} }\). Therefore, \(\mathopen{}\left( L\mathopen{}\left( 0\right)\mathclose{} ,\allowbreak  {\mathopen{}\left( {X}^{g}_{\mathopen{}\left( j\right)\mathclose{} }\right)\mathclose{} }_{j \geq  1}\right)\mathclose{}  \perp  \mathds{1} \mathopen{}\left\{ {T}^{G} = {T}_{\mathopen{}\left( k\right)\mathclose{} }\right\}\mathclose{}  \mathrel{\mkern1mu|\mkern1mu} {H}^{X}_{k},\allowbreak  {A}_{\mathopen{}\left( k- 1\right)\mathclose{} },\allowbreak  \ldots ,\allowbreak  {A}_{\mathopen{}\left( 1\right)\mathclose{} }\). By the decomposition property, it follows that 
\begin{equation}
{X}^{g} \perp  \mathds{1} \mathopen{}\left\{ {T}^{G} = {T}_{\mathopen{}\left( k\right)\mathclose{} }\right\}\mathclose{}  \mathrel{\mkern1mu|\mkern1mu} {H}^{X}_{k}, {A}_{\mathopen{}\left( k- 1\right)\mathclose{} }, \ldots , {A}_{\mathopen{}\left( 1\right)\mathclose{} },\label{eq:exchangeability-construct}
\end{equation}
  since the mapping (with a modification for it in case of explosion) 
{\small
\[
\resizebox{\dimexpr\linewidth-4em\relax}{!}{$\displaystyle \begin{aligned}&\mathopen{}\left( {\mathopen{}\left( {X}^{g}_{\mathopen{}\left( j\right)\mathclose{} }\right)\mathclose{} }_{j\geq 1}, {L}_{\mathopen{}\left( 0\right)\mathclose{} }\right)\mathclose{}  \mapsto  \\
 &{\mathopen{}\left( \sum _{k} \mathds{1} \mathopen{}\left\{ {T}^{g}_{\mathopen{}\left( k- 1\right)\mathclose{} } \leq  t < {T}^{g}_{\mathopen{}\left( k\right)\mathclose{} }\right\}\mathclose{}  \mathopen{}\left( {L}^{g}_{\mathopen{}\left( k- 1\right)\mathclose{} }, \sum _{{j}^{\prime } \leq  k- 1} \mathds{1} \mathopen{}\left\{ {D}^{g}_{\mathopen{}\left( {j}^{\prime }\right)\mathclose{} } = 3\right\}\mathclose{} , \sum _{{j}^{\prime } \leq  k- 1} \mathds{1} \mathopen{}\left\{ {D}^{g}_{\mathopen{}\left( {j}^{\prime }\right)\mathclose{} } = 4\right\}\mathclose{} , \sum _{{j}^{\prime } \leq  k- 1} \mathds{1} \mathopen{}\left\{ {D}^{g}_{\mathopen{}\left( {j}^{\prime }\right)\mathclose{} } = 2\right\}\mathclose{} \right)\mathclose{} \right)\mathclose{} }_{t \in  \mathcal{T}}\end{aligned}$}
\]
}
 is measurable (the mapping provides a measurable element for each \(t \in  \mathcal{T}\); we can therefore consider the latter as a single random element by using the projection \(\sigma\)-algebra).

From \eqref{eq:exchangeability-construct}, we have 
\[
\begin{aligned}&{X}^{g} \perp  \mathds{1} \mathopen{}\left\{ {T}^{G} = {T}_{\mathopen{}\left( k\right)\mathclose{} }\right\}\mathclose{}  | {H}^{X}_{k- 1}, {L}_{\mathopen{}\left( k\right)\mathclose{} }, {T}_{\mathopen{}\left( k\right)\mathclose{} }, {D}_{\mathopen{}\left( k\right)\mathclose{} }, {A}_{\mathopen{}\left( k- 1\right)\mathclose{} }, \ldots , {A}_{\mathopen{}\left( 1\right)\mathclose{} } \\
 & \Rightarrow  {X}^{g} \perp  \mathds{1} \mathopen{}\left\{ {T}^{G} = {T}_{\mathopen{}\left( k\right)\mathclose{} }\right\}\mathclose{}  | {H}^{X}_{k- 1}, {L}_{\mathopen{}\left( k\right)\mathclose{} }, {T}_{\mathopen{}\left( k\right)\mathclose{} }, {D}_{\mathopen{}\left( k\right)\mathclose{} } = 3, {A}_{\mathopen{}\left( k- 1\right)\mathclose{} }, \ldots , {A}_{\mathopen{}\left( 1\right)\mathclose{} } \\
 & \Rightarrow  {X}^{g} \perp  \mathds{1} \mathopen{}\left\{ {T}^{G} = {T}_{\mathopen{}\left( k\right)\mathclose{} }\right\}\mathclose{}  | {H}^{X}_{k- 1}, {T}_{\mathopen{}\left( k\right)\mathclose{} }, {D}_{\mathopen{}\left( k\right)\mathclose{} } = 3, {A}_{\mathopen{}\left( k- 1\right)\mathclose{} }, \ldots , {A}_{\mathopen{}\left( 1\right)\mathclose{} } \\
 & \Rightarrow  {X}^{g} \perp  \mathds{1} \mathopen{}\left\{ {T}^{G} = {T}_{\mathopen{}\left( k\right)\mathclose{} }\right\}\mathclose{}  | {\mathcal{F}}_{{T}_{\mathopen{}\left( k- 1\right)\mathclose{} }}, {T}_{\mathopen{}\left( k\right)\mathclose{} }, {D}_{\mathopen{}\left( k\right)\mathclose{} } = 3,\end{aligned}
\]
 which is \eqref{eq:sequentialcriterion-treatevent}. In the last line, we use Theorem 2.2.14 of \citet{last1995marked}.

\section{\texorpdfstring{Allowing interventions on baseline treatment}{Allowing interventions on baseline treatment}}\label{section:allowing-baseline-treatment}

In this section, we allow for interventions on baseline treatment. There are no significant differences between this setting and that of the main text except that we allow that \({T}^{G} = 0\) with probability greater than zero. We let \({g}_{0}\) denote the function specifying baseline treatment according to the regime as a function of the baseline covariate \(L \mathopen{}\left( 0\right)\mathclose{}\). Define, for \(\mathcal{G} \in  \mathopen{}\left\{ \mathcal{F},\allowbreak  \mathcal{H}\right\}\mathclose{}\), 
\[
{W}^{0} \mathopen{}\left( t; \mathcal{G}\right)\mathclose{}  = \frac{\mathds{1} \mathopen{}\left\{ A \mathopen{}\left( 0\right)\mathclose{} ={g}_{0} \mathopen{}\left( L \mathopen{}\left( 0\right)\mathclose{} \right)\mathclose{} \right\}\mathclose{} }{P \mathopen{}\left( A \mathopen{}\left( 0\right)\mathclose{} ={g}_{0} \mathopen{}\left( L \mathopen{}\left( 0\right)\mathclose{} \right)\mathclose{}  \mathrel{\mkern1mu|\mkern1mu} {\mathcal{G}}^{\ast }_{0}\right)\mathclose{} } W \mathopen{}\left( t; \mathcal{G}\right)\mathclose{} ,
\]
 with \({\mathcal{F}}^{\ast }_{0} = \sigma \mathopen{}\left( L \mathopen{}\left( 0\right)\mathclose{} \right)\mathclose{}\) and \({\mathcal{H}}^{\ast }_{0} = \sigma \mathopen{}\left( L \mathopen{}\left( 0\right)\mathclose{} ,\allowbreak  {Y}^{g}\right)\mathclose{}\) and set \({T}^{G} = 0\) if \(A \mathopen{}\left( 0\right)\mathclose{}  \neq  {g}_{0} \mathopen{}\left( L \mathopen{}\left( 0\right)\mathclose{} \right)\mathclose{}\).

\begin{arxivtheorem}{theorem-app}{Theorem}{}
Suppose that Assumption~\ref{assumption:consistency}, Assumption~\ref{assumption:exchangeability}, and Assumption~\ref{assumption:positivity} hold and that \({\mathbb{E}}_{P} \mathopen{}\left[ {W}^{0} \mathopen{}\left( \tau ;\allowbreak  \mathcal{F}\right)\mathclose{} \right]\mathclose{}  =1\). Assume \({Y}^{g} \perp  \mathds{1} \mathopen{}\left\{ A \mathopen{}\left( 0\right)\mathclose{} ={g}_{0} \mathopen{}\left( L \mathopen{}\left( 0\right)\mathclose{} \right)\mathclose{} \right\}\mathclose{}  \mathrel{\mkern1mu|\mkern1mu} L \mathopen{}\left( 0\right)\mathclose{}\) (baseline exchangeability) and \(P \mathopen{}\left( A \mathopen{}\left( 0\right)\mathclose{} ={g}_{0} \mathopen{}\left( L \mathopen{}\left( 0\right)\mathclose{} \right)\mathclose{}  \mathrel{\mkern1mu|\mkern1mu} L \mathopen{}\left( 0\right)\mathclose{} \right)\mathclose{}  > 0\) \(P\)-a.s. (baseline positivity).

Then \({W}^{0}\mathopen{}\left( t;\allowbreak  \mathcal{F}\right)\mathclose{}\) is a \(P\)-\({\mathcal{H}}_{t}\)-martingale and \(P \mathopen{}\left( {Y}^{g} \mathopen{}\left( \tau \right)\mathclose{}  \in  B\right)\mathclose{}  = {\mathbb{E}}_{P} \mathopen{}\left[ \mathds{1} \mathopen{}\left\{ Y \mathopen{}\left( \tau \right)\mathclose{}  \in  B\right\}\mathclose{}  {W}^{0} \mathopen{}\left( \tau ;\allowbreak  \mathcal{F}\right)\mathclose{} \right]\mathclose{}\) for every measurable \(B \subset  {\mathbb{R} }^{{d}_{y}}\).
\end{arxivtheorem}

\begin{proof}[Proof]
The proof closely follows that of Theorem~\ref{thm:identifiabilitymartingale}. Let \({W}^{\bullet } \mathopen{}\left( t;\allowbreak  \mathcal{G}\right)\mathclose{}  = \Prodi _{s \leq  t} \mathopen{}\left( 1+\,\allowbreak \mathrm{d} {K}^{\bullet }_{s} \mathopen{}\left( \mathcal{G}\right)\mathclose{} \right)\mathclose{}\), where \({K}^{\bullet }_{t} \mathopen{}\left( \mathcal{G}\right)\mathclose{} = \mathds{1} \mathopen{}\left\{ {g}_{0} \mathopen{}\left( L \mathopen{}\left( 0\right)\mathclose{} \right)\mathclose{}  = A \mathopen{}\left( 0\right)\mathclose{} \right\}\mathclose{}  {K}_{t} \mathopen{}\left( \mathcal{G}\right)\mathclose{}\), and \({K}_{t} \mathopen{}\left( \mathcal{G}\right)\mathclose{}\) is given in \eqref{eq:KtMG} for \(\mathcal{G} \in  \mathopen{}\left\{ \mathcal{F},\allowbreak  \mathcal{H}\right\}\mathclose{}\). By kernel exchangeability, \({W}^{\bullet } \mathopen{}\left( \cdot ;\allowbreak  \mathcal{H}\right)\mathclose{}\) is indistinguishable from \({W}^{\bullet } \mathopen{}\left( \cdot ;\allowbreak  \mathcal{F}\right)\mathclose{}\) and is therefore well-defined by the positivity conditions. The argument in Theorem~\ref{thm:identifiabilitymartingale} establishes that \({W}^{\bullet } \mathopen{}\left( t;\allowbreak  \mathcal{H}\right)\mathclose{}\) is a \(P\)-\({\mathcal{H}}_{t}\)-martingale since \(1={\mathbb{E}}_{P} \mathopen{}\left[ {W}^{0} \mathopen{}\left( \tau ;\allowbreak  \mathcal{F}\right)\mathclose{} \right]\mathclose{} = {\mathbb{E}}_{P} \mathopen{}\left[ \frac{\mathds{1} \mathopen{}\left\{ A \mathopen{}\left( 0\right)\mathclose{} ={g}_{0} \mathopen{}\left( L \mathopen{}\left( 0\right)\mathclose{} \right)\mathclose{} \right\}\mathclose{} }{P \mathopen{}\left( A \mathopen{}\left( 0\right)\mathclose{} ={g}_{0} \mathopen{}\left( L \mathopen{}\left( 0\right)\mathclose{} \right)\mathclose{}  \mathrel{\mkern1mu|\mkern1mu} {\mathcal{F}}^{\ast }_{0}\right)\mathclose{} } {W}^{\bullet } \mathopen{}\left( \tau ;\allowbreak  \mathcal{F}\right)\mathclose{} \right]\mathclose{}  = {\mathbb{E}}_{P} \mathopen{}\left[ \frac{\mathds{1} \mathopen{}\left\{ A \mathopen{}\left( 0\right)\mathclose{} ={g}_{0} \mathopen{}\left( L \mathopen{}\left( 0\right)\mathclose{} \right)\mathclose{} \right\}\mathclose{} }{P \mathopen{}\left( A \mathopen{}\left( 0\right)\mathclose{} ={g}_{0} \mathopen{}\left( L \mathopen{}\left( 0\right)\mathclose{} \right)\mathclose{}  \mathrel{\mkern1mu|\mkern1mu} {\mathcal{F}}^{\ast }_{0}\right)\mathclose{} } {\mathbb{E}}_{P} \mathopen{}\left[ {W}^{\bullet } \mathopen{}\left( \tau ;\allowbreak  \mathcal{F}\right)\mathclose{}  \mathrel{\mkern1mu|\mkern1mu} L \mathopen{}\left( 0\right)\mathclose{} ,\allowbreak  A \mathopen{}\left( 0\right)\mathclose{} \right]\mathclose{} \right]\mathclose{}  = {\mathbb{E}}_{P} \mathopen{}\left[ {W}^{\bullet } \mathopen{}\left( \tau ;\allowbreak  \mathcal{F}\right)\mathclose{} \right]\mathclose{}\) by baseline positivity. Thus, \({W}^{0} \mathopen{}\left( t;\allowbreak  \mathcal{H}\right)\mathclose{}\) is a \(P\)-\({\mathcal{H}}_{t}\)-martingale. The argument in Theorem~\ref{thm:identifiabilitymartingale} implies that \(P \mathopen{}\left( {Y}^{g} \mathopen{}\left( \tau \right)\mathclose{}  \in  B\right)\mathclose{}  = {\mathbb{E}}_{P} \mathopen{}\left[ \mathds{1} \mathopen{}\left\{ {Y}^{g} \mathopen{}\left( \tau \right)\mathclose{}  \in  B\right\}\mathclose{}  \frac{\mathds{1} \mathopen{}\left\{ A \mathopen{}\left( 0\right)\mathclose{} ={g}_{0} \mathopen{}\left( L \mathopen{}\left( 0\right)\mathclose{} \right)\mathclose{} \right\}\mathclose{} }{P \mathopen{}\left( A \mathopen{}\left( 0\right)\mathclose{} ={g}_{0} \mathopen{}\left( L \mathopen{}\left( 0\right)\mathclose{} \right)\mathclose{}  \mathrel{\mkern1mu|\mkern1mu} {\mathcal{H}}^{\ast }_{0}\right)\mathclose{} }\right]\mathclose{}  = {\mathbb{E}}_{P} \mathopen{}\left[ \mathds{1} \mathopen{}\left\{ {Y}^{g} \mathopen{}\left( \tau \right)\mathclose{}  \in  B\right\}\mathclose{}  {W}^{0} \mathopen{}\left( \tau ;\allowbreak  \mathcal{F}\right)\mathclose{} \right]\mathclose{}  = {\mathbb{E}}_{P} \mathopen{}\left[ \mathds{1} \mathopen{}\left\{ Y \mathopen{}\left( \tau \right)\mathclose{}  \in  B\right\}\mathclose{}  {W}^{0} \mathopen{}\left( \tau ;\allowbreak  \mathcal{F}\right)\mathclose{} \right]\mathclose{} .\)
\end{proof}

\end{document}